\documentclass[aps,prd,twocolumn,showpacs,preprintnumbers,nofootinbib,superscriptaddress,10pt,floatfix]{revtex4-2}

\usepackage{amsmath,amssymb}
\usepackage{graphicx}
\usepackage{booktabs}
\graphicspath{{figures/}}
\usepackage[dvipsnames]{xcolor}
\usepackage{hyperref}
\hypersetup{
  colorlinks=true,
  linkcolor=MidnightBlue,
  citecolor=MidnightBlue,
  urlcolor=BrickRed
}

\newcommand{\ket}[1]{|#1\rangle}
\newcommand{\BH}{\mathrm{BH}}
\newcommand{\Msun}{M_\odot}
\newcommand{\rp}{\tilde r_+}
\newcommand{\dd}{\mathrm{d}}
\newcommand{\GuoEtAl}{Guo~\textit{et~al.}}

\makeatletter
\newcommand{\AppendixContents}{%
  \let\l@subsection\@gobbletwo
  \let\l@subsubsection\@gobbletwo
}
\makeatother

\begin{document}

\title{Self-gravity in superradiant clouds of ultralight vectors:\texorpdfstring{\\}{ }
From ground-state protection to catalytic depletion}

\author{Zhen-Hong Lyu}
\email{lyuzhenhong@itp.ac.cn}
\affiliation{Institute of Theoretical Physics, Chinese Academy of Sciences (CAS), Beijing 100190, China}
\affiliation{School of Physical Sciences, University of Chinese Academy of Sciences (UCAS), Beijing 100049, China}

\author{Rong-Gen Cai}
\email{caironggen@nbu.edu.cn}
\affiliation{Institute of Fundamental Physics and Quantum Technology, \& School of Physical Science and Technology, Ningbo University, Ningbo, 315211, China}

\author{Shao-Jiang Wang}
\email{schwang@itp.ac.cn}
\affiliation{Institute of Theoretical Physics, Chinese Academy of Sciences (CAS), Beijing 100190, China}
\affiliation{Asia Pacific Center for Theoretical Physics (APCTP), Pohang 37673, Korea}

\date{\today}

\begin{abstract}
Recent breakthroughs indicate that self-gravity can play a dominant role in the evolution of scalar clouds formed by black hole superradiance, potentially obscuring their observational signatures and raising similar concerns for vector clouds. We investigate self-gravitational scattering in superradiant vector clouds by solving the sourced Proca equation on Kerr, retaining Newtonian self-gravity and black hole recoil in the source, and identify three distinct regimes as the black hole spins down. The vector ground state $\ket{1011}$ remains largely unaffected because the leading s-wave scattering channels replenish it, while p-wave scattering is too slow to compete with annihilation. At lower spin, scattering accelerates the decay of $\ket{2122}$ by populating $\ket{3233}$, with both levels subsequently decaying in quasi-equilibrium. When $\ket{3233}$ itself grows by superradiance, rapid quadrupole transitions suppress the growth of $\ket{n455}$, whereas slower octupole transitions allow $\ket{n566}$ levels to sustain repeated scattering cycles. Since each cycle restores the daughter population at a net cost to the parent, even sparsely populated levels can catalyze the depletion of $\ket{3233}$. Self-gravity thus weakens annihilation signals from excited states while enhancing gravitational-wave transitions between coexisting levels.
\end{abstract}

\maketitle

\begingroup
\linespread{0.94}\selectfont
\tableofcontents
\endgroup

\section{Introduction}
\label{sec:intro}

Ultralight bosons such as axionlike particles and dark photons can constitute dark matter~\cite{Arvanitaki:2009fg,Arias:2012az,Ferreira:2020fam}. A rotating black hole (BH) offers a purely gravitational probe of these particles. Through superradiance (SR), the BH amplifies waves whose pattern rotates more slowly than its horizon~\cite{Zeldovich:1971ffh,Press:1972zz,Starobinskii:1973vzb,Brito:2015oca}. A gravitationally bound mode satisfying this condition can grow exponentially, extracting energy and angular momentum from the BH and forming a macroscopic cloud~\cite{Detweiler:1980uk,Arvanitaki:2010sy}. The strength of the gravitational binding is characterized by the dimensionless coupling $\alpha=GM\mu$, where $M$ and $\mu$ are the BH and boson masses, respectively ($\hbar=c=1$). In the weak-coupling limit, the bound-state spectrum resembles that of hydrogen, hence the name \emph{gravitational atom}~\cite{Baumann:2019eav}.

Since superradiance extracts angular momentum from the BH, spin measurements can constrain the boson mass~\cite{Arvanitaki:2010sy,Stott:2018opm,Cardoso:2018tly,Caputo:2025oap,Guo:2024dqd}. Gravitational waves (GWs) from boson clouds can be individually resolvable~\cite{Arvanitaki:2014wva,Brito:2017wnc,Ghosh:2018gaw} or contribute to a stochastic background~\cite{Yuan:2021ebu,Yuan:2022bem,Tsukada:2020lgt}. In binaries, a companion can deplete the cloud through level mixing~\cite{Baumann:2018vus,Zhang:2018kib,Zhang:2019eid,Baumann:2019ztm,Guo:2024iye} or ionization~\cite{Baumann:2021fkf,Guo:2025pea,Wang:2026gwi}. The cloud can in turn modify the orbit~\cite{Duque:2023seg,Tomaselli:2024dbw,Xu:2026cky,Xu:2026aic}. Resonant transitions induced by the companion can themselves emit GWs~\cite{Kyriazis:2025fis,Peng:2025zca}, while incident GWs can stimulate transitions between bound levels~\cite{Liu:2024mzw,An:2026ugw,Lyu:2026mbv}. Electromagnetic probes include changes in BH shadows and photon rings~\cite{Chen:2022nbb,Chen:2022kzv} and, for axions coupled to photons, polarization rotation~\cite{Chen:2019fsq,Chen:2021lvo,Chen:2022oad,Ai:2026lji}.

Interactions with other particle species can modify the growth and saturation of superradiant clouds~\cite{Fukuda:2019ewf,Zhu:2025enp,Lyu:2025nsd} and even lead to the formation of particle rings around the BH~\cite{Lyu:2025lue}. The bosons' self-interactions can also affect cloud formation and evolution. For axions, self-interactions can populate bound states through the relaxation of ambient axion waves~\cite{Li:2026dls}. In superradiant clouds, a quartic axion self-interaction can scatter particles between bound levels and eject others to infinity~\cite{Baryakhtar:2020gao,Witte:2024drg}. Several levels can then coexist in quasi-equilibrium~\cite{Cannizzaro:2026qgf}, suppressing annihilation and generating new GW transition lines~\cite{Baryakhtar:2020gao}. Self-interactions can consequently suppress the stochastic GW background from scalar annihilations~\cite{Guo:2026yiz}.

Even in the absence of nongravitational interactions, the cloud's self-gravity shifts the frequencies of the bound levels~\cite{Siemonsen:2019ebd,May:2024npn,Kim:2025wwj}. Recent work has shown that self-gravity can also change their occupations through gravitational $2\to2$ scattering~\cite{Foster:2026nuz,Boskovic:2026boh,Zhong:2026hci}. In this process, two bound particles scatter into a bound daughter and a driven partner wave. Absorption of the partner wave by the BH or its escape to infinity allows a net transfer of particles. In scalar clouds this process can dominate the decay after saturation.

Whether clouds of ultralight vector bosons undergo similar depletion directly affects the prospects for continuous-GW searches~\cite{Jones:2024fpg,LIGOScientific:2025csr}. The fastest-growing vector mode differs from its scalar counterpart in two ways. At leading order (LO) in $\alpha$, the scalar mode is a $2\mathrm{p}$ state with orbital angular momentum $\ell=1$, whereas the vector ground state is a $1\mathrm{s}$ state with $\ell=0$. In the latter, the spin of the field carries all the angular momentum~\cite{Baumann:2019eav}. This difference changes the scattering selection rules. At weak coupling the vector ground state also grows more rapidly by superradiance and decays more rapidly by GW annihilation~\cite{Baryakhtar:2017ngi,Siemonsen:2019ebd}. The shorter annihilation lifetime may leave too little time for scattering to deplete the cloud~\cite{Blas:2026jza}. Excited vector levels, however, annihilate much more slowly, raising the question of whether self-gravity reshapes the later stages of spin extraction.

\begin{figure*}[t]
\centering
\includegraphics[width=\textwidth]{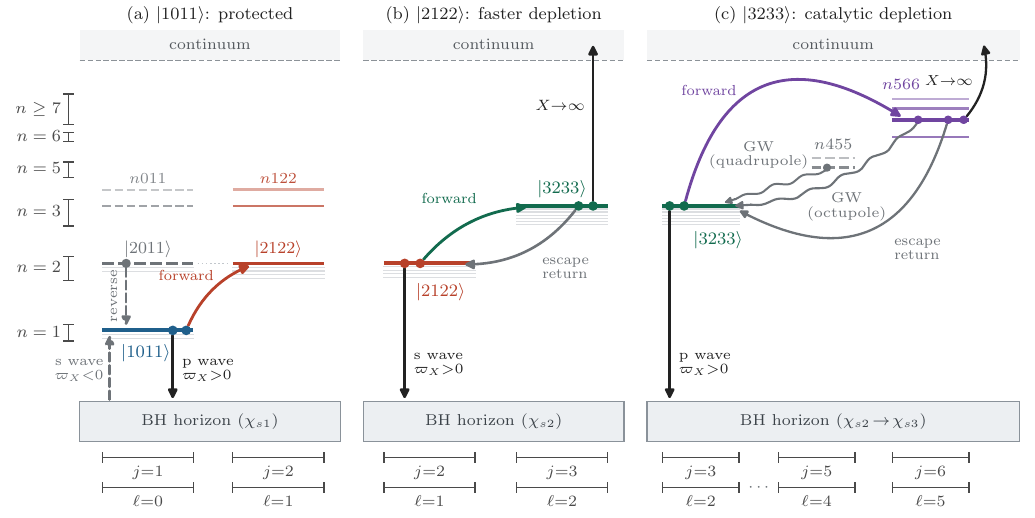}
\caption{Scattering and GW transitions between vector levels $\ket{n\ell jm}$ (spacings not to scale). Here $n$ is the principal quantum number, $\ell$ and $j$ are the orbital and total angular momenta, and $m$ is the axial projection. Dots mark incoming bound particles. Black arrows trace the partner wave $X$ into the BH or to infinity; wavy arrows indicate GW emission. The spins $\chi_{s1},\chi_{s2},\chi_{s3}$ correspond to saturation of $\ket{1011}$, $\ket{2122}$ and $\ket{3233}$, respectively. For a wave of angular frequency $\omega_X$ and azimuthal number $m_X$, $\varpi_X=\omega_X-m_X\Omega_H$ is its frequency in the frame rotating with the horizon at angular velocity $\Omega_H$. (a) The BH absorbs the p wave ($\varpi_X>0$) but amplifies the s wave ($\varpi_X<0$), returning particles to $\ket{1011}$ (dashed arrows). (b) At the lower spin $\chi_{s2}$, absorption of an s wave feeds $\ket{3233}$. Two $\ket{3233}$ particles can scatter into $\ket{2122}$ and an escaping wave. (c) Rapid quadrupole emission inhibits growth of $\ket{n455}$. The slower octupole return allows $\ket{n566}$ to grow. One daughter can return to $\ket{3233}$ by GW emission, or two can scatter into $\ket{3233}$ and an escaping wave.}
\label{fig:schematic}
\end{figure*}

In this work, we solve the sourced Proca equation on Kerr to compute the dominant gravitational $2\to2$ scattering rates in clouds of a real vector field. Most of the cloud lies in the weak-field region, but absorption probes the strong field near the horizon. This motivates a hybrid treatment along the lines of Ref.~\cite{Boskovic:2026boh} for scalar clouds. We retain a Newtonian interaction kernel, including BH recoil, while Kerr quasibound modes determine the spatial profile and driving frequency of the source. The particle flux carried by the driven partner wave through the horizon or out to infinity determines the scattering rate. For uncalibrated channels we use nonrelativistic (NR) rates computed with hydrogenic wave functions and Bohr energies. We combine both sets of rates to evolve the level occupations together with the mass and spin of the isolated BH.

We find that the vector ground-state cloud decays at nearly the free-field rate, whereas self-gravitational scattering competes with GW annihilation in the next stage of spin extraction. At the saturation spin of $\ket{1011}$, the BH amplifies the s-wave partners ($\ell=0$) allowed by the leading-order selection rules, reversing the transfer and returning particles to $\ket{1011}$ [Fig.~\ref{fig:schematic}(a)]. The leading channels that deplete the ground state instead produce a p-wave partner ($\ell=1$), which the BH absorbs. Even with the estimated Kerr enhancements, these channels are too slow to deplete an appreciable fraction of the cloud over its annihilation lifetime. At the lower spin where $\ket{2122}$ saturates, the BH absorbs an s wave with the same angular quantum numbers as the amplified wave in Fig.~\ref{fig:schematic}(a). Pairs of $\ket{2122}$ particles can thus feed $\ket{3233}$ [Fig.~\ref{fig:schematic}(b)]. Two $\ket{3233}$ particles can scatter back into $\ket{2122}$ and an escaping wave. These processes maintain a small $\ket{3233}$ population while accelerating the decay of $\ket{2122}$.

As the $\ket{3233}$ cloud grows by superradiance, self-gravity can deplete it through higher bound levels even when their occupations remain small. Pairs of $\ket{3233}$ particles can scatter into a higher level such as $\ket{7566}$ and a partner wave absorbed by the BH [Fig.~\ref{fig:schematic}(c)]. A single daughter can return to $\ket{3233}$ by emitting a GW, or two daughters can scatter into one $\ket{3233}$ particle and an escaping vector wave. In either case, fewer particles return to $\ket{3233}$ than were consumed in producing the daughters. Repeated cycles can therefore remove a substantial fraction of the cloud without building up a large daughter population. We call this process \emph{catalytic depletion}. Related cycles occur in scalar clouds~\cite{Foster:2026nuz,Boskovic:2026boh,Zhong:2026hci,Benabou:2026dqi}. In our examples, rapid quadrupole emission suppresses the growth of $\ket{n455}$, whereas slower octupole emission allows successive $\ket{n566}$ overtones to sustain the depletion of $\ket{3233}$.

Scattering can weaken annihilation lines while brightening transitions between coexisting levels. In the two examples in which $\ket{3233}$ extracts appreciable spin, the $3233\to2122$ transition reaches the highest peak power among GW transitions. Scattering sustains the weaker $7566\to3233$ line long enough for it to overtake $3233\to2122$ in cumulative radiated energy.

The rest of this paper is organized as follows. Sections~\ref{sec:kerr} and~\ref{sec:setup} derive the scattering rates and incorporate them into the coupled evolution of the cloud and the BH. Sections~\ref{sec:protection}, \ref{sec:2122} and~\ref{sec:3233} explain ground-state protection, two-level depletion and catalytic depletion, respectively. Section~\ref{sec:obs} examines the resulting GW signals and BH spin evolution. Section~\ref{sec:robustness} discusses the implications and limitations of our results.

\section{Vector bound states and self-gravitational scattering}
\label{sec:kerr}

The bound-state spectrum determines which levels can extract energy and angular momentum from a rotating BH. It also determines the frequency at which interference between two levels modulates the cloud's gravitational potential. This modulation can drive a wave into the BH or out to infinity, transferring particles between bound levels. We first describe the Proca bound states and their superradiant growth on a fixed Kerr background. We then include the cloud's self-gravity and derive the scattering rates from the fluxes of the driven waves.

\subsection{Proca bound states and superradiance}
\label{sec:setup-field}

We consider a real Proca field $A_\mu$ of mass $\mu$ minimally coupled to gravity. With $\hbar=c=1$ and signature $(-,+,+,+)$, the action is
\begin{equation}
 S=\int\dd^4x\sqrt{-g}\left[\frac{R}{16\pi G}-\frac14 F_{\mu\nu}F^{\mu\nu}-\frac12\mu^2 A_\mu A^\mu\right],
\label{eq:action}
\end{equation}
where $F_{\mu\nu}=\partial_\mu A_\nu-\partial_\nu A_\mu$. The Proca equation $\nabla_\nu F^{\nu\mu}=\mu^2 A^\mu$ implies the Lorenz constraint $\nabla_\mu A^\mu=0$, leaving three physical polarizations. We describe the BH by its mass $M$, angular momentum $J$ and dimensionless spin $\chi=J/(GM^2)$. For cloud masses $M_c\lesssim0.1M$ we take the background to be Kerr.

The coupling $\alpha=GM\mu$ fixes the ratio of the gravitational radius $r_g$ to the Bohr radius $r_{\rm B}$:
\begin{equation}
 r_g=GM,\quad r_{\rm B}=\frac{1}{\mu\alpha},\quad
 \frac{r_g}{r_{\rm B}}=\alpha^2 .
\label{eq:units}
\end{equation}
A bound state with principal quantum number $n$ has characteristic radius $r_c\sim n^2r_{\rm B}$ and orbital speed $v\sim\alpha/n$. For the couplings $\alpha\lesssim0.2$ considered here, $GM/r_c\sim v^2\sim\alpha^2/n^2\ll1$. We can therefore describe the bulk of the cloud in the nonrelativistic limit of the Proca equation, in which the bound states have a hydrogenic spectrum.

In weak-field Cartesian coordinates $\mathbf r$, we separate the rest-mass oscillation from the slowly varying complex envelope $\Psi^\mu$:
\begin{equation}
 A^\mu(t,\mathbf r)=\frac{1}{\sqrt{2\mu}}
 \left[\Psi^\mu(t,\mathbf r)e^{-i\mu t}+{\rm c.c.}\right].
\label{eq:nr-field}
\end{equation}
For low-lying modes the envelope varies over distances of order $(\mu\alpha)^{-1}$ and times of order $(\mu\alpha^2)^{-1}$. The Lorenz constraint gives $\Psi^0\simeq-i\nabla\cdot\boldsymbol\Psi/\mu$, so $|\Psi^0|\sim\alpha|\boldsymbol\Psi|$. In the absence of self-gravity the spatial envelope obeys the Schr\"odinger equation at leading order~\cite{Baryakhtar:2017ngi,Baumann:2019eav},
\begin{equation}
 i\partial_t\boldsymbol\Psi=
 \left(-\frac{\nabla^2}{2\mu}-\frac{\alpha}{r}\right)\boldsymbol\Psi .
\label{eq:schrodinger}
\end{equation}

With $\tilde{\mathbf r}=\mathbf r/r_{\rm B}$ [Eq.~\eqref{eq:units}], the Hamiltonian in Eq.~\eqref{eq:schrodinger} takes the form $H_0=\mu\alpha^2 h_0$, where $h_0=-\tilde\nabla^2/2-1/\tilde r$ is dimensionless. We label each bound state $\ket{n\ell jm}$ by $a=(n,\ell,j,m)$. Its dimensionless wave function satisfies $h_0\boldsymbol\psi_a=-\boldsymbol\psi_a/(2n_a^2)$.

The hydrogenic spectrum is real. On Kerr, exchange with the horizon makes the quasibound frequencies complex, $\tilde\omega_a=\omega_a+i\Gamma_a/2$. At fixed $M$ and $\chi$, we expand the bound cloud in hydrogenic modes, using only $\omega_a$ in the phase:
\begin{equation}
 \boldsymbol\Psi=r_{\rm B}^{-3/2}\sum_a c_a(t)\,e^{-i(\omega_a-\mu)t}
 \boldsymbol\psi_a(\tilde{\mathbf r}) .
\label{eq:modes}
\end{equation}
Normalizing the modes by $\int\dd^3\tilde r\,\boldsymbol\psi_a^*\!\cdot\boldsymbol\psi_b=\delta_{ab}$ gives $\int\dd^3r\,|\boldsymbol\Psi|^2=\sum_a N_a$ with occupations $N_a=|c_a|^2$. In units of $\mu\alpha^2$ the binding energy is $\epsilon_a=(\omega_a-\mu)/(\mu\alpha^2)\simeq-1/(2n_a^2)$. Fine and hyperfine structure enter $\omega_a/\mu$ at orders $\alpha^4$ and $\chi\alpha^5$, respectively~\cite{Baumann:2019eav}.

Coupling orbital angular momentum $\ell$ to spin one gives a state of total angular momentum $j$ and axial projection $m$~\cite{Baumann:2019eav}:
\begin{equation}
 \boldsymbol\psi_{n\ell jm}=R_{n\ell}\!\sum_{m_s}\!
 \langle 1\,m_s;\ell\,m{-}m_s|j\,m\rangle
 Y_{\ell,m-m_s}\boldsymbol\chi^{m_s} .
\label{eq:vsh}
\end{equation}
Here $R_{n\ell}$ is the hydrogenic radial function and $m_s$ labels the polarizations $\boldsymbol\chi^{\pm1}=\mp(\hat{\mathbf x}\pm i\hat{\mathbf y})/\sqrt{2}$ and $\boldsymbol\chi^0=\hat{\mathbf z}$. For stretched states, $j=m=\ell+1$, only $m_s=+1$ contributes:
\begin{equation}
\begin{gathered}
 \ket{1011}=R_{10}Y_{00}\boldsymbol\chi^{+1},\qquad
 \ket{2122}=R_{21}Y_{11}\boldsymbol\chi^{+1},\\
 \ket{3233}=R_{32}Y_{22}\boldsymbol\chi^{+1} .
\end{gathered}
\label{eq:stretched}
\end{equation}
The ground state has $\ell=0$ and carries all its angular momentum in its polarization.

The hydrogenic Hamiltonian determines the leading real part of the bound-state frequencies. The growth or decay rate $\Gamma_a=2\,\mathrm{Im}\,\tilde\omega_a$, however, is set by the flux through the BH horizon. For a free classical mode, $e^{-i\tilde\omega_a t}$ gives $c_a(t)\propto e^{\Gamma_a t/2}$ in Eq.~\eqref{eq:modes} and hence $N_a(t)\propto e^{\Gamma_a t}$. At small $\alpha$, matching the nonrelativistic bound state to an ingoing solution near the outer horizon at $r_+=\rp r_g$, with $\rp=1+\sqrt{1-\chi^2}$, gives~\cite{Baumann:2019eav}
\begin{equation}
\begin{aligned}
 \Gamma_{n\ell jm}&\simeq\frac{2C_{n\ell j}}{GM}\,g_{jm}d_{jm}\,\alpha^{2\ell+2j+5},\\
 d_{jm}&=m\chi-2\rp GM\omega_{n\ell jm},\\
 g_{jm}&=\prod_{k=1}^{j}\left[k^2(1-\chi^2)+d_{jm}^2\right],
\end{aligned}
\label{eq:sr-rate}
\end{equation}
with $C_{101}=2$ and $C_{212}=1/1728$. For horizon angular velocity $\Omega_H=\chi/(2\rp GM)$, $d_{jm}=2\rp GM(m\Omega_H-\omega_a)$. The mode grows by superradiance for $\omega_a<m\Omega_H$ ($\Gamma_a>0$) and decays by absorption for $\omega_a>m\Omega_H$ ($\Gamma_a<0$). Spin extraction by this mode ceases at corotation, $\omega_a=m\Omega_H$. For the leading stretched state $a$ at each $m>0$, inverting this condition gives the saturation spin $\chi_{sm}=4mGM\omega_a/[m^2+4(GM\omega_a)^2]$, with $\omega_a$ evaluated at saturation.

At high spin, far from corotation, the growth rates of $\ket{1011}$ and $\ket{2122}$ scale as $\alpha^7/(GM)$ and $\alpha^{11}/(GM)$, respectively. Near corotation, however, $m\Omega_H-\omega_a$ approaches zero, and even a small relativistic shift in $\omega_a$ can reverse the sign of $\Gamma_a$. We therefore calibrate $\omega_a$ and $\Gamma_a$ for the modes in Eq.~\eqref{eq:stretched} to the Kerr Proca spectrum~\cite{Frolov:2018ezx,Dolan:2018dqv,Percival:2020skc}, preserving $\Gamma_a=0$ at corotation. In the numerical evolution of Sec.~\ref{sec:setup-overview} we also calibrate $\ket{4344}$ and use the small-$\alpha$ spectrum for the remaining levels~\cite{Baumann:2019eav}.

\subsection{Newtonian self-gravity and BH recoil}
\label{sec:setup-density}

The bound modes in Eq.~\eqref{eq:schrodinger} evolve independently in the potential of the BH. The cloud's own gravitational potential couples these modes. At the cloud radius $r_c$ its magnitude is of order $GM_c/r_c$, a fraction $M_c/M$ of the BH potential, so we treat self-gravity perturbatively. Since the bulk of the cloud lies in the weak field and moves nonrelativistically, we retain the Newtonian interaction at leading order~\cite{Foster:2026nuz,Boskovic:2026boh}.

To determine the source of this potential, we start from the energy density of the real Proca field in Eq.~\eqref{eq:nr-field}. At leading order in the weak field,
\begin{equation}
 T_{00}=\tfrac12\bigl(\mathbf E^2+\mathbf B^2+\mu^2\mathbf A^2+\mu^2 A_0^2\bigr),
 \label{eq:t00}
\end{equation}
where $\mathbf E=-\partial_t\mathbf A-\nabla A^0$ and $\mathbf B=\nabla\times\mathbf A$. We average over $\mu^{-1}\ll\Delta t\ll(\mu\alpha^2)^{-1}$ to remove the oscillations at $2\mu$ while retaining the beats between levels. Since the time derivative acts predominantly on $e^{-i\mu t}$, the electric and spatial mass terms each contribute $\mu|\boldsymbol\Psi|^2/2$. Spatial gradients and the temporal component give relative corrections of order $\alpha^2$. Substituting the mode expansion~\eqref{eq:modes} into the averaged energy density gives
\begin{equation}
 \begin{aligned}
 \rho&=\mu|\boldsymbol\Psi|^2\\
 &=\frac{\mu}{r_{\rm B}^3}\sum_{a,b} c_a^*c_b\,e^{-i(\omega_b-\omega_a)t}
       \boldsymbol\psi_a^*\!\cdot\boldsymbol\psi_b .
 \end{aligned}
 \label{eq:density}
\end{equation}
At fixed occupations the diagonal terms generate a stationary potential that shifts the level frequencies~\cite{Siemonsen:2019ebd,May:2024npn}. The off-diagonal terms describe interference between levels. To see which components can interfere, write $\boldsymbol\psi_a=\sum_s\psi_{a,s}\boldsymbol\chi^s$ in the polarization basis of Eq.~\eqref{eq:vsh}. Since $(\boldsymbol\chi^s)^*\!\cdot\boldsymbol\chi^{s'}=\delta_{ss'}$, the local product in Eq.~\eqref{eq:density} is
\[
 \boldsymbol\psi_a^*\!\cdot\boldsymbol\psi_b
 =\sum_{s=-1}^{1}\psi_{a,s}^*\psi_{b,s}.
\]
Only equal spin projections contribute. The two orbital projections in each term are therefore $m_a-s$ and $m_b-s$, so the interference density has azimuthal number $m_b-m_a$.

The cloud potential obeys $\nabla^2\Phi=4\pi G\rho$ and accelerates the BH at $\mathbf a_{\BH}=-\nabla\Phi(t,\mathbf 0)$. In the frame centered on the accelerating BH, the inertial potential per unit mass is $\mathbf a_{\BH}\cdot\mathbf r$. Including both potentials, Eq.~\eqref{eq:schrodinger} becomes~\cite{Foster:2026nuz,Boskovic:2026boh}
\begin{equation}
 \begin{aligned}
 i\partial_t\boldsymbol\Psi&=(H_0+\mu\Phi_{\rm eff})\boldsymbol\Psi,\\
 \Phi_{\rm eff}(t,\mathbf r)&=\Phi(t,\mathbf r)-\mathbf r\cdot\nabla\Phi(t,\mathbf 0).
 \end{aligned}
 \label{eq:bh-frame}
\end{equation}
The recoil term cancels the spatially uniform acceleration $-\nabla\Phi(t,\mathbf 0)$. Since the subtracted potential is linear in $\mathbf r$, it affects only the dipole of $\Phi$ and leaves the part of the dipole that varies nonlinearly with radius. For dipole transitions the recoil and direct terms can be of the same order~\cite{Foster:2026nuz,Boskovic:2026boh}. We evaluate both the source and the absorption of the driven wave in the BH rest frame (see Appendix~\ref{app:newtonian} for the equivalent center-of-mass description).

To isolate the coupling between individual levels, we decompose $\Phi_{\rm eff}$ into contributions from each pair of modes in Eq.~\eqref{eq:density}. In the Poisson integral $\Phi(t,\mathbf r)=-G\int\dd^3y\,\rho(t,\mathbf y)/|\mathbf r-\mathbf y|$, rescaling lengths by $r_{\rm B}$ gives a common factor $G\mu/r_{\rm B}=\alpha^2\mu/M$. Thus, in the same Bohr units as $h_0$ and with $q\equiv\mu/M=\alpha/(GM^2)$,
\begin{equation}
 \begin{aligned}
 \frac{\Phi_{\rm eff}}{\alpha^2}
 &=q\sum_{a,b}c_a^*c_b\,e^{-i(\omega_b-\omega_a)t} V_{ab},\\
 V_{ab}&=V^{\rm N}_{ab}-\tilde{\mathbf r}\cdot\tilde\nabla V^{\rm N}_{ab}(0),\\
 V^{\rm N}_{ab}&=-\int\dd^3\tilde y\,
 \frac{(\boldsymbol\psi_a^*\!\cdot\boldsymbol\psi_b)(\tilde{\mathbf y})}
 {|\tilde{\mathbf r}-\tilde{\mathbf y}|} .
 \end{aligned}
 \label{eq:vab}
\end{equation}
Here $V^{\rm N}_{ab}$ is the potential of the interference density $\boldsymbol\psi_a^*\!\cdot\boldsymbol\psi_b$ in Bohr units, and $V_{ab}$ includes recoil. For $\omega_a\ne\omega_b$ the corresponding term in Eq.~\eqref{eq:vab} oscillates at $\omega_b-\omega_a$. In the interaction $\mu\Phi_{\rm eff}\boldsymbol\Psi$ of Eq.~\eqref{eq:bh-frame}, this term multiplies mode $c$ of Eq.~\eqref{eq:modes} to produce a source proportional to
\[
 c_a^*c_bc_c\,V_{ab}\boldsymbol\psi_c\,
 e^{-i(\omega_b+\omega_c-\omega_a-\mu)t}.
\]
The potential carries azimuthal number $m_b-m_a$ and mode $c$ adds $m_c$. Restoring the carrier $e^{-i\mu t}$ in Eq.~\eqref{eq:nr-field}, we find that the driven wave $X$ has frequency and azimuthal number
\begin{equation}
 \omega_X=\omega_b+\omega_c-\omega_a,\qquad
 m_X=m_b+m_c-m_a .
\label{eq:conservation}
\end{equation}
In particle language these relations express conservation of energy and axial angular momentum in the scattering channel $b+c\leftrightarrow a+X$, where $a$, $b$ and $c$ are bound levels and $X$ is the partner wave.

Let $\mathbf X$ denote the dimensionless spatial profile of the response at $\epsilon_X=(\omega_X-\mu)/(\mu\alpha^2)=\epsilon_b+\epsilon_c-\epsilon_a$. To first order in the gravitational perturbation, Eq.~\eqref{eq:bh-frame} gives the driven wave equation, its source $\mathbf S$ and the corresponding envelope $\boldsymbol\Psi_X$:
\begin{equation}
 \begin{gathered}
 (\epsilon_X-h_0)\mathbf X=\mathbf S,\\
 \mathbf S=\begin{cases}
 V_{ab}\boldsymbol\psi_c+V_{ac}\boldsymbol\psi_b, & b\ne c,\\
 V_{ab}\boldsymbol\psi_b, & b=c,
 \end{cases}\\
 \boldsymbol\Psi_X=r_{\rm B}^{-3/2}q c_a^*c_bc_c\,e^{-i(\omega_X-\mu)t}\,\mathbf X .
 \end{gathered}
 \label{eq:source}
\end{equation}
For $b\ne c$, interchanging $b$ and $c$ leaves both $\omega_X$ and $m_X$ unchanged, so the two contributions to $\mathbf S$ add coherently. For $b=c$ the mode sum contains only one such term. The source fixes which waves can be excited, but the net transfer between levels depends on the flux carried by the response.

\subsection{Scattering rates in the nonrelativistic limit}
\label{sec:setup-rates}

The wave driven by Eq.~\eqref{eq:source} can exchange particles with the BH or carry them to infinity. To establish a baseline for the Kerr calculation in Sec.~\ref{sec:kerr-current}, we first evaluate both rates in the nonrelativistic limit, following the treatment of scalar clouds~\cite{Foster:2026nuz,Boskovic:2026boh}. In this limit an outgoing Coulomb wave describes escape, while a point absorber represents the interaction with the horizon.

We call $b+c\to a+X$ the forward process: two particles from the donor levels $b,c$ produce a bound daughter in $a$ and a partner wave $X$. For $\omega_X>\mu$ the partner can propagate to infinity. For $\omega_X<\mu$ it decays exponentially at large radius, so the horizon alone determines the direction of transfer.

At weak coupling, $r_+/r_{\rm B}=\rp\alpha^2\ll1$. This separation of scales allows us to describe the response of the BH by a local absorption coefficient for each partial wave, fixed by matching to the near-horizon solution as in Eq.~\eqref{eq:sr-rate}. In this point-absorber approximation the horizon flux has the sign of the frequency in the co-rotating frame,
\begin{equation}
 \varpi_X=\omega_X-m_X\Omega_H .
 \label{eq:varpi}
\end{equation}
For $\varpi_X>0$ the BH absorbs the partner, driving the reaction forward. For $\varpi_X<0$ superradiant amplification reverses the transfer: one particle leaves $a$ and two return to the donors. When both donors occupy the same saturated level $b$, substituting $\Omega_H=\omega_b/m_b$ and $\omega_X=2\omega_b-\omega_a$ into Eq.~\eqref{eq:varpi} gives the condition for absorption,
\begin{equation}
 \omega_a<\omega_b\left(2-\frac{m_X}{m_b}\right).
 \label{eq:direction}
\end{equation}
For a transition to a higher-frequency level ($\omega_a>\omega_b$), the partner carries less energy than either donor. At saturation it must also carry less axial angular momentum to be absorbed: for $m_b>0$, Eq.~\eqref{eq:direction} requires $m_X\le m_b-1$.

Figure~\ref{fig:schematic} illustrates the consequence for the two leading partial waves. At saturation of $\ket{1011}$ the BH amplifies the $m_X=1$ s wave but absorbs the axisymmetric p wave [panel (a)]. At the lower saturation spin of $\ket{2122}$, absorption of an $m_X=1$ s wave feeds $\ket{3233}$ [panel (b)]. Once $\ket{3233}$ saturates, both waves can be absorbed, with the p wave feeding the $\ket{n566}$ levels in panel (c).

Each forward event produces one bound daughter and one partner quantum. For a stationary response the net production rate of daughters by stimulated scattering is therefore $\left.\dot N_a\right|_{\rm sc,stim}=F_{N,H}+F_{N,\infty}$, where $F_{N,H}$ is the net number flux into the BH and $F_{N,\infty}$ is the outgoing number flux at infinity. Superradiant amplification contributes negatively to $F_{N,H}$. We use $X_H$ and $X_\infty$ to distinguish the horizon and escape branches of a scattering channel.

Both fluxes are quadratic in the driven field $\boldsymbol\Psi_X$. In Eq.~\eqref{eq:source} the bound-state amplitudes enter this field through the common factor $q c_a^*c_bc_c$. Since $N_a=|c_a|^2$, the occupation dependence of either flux is
\[
 |q c_a^*c_bc_c|^2=q^2N_aN_bN_c=N_a\sigma_b\sigma_c,
\]
where $\sigma_a\equiv\mu N_a/M=qN_a$ is the instantaneous mass fraction of level $a$. At given donor populations and BH parameters, the stimulated contribution to $\dot N_a$ is thus linear in $N_a$. Dividing by $N_a$, we define the dimensionless scattering coefficients $\kappa$ and $c_\infty$ by
\begin{equation}
 \begin{aligned}
 \frac{F_{N,H}}{N_a}&=\kappa\,\mu\alpha^7\sigma_b\sigma_c ,\\
 \frac{F_{N,\infty}}{N_a}&=c_\infty\,\mu\alpha^2\sigma_b\sigma_c .
 \end{aligned}
 \label{eq:rate-norm}
\end{equation}
The horizon coefficient $\kappa$ can have either sign, whereas $c_\infty\ge0$. We have factored out the Bohr energy scale $\mu\alpha^2$ for escape and the leading vector absorption scale $\mu\alpha^7$ at donor saturation away from partner corotation, derived below. Higher angular momentum barriers and small detunings can further suppress $\kappa$. We use the same normalization for the Kerr calculation in Sec.~\ref{sec:kerr-current}.

For $\epsilon_X>0$ we sum the squared overlaps of the source in Eq.~\eqref{eq:source} with continuum Coulomb states over orthogonal polarizations and partial waves~\cite{Foster:2026nuz}. One polarization contributes
\begin{equation}
 c_\infty^{\rm NR}=2\pi\sum_\ell\left|\int_0^\infty\!\dd\tilde r\,\tilde r\,u_\ell S_\ell\right|^2,
 \label{eq:cinf}
\end{equation}
where $S_\ell$ is the radial source and $u_\ell$ the regular, energy-normalized Coulomb solution for orbital angular momentum $\ell$ (Appendix~\ref{app:newtonian}).

Horizon absorption probes the small-radius behavior of the driven wave. To extract its amplitude, we formally continue the nonrelativistic outer solution to the origin. Let $R_{X,\ell}(\tilde r)$ denote the radial component of $\mathbf X$ for a given $\ell$, orbital projection and polarization. For $\epsilon_X<0$ away from bound-state poles, we select the solution that decays at infinity and is regular at the origin. At small $\tilde r$ it has the form
\[
 R_{X,\ell}(\tilde r)=a_\ell\tilde r^\ell+O(\tilde r^{\ell+1}).
\]
The source $S_\ell$ fixes $a_\ell$ [Eq.~\eqref{eq:app-a-origin}]. Matching the outer solution to an ingoing wave near the horizon relates this coefficient to the horizon flux.

To see how the matching enters, consider a quasibound mode of the homogeneous Proca equation~\cite{Baumann:2019eav}. For a normalized hydrogenic mode with $R_{n\ell}\simeq a_{n\ell}\tilde r^\ell$, the coefficient in Eq.~\eqref{eq:sr-rate} factorizes as $C_{n\ell j}=D_{\ell j}|a_{n\ell}|^2$. The matching factor $D_{\ell j}$ is independent of $n$ [Eq.~\eqref{eq:app-a-dlj}].

In the point-absorber approximation the source changes the outer solution but leaves this matching unchanged at leading order. Projecting the driven wave onto total angular momentum $j$ and axial projection $m_X$ gives the corresponding coefficient $a_{\ell j m_X}$. Since the flux is quadratic in the field, $|a_{\ell j m_X}|^2$ replaces $|a_{n\ell}|^2$ in Eq.~\eqref{eq:sr-rate}. The inward flux per bound particle is $-\Gamma_{n\ell jm}$, so with the normalization of Eq.~\eqref{eq:rate-norm} we obtain
\begin{equation}
 \kappa^{\rm NR}_{\ell j m_X}=
 4\rp D_{\ell j}|a_{\ell j m_X}|^2g_{j m_X}(GM\varpi_X)\alpha^{2\ell+2j-3}.
 \label{eq:point-absorber}
\end{equation}
We evaluate $g_{j m_X}$ of Eq.~\eqref{eq:sr-rate} at $\omega_X$, with $d_{j m_X}=-2\rp GM\varpi_X$. All factors multiplying $\varpi_X$ are nonnegative. Thus, for a nonzero partial wave, the point-absorber flux changes sign at corotation [Eq.~\eqref{eq:varpi}].

At donor saturation away from partner corotation, $GM\varpi_X=O(\alpha)$, giving a rate per daughter particle of order $\mu\alpha^{2\ell+2j+5}\sigma_b\sigma_c$ [Eqs.~\eqref{eq:rate-norm} and~\eqref{eq:point-absorber}]. For spin one, $|\ell-1|\le j\le\ell+1$. Only the s wave with $j=1$ and the p wave with $j=0$ attain the minimum $\ell+j=1$, explaining the $\mu\alpha^7$ scale in Eq.~\eqref{eq:rate-norm}.

The s wave $\boldsymbol\chi^{+1}Y_{00}$ lies entirely in $j=1$, so $a_{011}=a_0=R_{X,0}(0)$. The p wave $\boldsymbol\chi^{+1}Y_{1,-1}$ vanishes at the origin with slope $a_1=R_{X,1}'(0)$ in the BH rest frame, where the prime denotes differentiation with respect to $\tilde r$. Projection onto $j=0$ gives $|a_{100}|^2=|a_1|^2/3$. With $D_{01}=1/2$, $D_{10}=9/2$ and $g_{00}=1$, we obtain
\begin{equation}
 \begin{aligned}
 \kappa_{\mathrm{s}}^{\rm NR}&=2\rp g_{11}\frac{\varpi_X}{\mu}|R_{X,0}(0)|^2,\\
 \kappa_{\mathrm{p}}^{\rm NR}&=6\rp\frac{\omega_X}{\mu}|R_{X,1}'(0)|^2 .
 \end{aligned}
 \label{eq:kappa-leading}
\end{equation}
For the axisymmetric p wave, $\varpi_X=\omega_X>0$, so the BH absorbs it. For the s wave, $\varpi_X=\omega_X-\Omega_H$ can change sign. Equation~\eqref{eq:kappa-leading} thus accounts for the opposite directions of s-wave transfer in Fig.~\ref{fig:schematic}(a) and (b).

\subsection{Kerr corrections to the scattering rates}
\label{sec:kerr-current}

The point-absorber calculation treats the propagation of the partner wave outside the BH nonrelativistically. At finite $\alpha$, relativistic corrections affect both the bound states that source the wave and its propagation. As an example, consider the channel that feeds $\ket{3233}$ in Fig.~\ref{fig:schematic}(b). The source $\mathbf S=V_{3233,2122}\boldsymbol\psi_{2122}$ in Eq.~\eqref{eq:source} drives a partner wave at $\omega_X=2\omega_{2122}-\omega_{3233}$. At saturation of $\ket{2122}$, each partner quantum absorbed by the BH corresponds to one particle added to $\ket{3233}$. To quantify the relativistic corrections, we solve for the driven wave on Kerr and compare its fluxes with the nonrelativistic predictions of Sec.~\ref{sec:setup-rates}.

For any channel $b+c\leftrightarrow a+X$, the frequency and azimuthal number of the partner follow from Eq.~\eqref{eq:conservation}. In Boyer--Lindquist coordinates we decompose its real field into positive- and negative-frequency parts,
\[
 A_X^\mu=\mathcal A^\mu+\overline{\mathcal A^\mu},\qquad
 \mathcal A^\mu\propto e^{-i\omega_X t+im_X\phi}.
\]
The overbar denotes complex conjugation. With $\mathcal F_{\mu\nu}=\nabla_\mu\mathcal A_\nu-\nabla_\nu\mathcal A_\mu$, the positive-frequency field obeys the sourced Proca equation
\begin{equation}
 \nabla_\mu\mathcal F^{\mu\nu}-\mu^2\mathcal A^\nu=-J^\nu ,
 \label{eq:proca-driven}
\end{equation}
where $J^\nu$ is the effective gravitational source. Taking the divergence of Eq.~\eqref{eq:proca-driven} gives $\nabla_\mu\mathcal A^\mu=\nabla_\mu J^\mu/\mu^2$. We use this constraint to eliminate the field divergence and obtain the wave equation on Kerr,
\begin{equation}
 (\Box-\mu^2)\mathcal A_\nu
 =-J_\nu+\frac{1}{\mu^2}\nabla_\nu(\nabla_\mu J^\mu).
 \label{eq:proca-sourced}
\end{equation}

The nonrelativistic calculation in Sec.~\ref{sec:setup-density} gives the three-dimensional source $\mathbf S$, whereas Eq.~\eqref{eq:proca-sourced} requires a four-vector $J^\mu$. We write its Cartesian spatial components as $J^i(t,\mathbf r)=e^{-i\omega_X t}[\mathbf J(\mathbf r)]^i$ for $i=1,2,3$. In the bulk of the cloud, where $GM/r\ll1$ and the bound particles move nonrelativistically, the spatial part of Eq.~\eqref{eq:proca-sourced} must reduce to the driven Schr\"odinger equation~\eqref{eq:source}. Matching the two equations gives (Appendix~\ref{app:kerr})
\begin{equation}
 \mathbf J\simeq-2\mu^2\alpha^2\mathcal N_{abc}\mathbf S,
 \qquad
 \mathcal N_{abc}\equiv\frac{q c_a^*c_bc_c}{\sqrt{2\mu r_{\rm B}^3}} .
 \label{eq:source-embed}
\end{equation}
The normalization $\mathcal N_{abc}$ follows from the relation between the Proca field and its nonrelativistic envelope in Eqs.~\eqref{eq:nr-field} and~\eqref{eq:source}.

This matching fixes only the leading spatial source in the cloud. For our Kerr calculation we use Eq.~\eqref{eq:source-embed} to specify the spatial source throughout the BH exterior and choose $J^T=0$ in horizon-regular coordinates. With $J^\mu$ thus specified, we solve Eq.~\eqref{eq:proca-sourced} for all four components of $\mathcal A_\mu$ on Kerr, retaining the gradient term and imposing retarded boundary conditions (Appendix~\ref{app:kerr}).

To evaluate $\mathbf S$ in Eq.~\eqref{eq:source-embed}, we follow the hybrid treatment of scalar clouds in Ref.~\cite{Boskovic:2026boh}. We retain the Newtonian interaction kernel and BH recoil in Eq.~\eqref{eq:vab}, but replace the hydrogenic wave functions in Eqs.~\eqref{eq:vab} and~\eqref{eq:source} by the spatial envelopes of Kerr quasibound modes~\cite{Frolov:2018ezx,Dolan:2018dqv,Percival:2020skc}. The real parts of the quasibound frequencies determine the driving frequency $\omega_X$ through Eq.~\eqref{eq:conservation}. We thus include relativistic corrections to the bound states and the propagation of the partner wave while neglecting post-Newtonian corrections to the interaction itself.

From the driven field $\mathcal A^\mu$ we can now evaluate the number fluxes $F_{N,H}$ and $F_{N,\infty}$ that determine the scattering coefficients in Eq.~\eqref{eq:rate-norm}. We define the particle-number current of the partner wave in terms of its positive-frequency field as
\begin{equation}
 j_N^\mu\equiv 2\,\mathrm{Im}(\overline{\mathcal A}_\nu\mathcal F^{\mu\nu}).
 \label{eq:current}
\end{equation}
The factor of two ensures that $j_N^T$ reduces to the particle number density $|\boldsymbol\Psi_X|^2$ in the nonrelativistic limit [Eqs.~\eqref{eq:nr-field} and~\eqref{eq:density}]. Integrating the radial component over a surface of constant $r$ gives the outward number flux. With $\Sigma=r^2+(\chi GM)^2\cos^2\theta$, we obtain
\begin{equation}
 \begin{gathered}
 F_N(r)=\int\dd\Omega\,\Sigma j_N^r,\\
 F_{N,H}=-F_N(r_+),\qquad F_{N,\infty}=\lim_{r\to\infty}F_N(r).
 \end{gathered}
 \label{eq:balance}
\end{equation}
The minus sign makes $F_{N,H}$ positive for absorption and negative for superradiant amplification.

\begin{table*}[t]
\caption{Nonrelativistic and hybrid Kerr calculations of self-gravitational scattering rates. Both retain Newtonian self-gravity and BH recoil. The hybrid calculation uses Kerr quasibound states to construct the source and solves the sourced Proca equation on Kerr to determine the scattering rates.}
\label{tab:scattering-methods}
\centering
\small
\begin{tabular*}{\textwidth}{@{\extracolsep{\fill}}lll@{}}
\toprule
Ingredient & Nonrelativistic calculation & Hybrid Kerr calculation \\
\midrule
Self-gravity and BH recoil & Newtonian & Newtonian \\
Bound-state wave functions & Hydrogenic modes & Kerr quasibound modes \\
Driving frequency $\omega_X$ & Bohr spectrum & Real parts of Kerr eigenfrequencies \\
Partner propagation & Coulomb Green function & Sourced Proca equation on Kerr \\
Horizon absorption & Point-absorber approximation & Horizon number flux $F_{N,H}$ \\
Escape to infinity & Coulomb continuum overlap & Outgoing number flux $F_{N,\infty}$ \\
\bottomrule
\end{tabular*}
\end{table*}

To evaluate the escaping flux, it suffices to integrate the current over a finite sphere enclosing the source. Equation~\eqref{eq:proca-driven} implies the continuity equation $\nabla_\mu j_N^\mu=-2\,\mathrm{Im}(\overline{\mathcal A}_\nu J^\nu)$. At fixed BH parameters and occupations, the monochromatic response in each channel gives a stationary current. The net flux $F_N(r)$ is therefore independent of radius outside the source.

At infinity the source vanishes and each escaping quantum carries energy $\omega_X$, so $F_{E,\infty}=\omega_X F_{N,\infty}$. At the horizon, however, the source prescribed by Eq.~\eqref{eq:source-embed} can have $J^r\ne0$. Averaging the stress-energy tensor over one wave period gives the energy flux into the BH (Appendix~\ref{app:kerr}),
\begin{equation}
 F_{E,H}=\omega_X F_{N,H}
 +2\,\mathrm{Re}\!\int_{r_+}\!\dd\Omega\,\Sigma J^r\overline{\mathcal A}_T .
 \label{eq:energy-flux}
\end{equation}
The net scattering rate counts partner quanta. Thus $\kappa$ in Eq.~\eqref{eq:rate-norm} follows from $F_{N,H}$, whereas $F_{E,H}/\omega_X$ also includes the surface contribution from $J^r$.

In the point-absorber limit, $\varpi_X$ fixes the sign of $F_{N,H}$ (Sec.~\ref{sec:setup-rates}). With a source at the horizon, surface terms in the energy and angular momentum fluxes preclude this inference in general. We therefore determine the direction of transfer directly from $F_{N,H}$ in Eq.~\eqref{eq:balance}.

At fixed BH parameters and driving frequency, the field $\mathcal A^\mu$ depends linearly on $J^\mu$ and hence on $\mathcal N_{abc}$ [Eqs.~\eqref{eq:proca-sourced} and~\eqref{eq:source-embed}]. Since the current in Eq.~\eqref{eq:current} is quadratic in the field, both number fluxes in Eq.~\eqref{eq:balance} are proportional to $|\mathcal N_{abc}|^2=N_a\sigma_b\sigma_c/(2\mu r_{\rm B}^3)$. Relativistic corrections thus preserve the occupation dependence of the stimulated rates in Eq.~\eqref{eq:rate-norm}. From the fluxes of the driven Kerr solution we obtain
\[
 \kappa^{\rm Kerr}=\frac{F_{N,H}}{N_a\sigma_b\sigma_c\,\mu\alpha^7},
 \quad
 c_\infty^{\rm Kerr}=\frac{F_{N,\infty}}{N_a\sigma_b\sigma_c\,\mu\alpha^2}.
\]
At small $\alpha$, the leading absorption channels recover the point-absorber results of Eq.~\eqref{eq:kappa-leading}, while the escape coefficients reduce to the Coulomb overlaps of Eq.~\eqref{eq:cinf} (Appendix~\ref{app:kerr}).

Table~\ref{tab:scattering-methods} summarizes the nonrelativistic and hybrid Kerr calculations. To quantify the relativistic corrections, we compare each channel at the same coupling and BH spin. For nonzero reference rates we define the horizon and escape factors
\begin{equation}
 K_H=\frac{\kappa^{\rm Kerr}}{\kappa^{\rm NR}},\qquad
 K_\infty=\frac{c_\infty^{\rm Kerr}}{c_\infty^{\rm NR}} .
 \label{eq:kerr-factors}
\end{equation}
For the horizon factor $K_H$, the reference coefficient $\kappa^{\rm NR}$ is the contribution of the leading Newtonian partial wave in Eq.~\eqref{eq:kappa-leading}. We write $K_{H,\mathrm p}$ for $1011+1011\to2122+X_H$ and $K_{H,\mathrm s}$ for $2122+2122\to3233+X_H$. The corresponding leading waves have $(\ell_X,j_X,m_X)=(1,0,0)$ and $(0,1,1)$, respectively.

The numerator of $K_H$ comes from the horizon flux of the driven Kerr field without projection onto a single partial wave. Kerr propagation can mix different $\ell_X$ and $j_X$ while preserving the azimuthal number and parity of the source. To correct a rate already summed over partial waves, we use $K_{H,\mathrm{full}}\equiv\kappa^{\rm Kerr}/\kappa_{\rm full}^{\rm NR}$. The numerator is unchanged, but $\kappa_{\rm full}^{\rm NR}$ sums all Newtonian partial waves excited by the same source.

\begin{figure}[t]
\centering
\includegraphics[width=\columnwidth]{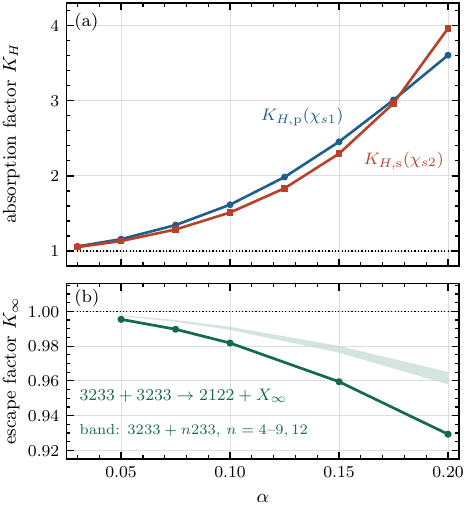}
\caption{Relativistic corrections to self-gravitational scattering in vector clouds. (a) Horizon absorption factors $K_H$ for $1011+1011\to2122+X_H$ (blue circles) and $2122+2122\to3233+X_H$ (red squares), normalized to the leading Newtonian partial waves of Eq.~\eqref{eq:kappa-leading} at the respective saturation spins $\chi_{s1}(\alpha)$ and $\chi_{s2}(\alpha)$. (b) Escape factors $K_\infty$ for $3233+n233\to2122+X_\infty$ at $\chi_{s2}$ for $0.05\le\alpha\le0.20$. The solid curve corresponds to identical donors ($n=3$). The band spans the mixed returns with $n=4$--$9$, supplemented by $n=12$ to test the dependence on higher overtones.}
\label{fig:kerr}
\end{figure}

Figure~\ref{fig:kerr} compares the Kerr corrections to absorption and escape in vector clouds. Panel (a) shows the two leading absorption channels in Fig.~\ref{fig:schematic}(a,b), while panel (b) shows the escape processes that repopulate $\ket{2122}$.

For identical donors the stimulated rate per daughter scales as $N_b^2$ [Eq.~\eqref{eq:rate-norm}]. We therefore evaluate vector absorption at saturation, when the cloud is dense. At each $\alpha$ we use Kerr frequencies in the corotation condition of Sec.~\ref{sec:setup-field} to obtain the saturation spins $\chi_{s1}$ of $\ket{1011}$ and $\chi_{s2}$ of $\ket{2122}$.

From $\alpha=0.03$ to $0.20$, $K_{H,\mathrm p}(\chi_{s1})$ (blue circles) rises from $1.06$ to $3.61$ and $K_{H,\mathrm s}(\chi_{s2})$ (red squares) from $1.05$ to $3.96$ [Fig.~\ref{fig:kerr}(a)]. At $\alpha=0.20$ both rates approach four times their leading-order values despite the largely nonrelativistic cloud.\footnote{The relativistic correction to driven absorption may be estimated from the ratio of the relativistic and leading-order decay rates of a bound state with the same angular quantum numbers. This estimate is motivated by the corresponding behavior in self-interacting scalar clouds (Fig.~21 of Ref.~\cite{Baryakhtar:2020gao}). Figure~\ref{fig:bound-width-test} tests this estimate for the vector s-wave channel.}

The first subleading Newtonian terms are suppressed by $\alpha^2$ for the p wave and $\alpha^4$ for the s wave [Eq.~\eqref{eq:point-absorber}]. At the matched saturation points, summing all partial waves in the denominator reduces the p-wave enhancement by at most $2.6\%$ and leaves the s-wave enhancement unchanged to the precision of Fig.~\ref{fig:kerr}(a).

Enhanced absorption in $2122+2122\to3233+X_H$ feeds $\ket{3233}$ more rapidly. How strongly do relativistic effects modify the competing returns to $\ket{2122}$? Figure~\ref{fig:kerr}(b) shows $K_\infty$ for $3233+n233\to2122+X_\infty$, with identical donors for $n=3$ and a radial overtone for $n>3$. In both cases $m_X=4$ requires $\ell_X\ge3$, so the centrifugal barrier suppresses the horizon flux and we retain only the outgoing flux.

Unlike absorption, escape remains close to its Newtonian rate. At $\chi_{s2}$, $K_\infty$ for identical donors decreases from $0.995$ at $\alpha=0.05$ to $0.929$ at $\alpha=0.20$. The mixed returns (shaded band) lie even closer to unity. Thus at $\alpha=0.20$ relativistic effects enhance the feeding of $\ket{3233}$ by a factor of $3.96$ but reduce the escape rate of a $\ket{3233}$ pair by only $7\%$.

Despite their different orbital angular momenta, the leading p-wave and s-wave partners in Fig.~\ref{fig:kerr}(a) both have $\ell_X+j_X=1$. At the respective saturation spins, the stimulated feeding rates per daughter particle therefore share the same scaling, $\mu\alpha^7\sigma_b^2$ [Eq.~\eqref{eq:point-absorber}], and receive comparable Kerr enhancements. The extent of depletion in each cloud, however, depends on how rapidly the daughter population grows while GW annihilation reduces the supply of parent pairs.

\section{Coupled evolution of the cloud and the BH}
\label{sec:setup}

The scattering rates derived in Sec.~\ref{sec:kerr} depend on the occupations of the participating levels and on the BH mass and spin. As the cloud exchanges energy and angular momentum with the BH, the level frequencies and scattering rates change. We therefore combine self-gravitational scattering with superradiance, absorption, GW transitions and annihilations to obtain coupled equations for the level occupations and the BH mass and angular momentum.

\subsection{Occupation numbers and BH evolution}
\label{sec:setup-evolution}

We specify a scattering channel $\mathcal C$ by its unordered pair of donor levels, its bound daughter and the horizon or escape branch of the partner wave. For example, $\mathcal C=(1011+1011\to2122+X_H)$ belongs to the set $\mathcal H$ of horizon channels. We take the net event rate $R_{\mathcal C}$ to be positive for forward scattering~\cite{Foster:2026nuz}. Absorption and escape give $R_{\mathcal C}>0$, whereas superradiant amplification of the partner gives $R_{\mathcal C}<0$.

Let $\Delta_{\mathcal C}N_a$ denote the change in occupation of level $a$ per forward event~\cite{Boskovic:2026boh,Foster:2026nuz}. In the above example, $\Delta_{\mathcal C}N_{1011}=-2$ and $\Delta_{\mathcal C}N_{2122}=1$. We denote the contribution from superradiance or absorption of level $a$ by $\dot N_a^{\rm SR}$ and the GW transition and annihilation event rates by $R^{\rm tr}_{b\to a}$ and $R^{\rm ann}_{ab}$, respectively. Including annihilations between distinct levels in the equations of Ref.~\cite{Foster:2026nuz} gives
\begin{equation}
\begin{aligned}
 \dot N_a={}&\dot N_a^{\rm SR}+\sum_{\mathcal C}(\Delta_{\mathcal C}N_a)R_{\mathcal C}-2R^{\rm ann}_{aa}\\
 &+\sum_{b\ne a}\left(R^{\rm tr}_{b\to a}-R^{\rm tr}_{a\to b}-R^{\rm ann}_{ab}\right).
\end{aligned}
\label{eq:occupations}
\end{equation}
GW transitions conserve the total bound population $\sum_a N_a$, whereas each annihilation removes two particles and each forward scattering event removes one (Table~\ref{tab:exchange}).

When the receiving levels are highly occupied, stimulated scattering dominates over spontaneous production. The net event rate is then the partner number flux through the corresponding boundary in Eq.~\eqref{eq:rate-norm}. For $b+c\to a+X$, both the nonrelativistic and Kerr calculations give $R_{\mathcal C}=\gamma_{\mathcal C}N_aN_bN_c$ (Sec.~\ref{sec:kerr-current}). Substituting $\sigma_b\sigma_c=q^2N_bN_c$ into Eq.~\eqref{eq:rate-norm} gives
\begin{equation}
 \gamma_{\mathcal C}=\begin{cases}
 q^2\mu\alpha^7\kappa, & \text{horizon},\\
 q^2\mu\alpha^2 c_\infty, & \text{escape}.
 \end{cases}
 \label{eq:rate-coefficients}
\end{equation}
For the horizon branch, $q=\alpha/(GM^2)$ gives $\gamma_{\mathcal C}=\mu\alpha^9\kappa/(GM^2)^2$. For calibrated channels we determine $\kappa$ and $c_\infty$ from the driven Kerr solution of Sec.~\ref{sec:kerr-current}. Other channels retain their Newtonian coefficients. The occupation factors for sparsely populated levels are given in Sec.~\ref{sec:setup-radiation}.
\begin{table}[!tb]
\caption{Changes per event at fixed background. The last column gives the direct transfer to the BH; a negative rate reverses the indicated changes. For identical incoming particles both losses apply to the same level.}
\label{tab:exchange}
\centering
\small
\setlength{\tabcolsep}{3pt}
\begin{tabular}{@{}lcc@{}}
\toprule
Process & $\Delta\sum_a N_a$ & $(\Delta M,\Delta J)$ \\
\midrule
Superradiance of $a$ & $+1$ & $(-\omega_a,-m_a)$ \\
$a+b\to{\rm GW}$ & $-2$ & $(0,0)$ \\
$b\to a+{\rm GW}$ & $0$ & $(0,0)$ \\
$b+c\to a+X_H$ & $-1$ & $(\omega_X,m_X)$ \\
$b+c\to a+X_\infty$ & $-1$ & $(0,0)$ \\
\bottomrule
\end{tabular}
\end{table}

In $1011+1011\to2122+X_H$, the partner has $\omega_X<\mu$ and $m_X=0$ [Eq.~\eqref{eq:conservation}]. It cannot escape, and its absorption transfers energy $\omega_X$ but no angular momentum to the BH. In general, each forward horizon event transfers $(\omega_X,m_X)$ to the BH~\cite{Foster:2026nuz}, whereas superradiant growth of level $a$ extracts $(\omega_a,m_a)$ per particle. GWs and escaping partners carry energy and angular momentum to infinity.

We approximate the cloud energy by $E_c=\sum_a N_a\omega_a$, where $\omega_a$ is the energy of level $a$ in the instantaneous BH background. This includes the binding of the particles to the BH but neglects their mutual gravitational potential energy. As the BH evolves, the level energies change even at fixed occupations. Thus $\dot E_c=\sum_a\omega_a\dot N_a+\sum_a N_a\dot\omega_a$, where the first term follows from Eq.~\eqref{eq:occupations} and the second reflects the dependence of $\omega_a$ on $M$ and $J$.

Let $E_\infty$ denote the cumulative energy carried to infinity by GWs and escaping vector particles. To enforce energy conservation, $\frac{\dd}{\dd t}(M+E_c+E_\infty)=0$, we supplement the direct horizon contributions to $\dot M$ in Ref.~\cite{Foster:2026nuz} with $-\sum_a N_a\dot\omega_a$. No analogous term appears in $\dot J$ because the azimuthal quantum numbers $m_a$ are fixed. The BH evolution equations are therefore
\begin{equation}
\begin{aligned}
 \dot M&=-\sum_a\omega_a\dot N_a^{\rm SR}+\sum_{\mathcal C\in\mathcal H}\omega_X R_{\mathcal C}
          -\sum_a N_a\dot\omega_a,\\
 \dot J&=-\sum_a m_a\dot N_a^{\rm SR}+\sum_{\mathcal C\in\mathcal H}m_X R_{\mathcal C} .
\end{aligned}
\label{eq:ledger}
\end{equation}
The energy $\omega_X$ per scattering event follows from Eq.~\eqref{eq:conservation} and excludes the source-dependent surface term in Eq.~\eqref{eq:energy-flux}. For a BH mass change of order $M_c$, the accumulated shift in the cloud energy from the changing level frequencies can be comparable to the neglected mutual gravitational energy, of order $GM_c^2/r_{\rm B}\sim\alpha^2 M_c^2/M$.

\subsection{Radiative rates and spontaneous production}
\label{sec:setup-radiation}

\begin{table*}[t]
\centering
\caption{Representative channels in the three stages of Fig.~\ref{fig:schematic}. For scattering processes, $(\ell_X,j_X,m_X)$ denote the orbital angular momentum, total angular momentum and its axial projection for the leading partial wave of the partner $X$. We show the large-occupation scaling per particle in the bound level on the right, with donors $b,c$ [Eq.~\eqref{eq:rate-norm}]. Signs and scalings refer to the respective saturation spins. The reverse rate includes the extra $\alpha^2$ suppression near corotation. The GW row gives the rate per upper-level particle. Equations~\eqref{eq:kerr-spacing}--\eqref{eq:scattering-events} give the rates used in the evolution. In the last row $(\ell_X,j_X)=(8,9)$ is calculated for $n=n'=7$ and inferred for other pairs; $m_X=9$ follows from angular momentum conservation.}
\label{tab:channels}
\small
\setlength{\tabcolsep}{5pt}
\begin{tabular}{@{}llcccc@{}}
\toprule
Stage & Process & $(\ell_X,j_X,m_X)$ & Fate & Scaling & Dynamical role \\
\midrule
$\ket{1011}$ & $\ket{1011}+\ket{1011}\to\ket{n122}+X_H$ & $(1,0,0)$ & absorbed & $\mu\alpha^7\sigma_b^2$ & weak forward transfer \\
$\ket{1011}$ & $\ket{1011}+\ket{1011}\to\ket{n011}+X_H$ & $(0,1,1)$ & amplified & $-\mu\alpha^9\sigma_b^2$ & overtone damping \\
$\ket{2122}$ & $\ket{2122}+\ket{2122}\to\ket{3233}+X_H$ & $(0,1,1)$ & absorbed & $\mu\alpha^7\sigma_b^2$ & depletion of $\ket{2122}$ \\
$\ket{2122}$ & $\ket{3233}+\ket{3233}\to\ket{2122}+X_\infty$ & $(3,4,4)$ & escapes & $\mu\alpha^2\sigma_b^2$ & return to $\ket{2122}$ \\
$\ket{3233}$ & $\ket{3233}+\ket{3233}\to\ket{n566}+X_H$ & $(1,0,0)$ & absorbed & $\mu\alpha^7\sigma_b^2$ & feeds the catalytic levels \\
$\ket{3233}$ & $\ket{n566}\to\ket{3233}+\mathrm{GW}$ & mass octupole & radiated & $\mu\alpha^9\sigma_{3233}$ & returns one particle \\
$\ket{3233}$ & $\ket{n566}+\ket{n'566}\to\ket{3233}+X_\infty$ & $(8,9,9)$ & escapes & $\mu\alpha^2\sigma_b\sigma_c$ & return from the tower \\
\bottomrule
\end{tabular}
\end{table*}

Consider first the annihilation of two particles in the same level $a$. Each event removes two particles and emits a graviton of energy $2\omega_a$, so the event rate is the radiated power $P_a$ divided by $2\omega_a$. For a stretched state at small $\alpha$, the corresponding loss in Eq.~\eqref{eq:occupations} is~\cite{Baryakhtar:2017ngi,Guo:2024dqd}
\begin{equation}
\begin{aligned}
 \left.\dot N_a\right|_{aa}&=-2R^{\rm ann}_{aa}=-\frac{P_a}{\omega_a},\\
 P_a&=C_a^{\rm GW}\,\alpha^{4\ell_a+12}\frac{G N_a^2}{r_g^4} .
\end{aligned}
\label{eq:gw-power}
\end{equation}
At fixed BH mass and occupation, increasing $\ell$ by one suppresses the power by four additional powers of $\alpha$, leaving more time for scattering.

Curvature corrections can contribute at the same order in $\alpha$ as the flat-space result~\cite{Baryakhtar:2017ngi}, so the normalization of the annihilation power is uncertain. The coefficient for $\ket{2122}$ affects two stages of the evolution. It controls how long scattering can deplete the second cloud and how many $\ket{2122}$ particles remain to stimulate downward transitions from $\ket{3233}$. We therefore compare our default $C_{2122}^{\rm GW}=1/126$ from Baryakhtar, Lasenby, and Teo (BLT)~\cite{Baryakhtar:2017ngi} with $0.01129$ from \GuoEtAl~\cite{Guo:2024dqd}. In both cases we use $C_{1011}^{\rm GW}=8(64+9\pi^2)/45$~\cite{Guo:2024dqd} and $C_{3233}^{\rm GW}=6\times10^{-6}$~\cite{Baryakhtar:2017ngi}.

Annihilation between distinct levels $a$ and $b$ removes one particle from each and emits a GW at angular frequency $\omega_a+\omega_b$. \GuoEtAl\ studied a fundamental mode and its first radial overtone with the same angular quantum numbers [Eqs.~(27)--(30) of Ref.~\cite{Guo:2024dqd}]. For both the $j=1$ and $j=2$ pairs, their leading-order results give $R^{\rm ann}_{ab}\simeq2\sqrt{(P_a/\omega_a)(P_b/\omega_b)}$. We extend this relation to other pairs as an estimate, neglecting differences in their angular overlaps.

A downward transition $b\to a$ instead emits a graviton of energy $\Delta\omega=\omega_b-\omega_a$. At fixed matrix element, the power in a mass or current multipole of order $L$ scales as $(\Delta\omega)^{2L+2}$~\cite{Thorne:1980ru,Cannizzaro:2026qgf}. Dividing by the graviton energy gives a rate proportional to $(\Delta\omega)^{2L+1}$, making it sensitive to relativistic shifts in the level spacing. We therefore use the relativistically corrected spacing for each multipole while evaluating its matrix element with hydrogenic wave functions. For a vector field, both orbital motion and intrinsic spin contribute to the current multipoles. The spin contribution substantially enhances the $3233\to2122$ transition [Eqs.~\eqref{eq:app-e-momentum} and~\eqref{eq:app-e-transition}].

A downward GW transition can populate the lower level even if it is initially empty. Following Eqs.~(S51)--(S54) of Ref.~\cite{Foster:2026nuz}, we include a Bose factor $N_a+1$ for each particle added to a bound level $a$. The two terms describe stimulated and spontaneous production, respectively. For the transition $b\to a$ we obtain
\begin{equation}
\begin{aligned}
 R^{\rm tr}_{b\to a}&=N_b(N_a+1)\sum_L\gamma_L^{\rm tr},\\
 \gamma_L^{\rm tr}&=\gamma_{L,{\rm B}}^{\rm tr}
 \left(\frac{\Delta\omega_{\rm Kerr}}{\Delta\omega_{\rm B}}\right)^{2L+1} .
\end{aligned}
\label{eq:kerr-spacing}
\end{equation}
Here $\gamma_{L,{\rm B}}^{\rm tr}$ is the rate coefficient at the Bohr spacing $\Delta\omega_{\rm B}=\mu\alpha^2(n_a^{-2}-n_b^{-2})/2$. We evaluate $\Delta\omega_{\rm Kerr}$ using the calibrated Kerr frequencies of Sec.~\ref{sec:setup-field} where available and the small-$\alpha$ expansion otherwise. For equal principal quantum numbers the Bohr spacing vanishes. We omit these transitions because the much smaller fine- or hyperfine-structure splittings suppress GW emission through the same frequency dependence.

The Bose factor in Eq.~\eqref{eq:kerr-spacing} also enters superradiant production. For $\Gamma_a>0$ the BH can populate an empty level, whereas absorption requires a particle to be present. The contribution to Eq.~\eqref{eq:occupations} is therefore
\begin{equation}
 \dot N_a^{\rm SR}=\begin{cases}
 \Gamma_a(N_a+1),&\Gamma_a>0,\\
 \Gamma_a N_a,&\Gamma_a\le0 .
 \end{cases}
\label{eq:sr-source}
\end{equation}

For self-gravitational scattering, the sign of $\gamma_{\mathcal C}$ determines which levels receive particles. Forward scattering populates $a$, whereas the reverse process populates $b$ and $c$. With the coefficients of Eq.~\eqref{eq:rate-coefficients}, the net event rate is
\begin{equation}
 R_{\mathcal C}=\gamma_{\mathcal C}
 \begin{cases}
 N_bN_c(N_a+1),&\gamma_{\mathcal C}\ge0,\\
 N_a(N_b+1)(N_c+1),&\gamma_{\mathcal C}<0 .
 \end{cases}
\label{eq:scattering-events}
\end{equation}
For $b=c$ the incident pair contributes $N_b^2$ and a pair produced in reverse contributes $(N_b+1)^2$. We evolve the mean number of particles in each level and approximate multiparticle rates by products of these mean occupations and their Bose factors. Absorption or downward GW transitions can reduce the mean occupation below unity before superradiant growth becomes appreciable. Spontaneous production can repopulate a damped level even after its initial seed has been depleted (Appendix~\ref{app:evolution}).

Table~\ref{tab:channels} gives the rate scalings at saturation for the scattering and GW transition channels in Fig.~\ref{fig:schematic}. For each scattering channel it also identifies the leading partner wave and the direction of transfer. The time available for scattering differs substantially between the first two stages. The slower GW annihilation of $\ket{2122}$ [Eq.~\eqref{eq:gw-power}] allows scattering to act for much longer than in the $\ket{1011}$ cloud. As the daughter populations grow, GW transitions and escape scattering can return particles to the parent, further modifying its depletion.

\subsection{Numerical evolution with and without scattering}
\label{sec:setup-overview}

We solve Eqs.~\eqref{eq:occupations} and~\eqref{eq:ledger} from BH birth at $t=0$, with initial mass $M_0$, spin $\chi_0$ and coupling $\alpha_0=GM_0\mu$. Each retained level starts with one particle, $N_a(0)=1$. To compare occupations at different ages we normalize them to the initial BH mass~\cite{Boskovic:2026boh}:
\begin{equation}
 x_a\equiv\frac{N_a}{GM_0^2},\qquad
 \sigma_a=\alpha\left(\frac{M_0}{M}\right)^2x_a .
\label{eq:birth-units}
\end{equation}
Thus $x_a$ changes only when $N_a$ changes, whereas the mass fraction $\sigma_a$ entering the scattering rates also varies as the BH loses mass.

Table~\ref{tab:evolution-inputs} summarizes the physical inputs to the coupled evolution. For the dominant scattering channels, we obtain the rates from the number fluxes of the driven Proca field on Kerr (Sec.~\ref{sec:kerr-current}). We tabulate the corresponding factors $K_{H,\mathrm{full}}$ and $K_\infty$ and interpolate them as the BH mass and spin evolve (Appendix~\ref{app:evolution}). To isolate the effect of self-gravitational scattering, we construct a free-field reference for each evolution by setting $R_{\mathcal C}=0$ for every scattering channel, with all other inputs unchanged.

\begin{table*}[t]
\caption{Physical inputs to the coupled evolution of the cloud and the BH. For calibrated scattering channels we solve the sourced Proca equation on Kerr (Table~\ref{tab:scattering-methods}). Uncalibrated channels retain their nonrelativistic rates. The free-field reference switches off only self-gravitational scattering.}
\label{tab:evolution-inputs}
\centering
\small
\begin{tabular*}{\textwidth}{@{\extracolsep{\fill}}lll@{}}
\toprule
Ingredient & Prescription & Reference \\
\midrule
Spectrum and SR rates & Kerr for $\ket{1011}$, $\ket{2122}$, $\ket{3233}$ and $\ket{4344}$; small-$\alpha$ expansion otherwise & Sec.~\ref{sec:setup-field} \\
Horizon scattering & Horizon number flux of the driven Proca field on Kerr & Sec.~\ref{sec:kerr-current} \\
Escape scattering & Outgoing number flux of the driven Proca field on Kerr & Sec.~\ref{sec:kerr-current} \\
Same-level GW annihilation & Leading-order annihilation power coefficients & Eq.~\eqref{eq:gw-power} \\
Mixed GW annihilation & Geometric-mean estimate & Sec.~\ref{sec:setup-radiation} \\
GW transitions & Relativistic level spacings and hydrogenic multipole moments & Eq.~\eqref{eq:kerr-spacing} \\
Spontaneous production & Bose factors for the receiving levels & Eqs.~\eqref{eq:kerr-spacing}--\eqref{eq:scattering-events} \\
BH evolution & Energy and angular momentum balance & Eq.~\eqref{eq:ledger} \\
\bottomrule
\end{tabular*}
\end{table*}

\begin{figure*}[t]
\centering
\includegraphics[width=\textwidth]{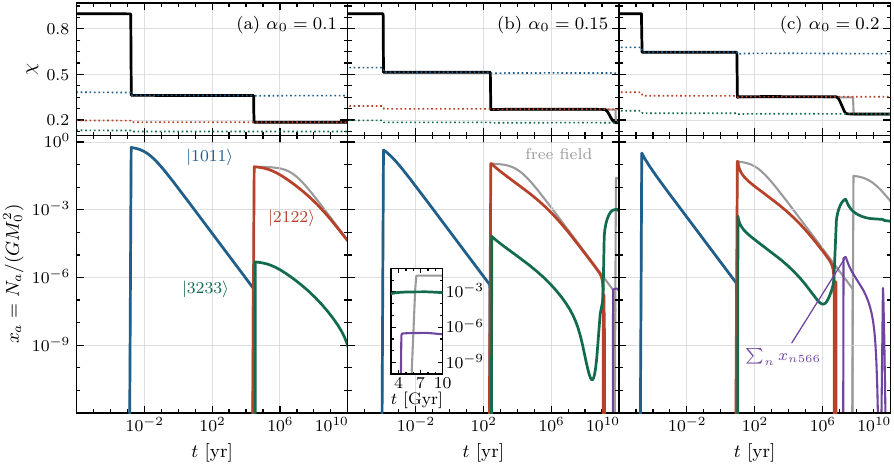}
\caption{Evolution of the BH spin and vector cloud occupations with and without self-gravitational scattering for three initial couplings: (a) $\alpha_0=0.10$, (b) $\alpha_0=0.15$ and (c) $\alpha_0=0.20$. We measure $t$ from BH birth and use $M_0=10\,\Msun$, $\chi_0=0.9$ and the BLT annihilation coefficient $C_{2122}^{\rm GW}=1/126$. Top: BH spin $\chi$ with scattering (black) and in the free-field reference (gray). Dotted curves give the instantaneous saturation spins $\chi_{s1}$ (blue), $\chi_{s2}$ (red) and $\chi_{s3}$ (dark green) along the trajectory with scattering. Bottom: occupations $x_a$ [Eq.~\eqref{eq:birth-units}] with scattering (colors) and without (gray). Panel (a) uses the nine-level basis of Sec.~\ref{sec:2122-network}; (b) and (c) use the 28-level basis of Sec.~\ref{sec:3233-selection}. The purple curve sums the occupations of the 19 additional $\ket{n566}$ levels ($6\le n\le24$) with scattering. The inset in (b) shows this sum and both $\ket{3233}$ curves from $3$ to $10$ Gyr on a linear time axis. In (b) and (c), we show the red $\ket{2122}$ curve only up to the end of the second stage.}
\label{fig:overview}
\end{figure*}

Figure~\ref{fig:overview} compares $\alpha_0=0.10$, $0.15$ and $0.20$ at fixed $M_0=10\,\Msun$ and $\chi_0=0.9$. In panel (a) the spin stays near $\chi_{s2}$ from $\ket{2122}$ saturation until $10$ Gyr. At the two larger couplings, $\ket{3233}$ extracts appreciable angular momentum within this time, so we include the higher levels that deplete it.

In the free-field reference (gray), $\ket{1011}$ grows fastest, extracts angular momentum until corotation and then decays by GW annihilation. Since $\omega_{1011}>\omega_{2122}/2>\omega_{3233}/3$, the BH can amplify $\ket{2122}$ after $\ket{1011}$ saturates and $\ket{3233}$ after $\ket{2122}$ saturates~\cite{Baryakhtar:2017ngi,Guo:2024dqd}. This sequence explains the successive drops in BH spin.

At all three couplings, the evolution of $\ket{1011}$ with scattering is nearly indistinguishable from that in the free field. The $\ket{2122}$ cloud, by contrast, decays substantially faster as scattering populates $\ket{3233}$. The two populations then decline together in quasi-equilibrium while the BH spin remains close to $\chi_{s2}$. At the two larger couplings, $\ket{3233}$ subsequently grows by superradiance as the spin falls toward $\chi_{s3}$. The growth of the $\ket{n566}$ levels (purple curves) accompanies a further depletion of $\ket{3233}$, leaving a much smaller remnant than in the free-field evolution.

\section{Protection of the vector ground state}
\label{sec:protection}

Two effects protect the $\ket{1011}$ cloud against self-gravitational depletion [Fig.~\ref{fig:overview}]. At saturation, the BH amplifies the only s-wave partners allowed at leading order, so these channels transfer particles \emph{into} the ground state. The channels that drain it must compete with rapid GW annihilation~\cite{Blas:2026jza}. We first determine which partner waves can carry a forward flux and then bound the cumulative loss over the annihilation lifetime.

\subsection{Selection rules and horizon fluxes}
\label{sec:protection-selection}
\label{sec:protection-example}

To see why the angular momentum of the daughter controls the direction of transfer, compare $\ket{2011}$ and $\ket{2122}$ in Fig.~\ref{fig:schematic}(a). In either case a pair of $\ket{1011}$ particles excites a partner wave with Bohr energy $\epsilon_X=-7/8$, below the escape threshold. The two channels differ in how much axial angular momentum the partner carries to the horizon. In the point-absorber limit introduced in Sec.~\ref{sec:setup-rates}, the sign of the horizon flux is set by the co-rotating frequency $\varpi_X=\omega_X-m_X\Omega_H$. At ground-state saturation $\Omega_H=\omega_{1011}$, so for $1011+1011\to2011+X_H$ the partner has $m_X=1$ and
\begin{equation}
 \varpi_X=\omega_X-\Omega_H\simeq-\tfrac38\mu\alpha^2<0 .
 \label{eq:varpi-2011}
\end{equation}
The BH amplifies this wave, so the reaction runs backwards, removing one $\ket{2011}$ particle and returning two to $\ket{1011}$. In $1011+1011\to2122+X_H$, by contrast, $\ket{2122}$ carries away both units of the pair's axial angular momentum ($m_b+m_c=2$). The partner therefore has $m_X=0$ and $\varpi_X=\omega_X>0$, so the BH absorbs it and the ground state loses a pair. The driven Kerr calculation confirms absorption of the partner in this channel [Fig.~\ref{fig:kerr}(a)].

We now extend this test to every bound daughter level $a$ at leading order in $\alpha$, to show that no s-wave partner can drain $\ket{1011}$. Each $\ket{1011}$ donor has orbital wave function $Y_{00}$ and spin projection $+1$ [Eq.~\eqref{eq:stretched}]. Only the $m_s=+1$ component of $a$ can interfere with this donor in Eq.~\eqref{eq:density}, leaving it with orbital projection $m_a-1$. For identical donors the source in Eq.~\eqref{eq:source} reduces to $V_{a,1011}\boldsymbol\psi_{1011}$. Since $Y_{00}$ is constant, the second donor supplies its spin projection without changing the orbital multipole of the potential. Recoil alters only the dipole's radial profile. Together with Eq.~\eqref{eq:conservation}, this fixes the quantum numbers of the partner wave:
\begin{equation}
 \ell_X=\ell_a,\qquad m_X=2-m_a,\qquad \epsilon_X=-1+\frac{1}{2n_a^2}\le-\frac12 .
 \label{eq:selection}
\end{equation}
Fine and hyperfine shifts leave all these waves below the escape threshold over the couplings considered, so secular transfer proceeds only through the horizon. For any excited daughter, $\omega_X=2\omega_{1011}-\omega_a<\omega_{1011}=\Omega_H$, so absorption ($\varpi_X>0$) requires $m_X\le0$ [Eq.~\eqref{eq:direction}]. By Eq.~\eqref{eq:selection}, the daughter must carry $m_a\ge2$, which for a spin-one particle requires $\ell_a\ge1$, and hence the partner must satisfy $\ell_X=\ell_a\ge1$. The lowest forward partial wave is therefore a p wave ($\ell_X=1$).

Conversely, an s-wave partner requires $\ell_a=0$ and $m_a=1$ at this order. The daughter is then $\ket{n011}$ with $n\ge2$, and the partner has $m_X=1$. At $\chi_{s1}$ its co-rotating frequency $\varpi_X=\omega_{1011}-\omega_{n011}$ is negative and of order $\mu\alpha^2$, generalizing Eq.~\eqref{eq:varpi-2011}. Since $\varpi_X/\mu=O(\alpha^2)$, Eq.~\eqref{eq:kappa-leading} gives $\kappa_{\mathrm{s}}^{\rm NR}=O(\alpha^2)$ rather than $O(1)$, suppressing the reverse transfer.

For forward transfer, the p-wave requirement fixes the leading power of $\alpha$. By Eq.~\eqref{eq:point-absorber}, the stimulated feeding rate scales as $\mu\alpha^{2(\ell_X+j_X)+5}\sigma_{1011}^2$, so each unit increase in $\ell_X+j_X$ raises the angular-momentum barrier and costs a factor of $\alpha^2$. Because forward absorption requires $\ell_X=\ell_a\ge1$ and $m_a\ge2$, the lowest-barrier daughters are the $\ell_a=1$ family $\ket{n122}$. Their partner is the $m_X=0$ p wave $Y_{1,-1}\boldsymbol\chi^{+1}$, with orbital angular momentum $\ell_X=1$ and spin $1$ ($m_{s,X}=+1$, inherited from $\ket{1011}$). Projecting this state onto the total-angular-momentum basis $(\ell_X,j_X,m_X)$ of Eq.~\eqref{eq:vsh} yields $j_X=0,1,2$ with squared Clebsch--Gordan coefficients (weights) $1/3,1/2,1/6$ [cf.\ Sec.~\ref{sec:setup-rates}]. The $j_X=0$ component attains the minimum $\ell_X+j_X=1$ and dominates at order $\mu\alpha^7\sigma_{1011}^2$, whereas $j_X=1$ and $2$ enter at $\alpha^9$ and $\alpha^{11}$. Forward families with $\ell_a\ge2$ have $\ell_X\ge2$ and $j_X\ge1$, so at leading order they also start at $\alpha^{11}$.

Because Kerr spacetime breaks spherical symmetry and mixes different orbital angular momenta, relaxing the leading-order relation $\ell_X=\ell_a$, one must ask whether this mixing opens lower-barrier s- or p-wave forward channels for excited daughters. Spatial inversion still constrains the answer, since Kerr preserves parity: a polar vector harmonic has parity $(-1)^{\ell+1}$, so two identical donors have even parity ($+1$), forcing the partner $X$ and daughter $a$ to share the same parity. For $\ket{n122}$ ($\ell_a=1$, even parity), an s wave ($\ell_X=0$, odd parity) is therefore forbidden at any spin. Mixing can admit an s wave only for even-$\ell_a$ daughters with $|m_X|\le1$ (starting with $\ket{n222}$, $\ket{n232}$ and $\ket{n233}$), and a p wave for higher odd-$\ell_a$ families. We include these higher-multipole families in the total forward-transfer estimate of Sec.~\ref{sec:protection-budget}.

\subsection{A bound on ground-state depletion by scattering}
\label{sec:protection-criterion}
\label{sec:protection-scalar}

Can the forward channels identified in Sec.~\ref{sec:protection-selection} appreciably deplete the ground state before GW annihilation removes it? Checking only that the daughter remains sparse is not enough: even a rapid GW return from $\ket{2122}$ replaces only one of the two $\ket{1011}$ particles consumed in the scattering, so many such cycles could deplete the parent cumulatively. Below we derive an upper bound on this cumulative loss in three steps: evolve the parent by annihilation alone, bound the daughter's amplification without tracking its detailed decay history, and integrate the resulting forward event rate.

Let $b=1011$ saturate at age $t_{\rm sat}$. Since each particle extracts one unit of angular momentum [Eq.~\eqref{eq:ledger}], a spin change $\Delta\chi$ at fixed mass gives $N_{b,\rm sat}\simeq GM^2\Delta\chi$ and hence $\sigma_{b,\rm sat}=\mu N_{b,\rm sat}/M\simeq\alpha\Delta\chi$. We first hold the BH at its saturation mass and spin and let the parent decay by annihilation alone. Its mass fraction and the time for that fraction to halve follow from Eq.~\eqref{eq:gw-power}:
\begin{equation}
 \begin{aligned}
 \sigma_b(t)&=\frac{\sigma_{b,\rm sat}}{1+(t-t_{\rm sat})/\tau_{1011}^{\rm GW}},\\
 \tau_{1011}^{\rm GW}&=\frac{\omega_b/\mu}{C^{\rm GW}_{1011}\,\mu\alpha^9\sigma_{b,\rm sat}} .
 \end{aligned}
 \label{eq:gw-background}
\end{equation}

Suppose that Eq.~\eqref{eq:gw-background} bounds the parent population from above and that scattering is the only source of daughter $a$ after saturation. By Eqs.~\eqref{eq:rate-norm} and~\eqref{eq:scattering-events}, the forward scattering rate satisfies $R_H\le\Gamma_{\rm sc}(t)(N_a+1)$, where $\Gamma_{\rm sc}(t)\equiv\kappa\mu\alpha^7\sigma_b^2(t)$ is the stimulated growth rate per daughter particle on the annihilating background. Any loss from the daughter (such as GW return to $\ket{1011}$) enters $\dot N_a$ with a negative sign, so $\dot N_a\le\Gamma_{\rm sc}(t)(N_a+1)$. Dividing by $N_a+1$, integrating from saturation with initial population $N_{\rm seed}$, and substituting Eq.~\eqref{eq:gw-background} yields
\begin{equation}
\begin{gathered}
 \ln\frac{N_a(t)+1}{N_{\rm seed}+1}\le\mathcal{G}(t)
 \equiv\int_{t_{\rm sat}}^t\Gamma_{\rm sc}(t')\,\dd t',\\
 \mathcal{G}(t)=\mathcal{G}\,\frac{t-t_{\rm sat}}{t-t_{\rm sat}+\tau_{1011}^{\rm GW}},\\
 \mathcal{G}\equiv\mathcal{G}(\infty)
 =\kappa\mu\alpha^7\sigma_{b,\rm sat}^2\tau_{1011}^{\rm GW}
 \simeq\frac{\kappa(\omega_b/\mu)\,\Delta\chi}{C^{\rm GW}_{1011}\alpha} .
\end{gathered}
\label{eq:Ne}
\end{equation}
The total logarithmic gain $\mathcal{G}$ counts the $e$-folds available to $N_a+1$ if the parent decays by GW annihilation alone and the daughter suffers no losses. Since the supply of pairs falls as $(t-t_{\rm sat})^{-2}$ at late times, the first annihilation lifetime supplies half of $\mathcal{G}$ and all subsequent times combined supply the other half.

To count the forward events even when daughters are lost, we insert $N_a(t)+1\le(N_{\rm seed}+1)e^{\mathcal{G}(t)}$ from Eq.~\eqref{eq:Ne} into the bound on $R_H$. Using $\dd e^{\mathcal{G}(t)}/\dd t=\Gamma_{\rm sc}(t)e^{\mathcal{G}(t)}$ and counting two parent particles per event gives
\begin{equation}
 \frac{|\Delta N_b|}{N_{b,\rm sat}}\le
 \frac{2(N_{\rm seed}+1)}{N_{b,\rm sat}}\left(e^{\mathcal{G}}-1\right).
\label{eq:criterion}
\end{equation}
Here $|\Delta N_b|$ counts parent particles removed by forward scattering, before crediting any returns. It excludes losses to GW annihilation. If the right-hand side of Eq.~\eqref{eq:criterion} is much smaller than unity, scattering alone cannot appreciably deplete the parent, even if daughters decay immediately back into $\ket{1011}$. Defining the $e$-folds needed to amplify a microscopic seed to the saturated parent population as $\mathcal{G}_{\rm req}\equiv\ln(N_{b,\rm sat}/N_{\rm seed})$, the bound stays exponentially small for $\mathcal{G}\ll\mathcal{G}_{\rm req}$. Because $\mathcal{G}$ is linear in $\kappa$ [Eq.~\eqref{eq:Ne}], the ratio $\mathcal{G}_{\rm req}/\mathcal{G}$ directly gives the factor by which the scattering rate would have to increase to supply that gain on the same background.

However, Eq.~\eqref{eq:criterion} applies to a single daughter starting from $N_{\rm seed}$ at saturation. While $\ket{1011}$ grows from one quantum to $N_{b,\rm sat}$ at fixed $\chi_i$, superradiance can simultaneously raise a one-quantum $\ket{2122}$ seed to $N_{b,\rm sat}^{\Gamma_{2122}(\chi_i)/\Gamma_{1011}(\chi_i)}$; assigning the larger of this value and one quantum to every $\ket{n122}$ member gives a conservative common seed. Because $\sum_n(e^{\mathcal{G}_n}-1)\le e^{\sum_n\mathcal{G}_n}-1$ for nonnegative gains, inserting the summed gain $\sum_n\mathcal{G}_n$ into Eq.~\eqref{eq:criterion} then bounds the loss from the entire family.

Two effects account for the six-power difference in the $\alpha$ dependence of the gains for the scalar $\ket{211}$ cloud~\cite{Boskovic:2026boh} and the vector ground state. At the respective saturation spins, away from partner corotation, a scalar s wave has $\ell_X+j_X=0$ whereas a spin-one wave has $\ell_X+j_X\ge1$. This difference in the minimum barrier costs two powers of $\alpha$ in absorption, even for a vector s wave. The other four powers come from the time available for scattering: $|\dot\sigma|$ from annihilation scales as $\mu\alpha^9\sigma^2$ for the vector and $\mu\alpha^{13}\sigma^2$ for the scalar. At the same extracted spin the integrated gains consequently scale as
\begin{equation}
 \mathcal{G}_{\rm scalar}\propto\alpha^{-7}\Delta\chi,\qquad
 \mathcal{G}_{\rm vector}\propto\alpha^{-1}\Delta\chi .
 \label{eq:scalar-scaling}
\end{equation}
These scalings describe linear amplification. Once the scalar daughter is abundant, return scattering and spin evolution determine how much of the parent cloud is lost~\cite{Boskovic:2026boh}.

\subsection{Protection over the annihilation lifetime}
\label{sec:protection-budget}
\label{sec:protection-reverse}

The gain $\mathcal{G}$ scales with the annihilation lifetime of the saturated $\ket{1011}$ cloud, so $\mathcal{G}\propto1/C_{1011}^{\rm GW}$ [Eqs.~\eqref{eq:gw-background} and~\eqref{eq:Ne}]. For a conservative test of ground-state protection, we therefore use the flat-space BLT value $C_{1011}^{\rm GW}=32/5$~\cite{Baryakhtar:2017ngi} rather than the larger value $\simeq27.17$ used in the coupled evolutions (Sec.~\ref{sec:setup-radiation}).

\begin{figure}[!tb]
 \centering
 \includegraphics[width=\columnwidth]{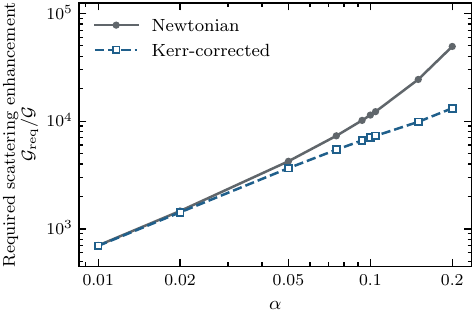}
 \caption{Required enhancement of the scattering rate for a daughter to grow from its seed to the saturated $\ket{1011}$ occupation ($M=10\,\Msun$, $\chi_i=0.998$, $C_{1011}^{\rm GW}=32/5$). The solid curve shows $\mathcal{G}_{\rm req}/\mathcal{G}^{\rm NR}$ for the leading Newtonian channels into $\ket{n122}$. The dashed curve shows $\mathcal{G}_{\rm req}/\mathcal{G}^{\rm Kerr}$, including Kerr corrections to these channels and the estimated contributions of additional parity-allowed daughters.}
 \label{fig:protection}
\end{figure}

Figure~\ref{fig:protection} shows the rate enhancement required to supply $\mathcal{G}_{\rm req}$ for Newtonian scattering into $\ket{n122}$ (solid) and for the Kerr-corrected estimate including additional channels (dashed). At each coupling shown, $M=10\,\Msun$ and $\chi_i=0.998$ minimize $\mathcal{G}_{\rm req}/\mathcal{G}^{\rm NR}$ among the sampled masses and initial spins.

The largest correction occurs where scattering is least competitive with GW annihilation. At $\alpha=0.20$, the estimated forward rate is $3.75$ times the Newtonian value, yet the available gain still falls short of $\mathcal{G}_{\rm req}$ by more than four orders of magnitude. At $\alpha=0.01$, the most favorable sampled coupling, Newtonian scattering supplies only $0.256$ $e$-folds, compared with the $179$ required to reach the saturated ground-state occupation. The two curves nearly coincide there: even the Kerr-corrected rate would have to increase by a further factor of about $696$ for scattering alone to supply the required gain.

Summing the leading Newtonian p-wave coefficients of Eq.~\eqref{eq:kappa-leading} over $\ket{n122}$ ($n\ge2$) gives $\kappa_{n122}^{\rm NR}$. We estimate the total forward coefficient as
\[
 \kappa_{\rm tot}^{\rm Kerr}
 \equiv K_{H,\mathrm p}\,\kappa_{n122}^{\rm NR}+\kappa_{\ell_a\ge2}^{\rm est}.
\]
The first term applies $K_{H,\mathrm p}$ for $\ket{2122}$ [Eq.~\eqref{eq:kerr-factors}] to the entire $\ket{n122}$ family. The second includes higher orbital levels whose partners can encounter lower barriers through Kerr mixing. In particular, $\ell_a=2$ and $3$ daughters allow s- and p-wave admixtures, respectively (Sec.~\ref{sec:protection-selection}).

We obtain the rates directly from the horizon number fluxes of the driven Kerr solutions for $\ell_a=2$ daughters with $3\le n\le6$ and $\ell_a=3$ daughters with $n=4$. For higher overtones and $\ell_a\ge4$, we extrapolate from Newtonian rates and the calculated Kerr enhancements. Even at $\alpha=0.20$, the $\ket{n122}$ family accounts for about $96\%$ of the estimated total forward rate.

For a fixed seed and parent decay history, $\mathcal{G}$ is linear in the scattering coefficient [Eq.~\eqref{eq:Ne}; see Appendix~\ref{app:budget} for the frequency weights], so at each $\alpha$
\[
 \frac{\mathcal{G}_{\rm req}}{\mathcal{G}^{\rm Kerr}}
 =\frac{\mathcal{G}_{\rm req}}{\mathcal{G}^{\rm NR}}\,
   \frac{\kappa_{n122}^{\rm NR}}{\kappa_{\rm tot}^{\rm Kerr}} .
\]

At fixed $\alpha$ and spin, $\mathcal{G}$ is independent of $M$ [Eq.~\eqref{eq:Ne}] and $N_{b,\rm sat}\propto M^2$ enters $\mathcal{G}_{\rm req}$ only logarithmically. Sampling $0.01\le\alpha\le0.20$ and $\chi_i=0.7$, $0.9$, $0.99$ and $0.998$ wherever the ground state is superradiant, we find that the minimum $\mathcal{G}_{\rm req}/\mathcal{G}^{\rm NR}$ rises only from $702$ at $10\,\Msun$ to $792$ at $10^6\,\Msun$.

The reverse channels act in the opposite direction, returning particles to $\ket{1011}$ at the expense of the $\ket{n011}$ overtones. On the same parameter grid ($0.01\le\alpha\le0.20$, $\chi_i=0.7$--$0.998$, fixed $\chi_{s1}$), the point-absorber calculation for $2\le n\le15$ shows that this extra damping is negligible: it is largest for $\ket{2011}$, where it reaches at most $0.34\%$ of the intrinsic decay rate (scaling as $0.729\,\sigma_b^2$) and adds at most $0.0043$ $e$-folds of damping over the entire annihilation era, though Kerr corrections for this nearly corotating partner have not been computed.

Finally, Eq.~\eqref{eq:criterion} assumes that scattering is the sole source of daughters after saturation. At $\chi_{s1}$, however, the entire $\ket{n122}$ family still satisfies $\omega_{n122}<\mu<2\Omega_H$ in our coupling range, so BH superradiance could in principle circumvent the bound by populating $\ket{2122}$ while $\ket{1011}$ is still abundant. In the coupled evolution of Fig.~\ref{fig:overview}(a) ($M_0=10\,\Msun$, $\chi_0=0.9$, $\alpha_0=0.10$, $C_{1011}^{\rm GW}\simeq27.17$), the two timescales are instead separated by six orders of magnitude: $\ket{1011}$ halves in $\tau_{1011}^{\rm GW}\simeq0.016$ yr (during which scattering supplies only $2.03\times10^{-3}$ $e$-folds of stimulated growth to $\ket{2122}$), whereas $\ket{2122}$ forms only after about $3\times10^4$ yr. By that time even isolated GW decay~\eqref{eq:gw-background} would leave only $5\times10^{-7}$ of the saturated ground state, and the falling spin further allows the horizon to reabsorb $\ket{1011}$. Consequently, the peak occupations of $\ket{1011}$ with and without scattering agree to numerical precision.

Overall, the ground state $\ket{1011}$ remains protected from self-gravitational depletion: at saturation the allowed s-wave partners run in reverse, the forward p-wave channels are far too weak to act during the short annihilation lifetime (even with Kerr propagation and parity-allowed corrections), and in the coupled benchmark $\ket{2122}$ forms too late to overlap it. By the time the much longer-lived $\ket{2122}$ cloud saturates, however, the BH rotates slowly enough to absorb an $m_X=1$ s wave. As Sec.~\ref{sec:2122} shows, that change opens an efficient channel for self-gravitational depletion.

\section{Depletion of the \texorpdfstring{$\ket{2122}$}{2122} cloud}
\label{sec:2122}

Unlike the ground state, the saturated $\ket{2122}$ cloud is depleted through self-gravitational scattering into $\ket{3233}$. In Fig.~\ref{fig:overview}(a), $\ket{3233}$ grows rapidly while $\ket{2122}$ is still near its maximum. Both populations then decline together, despite continuing superradiant amplification of $\ket{3233}$. Pairs of $\ket{2122}$ particles feed $\ket{3233}$, while pairs of $\ket{3233}$ particles scatter back into $\ket{2122}$. These processes have opposite effects on the daughter population, but each removes one particle from the cloud. A nearly constant ratio of occupations can therefore accompany rapid depletion of both levels.

\subsection{Two-level quasi-equilibrium and depletion}
\label{sec:2122-equilibrium}
\label{sec:2122-rate}

The two channels in Fig.~\ref{fig:schematic}(a,b) with an s-wave partner of $m_X=1$ illustrate how the direction of transfer changes as the BH spins down. In $2122+2122\to3233+X_H$, the partner cannot escape since $\epsilon_X=-7/36$ at Bohr order [Eq.~\eqref{eq:conservation}]. At saturation of $\ket{2122}$ the horizon rotates at $\Omega_H=\omega_{2122}/2$.
Unlike the partner in Eq.~\eqref{eq:varpi-2011}, this wave has a positive co-rotating frequency, $\varpi_X=\tfrac32\omega_{2122}-\omega_{3233}\simeq\mu/2$, and the driven Kerr solution confirms absorption at $\chi_{s2}$ [Fig.~\ref{fig:kerr}(a)]. The s wave arises from the same pair of orbitals, $Y_{11}$ and $Y_{22}$ in Eq.~\eqref{eq:stretched}, as in the scalar channel $211+211\to322+X_H$~\cite{Foster:2026nuz,Boskovic:2026boh}. The dipole in their density beat acts on the second $Y_{11}$ to drive an s wave with the donor polarization, $(\ell_X,j_X,m_X)=(0,1,1)$.

Particles in $\ket{3233}$ can return to $\ket{2122}$ in two ways. In $3233+3233\to2122+X_\infty$, the partner frequency $\omega_X=2\omega_{3233}-\omega_{2122}\simeq\mu(1+\alpha^2/72)$ exceeds $\mu$, allowing the vector wave to escape. A single $\ket{3233}$ particle can instead return by emitting a GW of angular frequency $\omega_{3233}-\omega_{2122}\simeq5\mu\alpha^2/72$. The opposite orbital parities forbid mass-quadrupole radiation, leaving the current quadrupole and mass octupole as the leading multipoles~\cite{Thorne:1980ru,Cannizzaro:2026qgf}. We find that the current quadrupole dominates.

Let $R_H$ denote the rate at which $\ket{2122}$ pairs feed $\ket{3233}$ through horizon absorption, and $R_\infty$ and $R_{\rm tr}$ the event rates for return by vector escape and GW emission, respectively. Restricting Eq.~\eqref{eq:occupations} to these three processes gives
\begin{equation}
 \begin{aligned}
 \left.\dot N_{2122}\right|_{\rm pair}&=-2R_H+R_\infty+R_{\rm tr},\\
 \left.\dot N_{3233}\right|_{\rm pair}&=R_H-2R_\infty-R_{\rm tr}.
 \end{aligned}
\label{eq:twolevel-birth}
\end{equation}
Adding the two equations shows that GW transitions conserve the number of bound particles, whereas scattering removes $R_H+R_\infty$ particles per unit time. For the two scattering channels we use the coefficients $\gamma_H$ and $\gamma_\infty$ of Eq.~\eqref{eq:rate-coefficients}. For $3233\to2122+\mathrm{GW}$ we write $\gamma_{\rm tr}=\sum_L\gamma_L^{\rm tr}$ as in Eq.~\eqref{eq:kerr-spacing}. On the absorbing branch the event rates are
\begin{equation}
 \begin{aligned}
 R_H&=\gamma_H N_{2122}^2(N_{3233}+1),\\
 R_\infty&=\gamma_\infty N_{3233}^2(N_{2122}+1),\\
 R_{\rm tr}&=\gamma_{\rm tr}N_{3233}(N_{2122}+1).
 \end{aligned}
\label{eq:gw-transition}
\end{equation}
While the $\ket{2122}$ cloud is dense, the stimulated feeding rate per daughter, $\gamma_H N_{2122}^2$, can greatly exceed both the GW return rate $\gamma_{\rm tr}N_{2122}$ and the superradiant growth rate $\Gamma_{3233}$. At a given parent occupation, feeding then grows linearly with $N_{3233}$, whereas escape removes daughters at a rate proportional to $N_{3233}^2$. If the daughter population adjusts faster than the parent occupation and BH parameters change, the two scattering processes determine the instantaneous occupation ratio to leading order.

To find this ratio, we hold $M$ and $\chi$ fixed over the adjustment time and retain only stimulated scattering in Eq.~\eqref{eq:twolevel-birth} ($N_{2122},N_{3233}\gg1$). Define $\xi=N_{3233}/N_{2122}$ and $\beta=\gamma_H/\gamma_\infty=\alpha^5\kappa/c_\infty$. Since scattering also depletes the parent, the condition for balance is $\dot\xi=0$ rather than $\dot N_{3233}=0$. The ratio obeys
\begin{equation}
 \dot\xi=\gamma_\infty N_{2122}^2\,\xi
 \left[\beta+2(\beta-1)\xi-\xi^2\right],
\label{eq:twolevel-fixed}
\end{equation}
whose only positive root,
\begin{equation}
 \xi_{\rm eq}=\beta-1+\sqrt{1-\beta+\beta^2}
 \simeq\frac{\beta}{2}\quad(\beta\ll1),
 \label{eq:pair-balance}
\end{equation}
is stable because the bracket in Eq.~\eqref{eq:twolevel-fixed} changes from positive to negative there.\footnote{For $\beta\ll1$, a small displacement $\delta\xi=\xi-\xi_{\rm eq}$ obeys $\dd(\delta\xi)/\dd t\simeq-\gamma_H N_{2122}^2\,\delta\xi$ by Eq.~\eqref{eq:twolevel-fixed}. The parent's fractional loss rate from scattering, $C_{\rm dep}N_{2122}^2$ in Eq.~\eqref{eq:locked}, is only $3\beta/4$ of this relaxation rate to leading order.}

At $\xi_{\rm eq}$ both populations decline at the same fractional rate. Substituting $N_{3233}=\xi_{\rm eq}N_{2122}$ into Eq.~\eqref{eq:twolevel-birth} gives the contribution of scattering to the parent decay,
\begin{equation}
 \begin{aligned}
 \left.\dot N_{2122}\right|_{\rm sc}&=-C_{\rm dep}N_{2122}^3,\\
 C_{\rm dep}&=\gamma_\infty \xi_{\rm eq}(2\beta-\xi_{\rm eq})
 \simeq\frac{3\gamma_H^2}{4\gamma_\infty}.
 \end{aligned}
\label{eq:locked}
\end{equation}
If scattering dominates the loss and the BH mass and spin remain fixed, Eq.~\eqref{eq:locked} determines both occupations after balance is established at $t_{\rm lock}$. For $a=2122,3233$ and $\Delta t=t-t_{\rm lock}$,
\[
 \frac{N_a(t)}{N_a(t_{\rm lock})}
 =\left[1+2C_{\rm dep}N_{2122}^2(t_{\rm lock})\,\Delta t\right]^{-1/2}.
\]
Both occupations thus fall as $(\Delta t)^{-1/2}$ once the second term in brackets dominates. The time to reach $1/\sqrt{2}$ of the initial occupation is $[2C_{\rm dep}N_{2122}^2(t_{\rm lock})]^{-1}$.

Stronger horizon absorption increases both the feeding rate at a given daughter occupation and the equilibrium occupation that stimulates further feeding. Hence $C_{\rm dep}\propto\gamma_H^2$ for $\beta\ll1$, and the depletion time scales as $K_{H,\mathrm s}^{-2}$ for dominant s-wave feeding at fixed escape coefficient and initial occupation. At fixed $M$, the coefficients of $N_{2122}^3$ for scattering [Eq.~\eqref{eq:locked}] and $N_{2122}^2$ for GW annihilation [Eq.~\eqref{eq:gw-power}] both scale as $\alpha^{15}$ to leading order. The extra power of occupation favors scattering while the cloud is dense.

For $\beta\ll1$, Eq.~\eqref{eq:pair-balance} implies $R_H\simeq2R_\infty$. Two feeding events consume four $\ket{2122}$ particles, while $3233+3233\to2122+X_\infty$ returns only one. Scattering alone thus removes three parent particles per escape. The response of the BH can partially offset this loss. Each absorbed partner deposits one unit of angular momentum in the BH, tending to raise its spin above $\chi_{s2}$ and reactivate $\ket{2122}$ superradiance. For these two levels the angular momentum equation~\eqref{eq:ledger} reads
\begin{equation}
 \left.\dot J\right|_{\rm pair}
 =-2\dot N_{2122}^{\rm SR}-3\dot N_{3233}^{\rm SR}+R_H .
\label{eq:pair-flux}
\end{equation}
Near $\chi_{s2}$, if the net BH torque and the angular momentum extracted per unit time by $\ket{3233}$ are both small compared with $R_H$, then $\dot N_{2122}^{\rm SR}\simeq R_H/2\simeq R_\infty$. Superradiance thus supplies about one $\ket{2122}$ particle per escape, reducing the net loss from three particles to about two. The occupation ratio can therefore remain close to Eq.~\eqref{eq:pair-balance} even when BH feedback appreciably slows the decay.

\subsection{Multilevel evolution of the \texorpdfstring{$\ket{2122}$}{2122} cloud}
\label{sec:2122-network}

The two-level model predicts both the occupation ratio and the rate at which the cloud decays. To test these predictions in the presence of additional scattering channels, we return to the $\alpha_0=0.10$ evolution in Fig.~\ref{fig:overview}(a). In addition to $\ket{2122}$ and $\ket{3233}$, this nine-level system includes the ground state $\ket{1011}$ and the $\ket{n233}$ and $\ket{n344}$ levels with $4\le n\le6$.

\begin{figure}[t]
\centering
\includegraphics[width=\columnwidth]{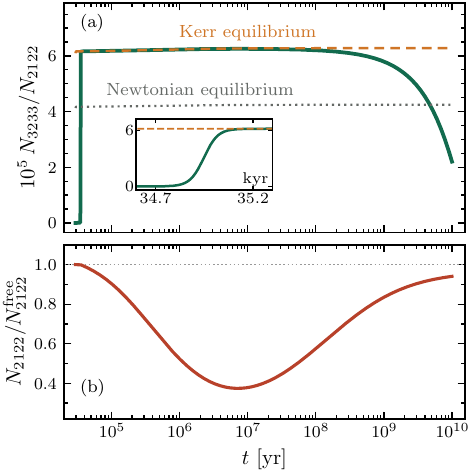}
\caption{Two-level balance during depletion of $\ket{2122}$ ($M_0=10\,\Msun$, $\chi_0=0.9$, $\alpha_0=0.10$). The numerical evolution in Fig.~\ref{fig:overview}(a) includes $\ket{1011}$, $\ket{2122}$, $\ket{n233}$ ($3\le n\le6$) and $\ket{n344}$ ($4\le n\le6$). (a) The solid curve shows the occupation ratio $\xi=N_{3233}/N_{2122}$ in this nine-level system. The dashed and dotted curves give the two-level equilibrium ratio $\xi_{\rm eq}$ from Eq.~\eqref{eq:pair-balance} with Kerr-corrected and Newtonian scattering rates, respectively, at the same evolving BH mass and spin. The inset resolves the rise of $\xi$ in kyr. (b) Occupation of $\ket{2122}$ relative to the free-field evolution at the same age, once both clouds have formed.}
\label{fig:benchmark}
\end{figure}

Figure~\ref{fig:benchmark}(a) compares the occupation ratio $\xi$ in the nine-level evolution (solid) with the two-level prediction $\xi_{\rm eq}$ of Eq.~\eqref{eq:pair-balance}. The dashed curve includes the Kerr factors $K_{H,\mathrm{full}}$ and $K_\infty$ of Sec.~\ref{sec:kerr-current}, whereas the dotted curve uses Newtonian scattering rates. To account for the evolution of the BH during cloud formation and decay, we evaluate both predictions at the same instantaneous coupling $\alpha(t)=GM(t)\mu$ and spin $\chi(t)$.

The two levels approach quasi-equilibrium at about $35$ kyr (inset). Between $10^5$ and $10^8$ yr, both occupations decrease by a factor of about $30$, comparable to the inverse-square-root decline following Eq.~\eqref{eq:locked}. Yet their ratio stays within $1.2\%$ of the Kerr-corrected prediction, which exceeds the Newtonian value by a factor of $1.48$.

Why does the two-level prediction remain accurate when $\ket{2122}$ pairs can also populate higher $\ket{n233}$ levels? The abundant $\ket{3233}$ population itself suppresses the growth of these overtones. For example, a $\ket{4233}$ particle can scatter with a $\ket{3233}$ particle through $3233+4233\to2122+X_\infty$. Unlike escape through a pair of identical particles, this mixed process does not require a second $\ket{4233}$ particle.

For an overtone $a=\ket{n233}$ with $n>3$, let $\gamma_{H,a}$ and $\gamma_{\infty,a}$ denote the coefficients of $2122+2122\to a+X_H$ and $3233+a\to2122+X_\infty$, respectively. At $\xi\simeq\beta/2$, their combined contribution to the stimulated growth rate per overtone particle is
\begin{equation}
 \begin{aligned}
 &\gamma_{H,a}N_{2122}^2-\gamma_{\infty,a}N_{2122}N_{3233}\\
 &\qquad\simeq\gamma_H N_{2122}^2
 \left(\frac{\gamma_{H,a}}{\gamma_H}-\frac{\gamma_{\infty,a}}{2\gamma_\infty}\right).
 \end{aligned}
\label{eq:overtone-growth}
\end{equation}
For $\ket{4233}$ at $\alpha=0.10$ and $\chi_{s2}$, a calculation with Kerr absorption and Newtonian escape gives $0.271$ for the feeding term in parentheses and $0.347$ for the loss term. Their difference is also negative for $n=5,6$. Mixed escape therefore inhibits the growth of all three overtones.

As the cloud becomes dilute, GW transitions disrupt the scattering balance between $\ket{2122}$ and $\ket{3233}$. For each $\ket{3233}$ particle, the stimulated feeding rate decreases as $N_{2122}^2$, whereas the GW transition rate back to $\ket{2122}$ decreases only as $N_{2122}$ [Eq.~\eqref{eq:gw-transition}]. By $10$ Gyr these transitions remove nearly twice as many $\ket{3233}$ particles per unit time as escape through $3233+3233\to2122+X_\infty$. This additional loss drives the occupation ratio down to $\xi=2.20\times10^{-5}$, well below the value $\xi_{\rm eq}=6.28\times10^{-5}$ predicted by scattering alone [Fig.~\ref{fig:benchmark}(a)].

The nearly constant occupation ratio during quasi-equilibrium conceals a substantial acceleration of the parent's decay. In Fig.~\ref{fig:overview}(a), the evolutions with and without scattering reach nearly the same peak occupation, $x_{2122}\simeq0.080$, at about $30.5$ kyr. Scattering subsequently shortens the time for $N_{2122}$ to fall to $1/\sqrt{2}$ of its peak value by a factor of about nine, from $2.29$ to $0.255$ Myr. At fixed BH mass this corresponds to a halving of the annihilation power [Eq.~\eqref{eq:gw-power}].

Figure~\ref{fig:benchmark}(b) compares the $\ket{2122}$ occupations with and without scattering at the same BH age. One free annihilation lifetime after the free cloud forms, the occupation with scattering is only $37.6\%$ of the free-field value.\footnote{We evaluate $\tau_{2122}^{\rm GW}=N_{2122}\omega_{2122}/P_{2122}$ at saturation of $\ket{2122}$, assuming successive superradiant growth of $\ket{1011}$ and $\ket{2122}$ without radiative losses during growth. For Fig.~\ref{fig:benchmark} this gives $5.53$ Myr.} The ratio reaches its minimum shortly thereafter and begins to recover while the two levels are still close to scattering balance in Fig.~\ref{fig:benchmark}(a).

This recovery follows from the different occupation dependence of the two loss mechanisms. In quasi-equilibrium, scattering depletes the parent at a rate proportional to $N_{2122}^3$ [Eq.~\eqref{eq:locked}], whereas GW annihilation removes particles at a rate proportional to $N_{2122}^2$ [Eq.~\eqref{eq:gw-power}]. As the cloud thins, annihilation again dominates and both occupations approach the $1/t$ decay law. By $10$ Gyr their ratio has risen to $0.941$, even though both clouds continue to decay.

The onset of the third stage is instead driven by superradiant growth of $\ket{3233}$. At $\alpha_0=0.10$, the BH spin remains close to $\chi_{s2}$ even at $10$ Gyr [Fig.~\ref{fig:overview}(a)], despite the departure from scattering balance. At $\alpha_0=0.20$, superradiance overtakes scattering as the main source of $\ket{3233}$ particles. The resulting second rise of $N_{3233}$ in Fig.~\ref{fig:overview}(c) accompanies a drop in spin toward $\chi_{s3}$ as the cloud extracts angular momentum from the BH.

\section{Catalytic depletion of the \texorpdfstring{$\ket{3233}$}{3233} cloud}
\label{sec:3233}

The $\ket{3233}$ level that helped deplete the $\ket{2122}$ cloud now grows by superradiance and becomes a parent in its own right. If annihilation governed its decay, this third cloud would be particularly long lived, since at fixed BH mass and occupation its annihilation power is suppressed relative to that of $\ket{2122}$ by four extra powers of $\alpha$ and a much smaller coefficient [Eq.~\eqref{eq:gw-power}].

Scattering into higher levels can instead deplete much of the cloud even when those levels remain sparsely populated. In the evolution with scattering in Fig.~\ref{fig:overview}(c) ($M_0=10\,\Msun$, $\chi_0=0.9$, $\alpha_0=0.20$), the peak occupation of $\ket{7566}$ is less than $0.3\%$ of that of $\ket{3233}$. Yet this single overtone accounts for nearly all the net loss of $\ket{3233}$ through the $\ket{n566}$ family over $10$ Gyr.

\subsection{Catalytic depletion and growth threshold}

\begin{subequations}
\label{eq:cycles}
How can such a small population sustain a large cumulative loss? Figure~\ref{fig:schematic}(c) illustrates two cycles through $\ket{7566}$. In the first, the BH absorbs the partner wave as scattering populates $\ket{7566}$. The daughter then returns to $\ket{3233}$ by emitting a GW:
\begin{equation}
 \begin{aligned}
  3233+3233 &\to 7566+X_H,\\
  7566 &\to 3233+\mathrm{GW}.
 \end{aligned}
 \label{eq:cycle-gw}
\end{equation}
This cycle restores the original daughter occupation and removes one parent particle. Alternatively, two feeding events can be followed by escape scattering:
\begin{equation}
 \begin{aligned}
  3233+3233 &\to 7566+X_H \quad (\times 2),\\
  7566+7566 &\to 3233+X_\infty.
 \end{aligned}
 \label{eq:cycle-esc}
\end{equation}
\end{subequations}
In this case, four parent particles produce two daughters, but only one parent particle returns. The net loss is therefore three particles per cycle.

For a general daughter $\ket{n566}$, the feeding, escape and GW return rates in these two cycles follow from Eqs.~\eqref{eq:kerr-spacing} and~\eqref{eq:scattering-events}:
\begin{equation}
 \begin{aligned}
 R_{H,n}&=\gamma_{H,n}\,N_{3233}^2\,(N_{n566}+1),\\
 R_{\infty,n}&=\gamma_{\infty,n}\,N_{n566}^2\,(N_{3233}+1),\\
 R_{{\rm tr},n}&=\gamma_{{\rm tr},n}\,N_{n566}\,(N_{3233}+1).
 \end{aligned}
\label{eq:member-rates}
\end{equation}

The contributions of these three processes to the occupation equations~\eqref{eq:occupations} are
\begin{equation}
 \begin{aligned}
 \left.\dot N_{n566}\right|_n&=R_{H,n}-2R_{\infty,n}-R_{{\rm tr},n},\\
 \left.\dot N_{3233}\right|_n&=-2R_{H,n}+R_{\infty,n}+R_{{\rm tr},n}.
 \end{aligned}
\label{eq:tower}
\end{equation}
When the daughter reaches a steady state, $\left.\dot N_{n566}\right|_n=0$, the first line of Eq.~\eqref{eq:tower} gives $R_{H,n}=2R_{\infty,n}+R_{{\rm tr},n}$. Eliminating $R_{H,n}$ from the second line yields
\begin{equation}
 \left.\dot N_{3233}\right|_n=-R_{{\rm tr},n}-3R_{\infty,n}.
\label{eq:drain}
\end{equation}
The coefficients in Eq.~\eqref{eq:drain} count the net loss of parent particles per cycle: one in Eq.~\eqref{eq:cycle-gw} and three in Eq.~\eqref{eq:cycle-esc}. The parent can thus decay even while the daughter occupation remains constant.

The same processes that complete these cycles also remove daughters. Can scattering replenish them rapidly enough to sustain the depletion? To determine the growth condition, we divide the first line of Eq.~\eqref{eq:tower} by $N_{n566}$ in the stimulated limit $N_{3233},N_{n566}\gg1$. In terms of $x_a=N_a/(GM_0^2)$ [Eq.~\eqref{eq:birth-units}], we obtain
\begin{equation}
 \begin{gathered}
 \left.\frac{\dd\ln x_{n566}}{\dd t}\right|_n
 \simeq (GM_0^2)^2\gamma_{H,n}\,x_{3233}\left(x_{3233}-x_{{\rm bal},n}\right),\\
 x_{{\rm bal},n}=x_{{\rm crit},n}+\frac{2\gamma_{\infty,n}}{\gamma_{H,n}}x_{n566},\qquad
 x_{{\rm crit},n}=\frac{\gamma_{{\rm tr},n}}{GM_0^2\gamma_{H,n}} .
 \end{gathered}
\label{eq:marginal}
\end{equation}

Here $x_{{\rm bal},n}$ is the balance value of the parent occupation at which feeding offsets both GW return and escape scattering between daughters. When the daughter is dilute, $(2\gamma_{\infty,n}/\gamma_{H,n})x_{n566}\ll x_{{\rm crit},n}$, so escape between two daughters is negligible and $x_{{\rm bal},n}\simeq x_{{\rm crit},n}$. In this dilute, stimulated limit, feeding per daughter scales as $x_{3233}^2$ while GW return scales as $x_{3233}$. The daughter therefore grows only if $x_{3233}>x_{{\rm crit},n}$, as in the scalar case~\cite{Boskovic:2026boh}. Once the daughter accumulates enough for the second term in $x_{{\rm bal},n}$ to matter, escape scattering between daughters limits further growth when $x_{{\rm bal},n}$ reaches $x_{3233}$. At fixed daughter occupation, a larger $\gamma_{{\rm tr},n}$ increases the GW return rate in Eq.~\eqref{eq:drain}. However, it also raises $x_{{\rm crit},n}$ and can thus slow catalytic depletion by preventing the daughter from growing.

\begin{figure}[t]
\centering
\includegraphics[width=\columnwidth]{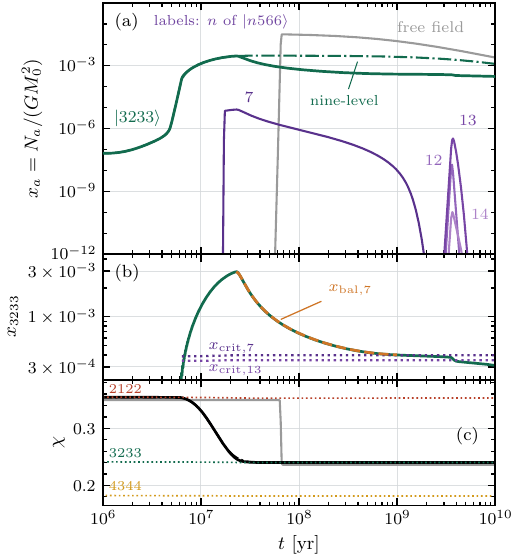}
\caption{Two episodes of depletion of $\ket{3233}$ for $M_0=10\,\Msun$, $\chi_0=0.9$ and $\alpha_0=0.20$. The full (solid) and free-field (gray) models evolve the same 28 levels with and without self-gravitational scattering, respectively. The nine-level model (dash-dotted) retains scattering but excludes the 19 $\ket{n566}$ levels with $6\le n\le24$. (a) Occupations of the parent $\ket{3233}$ and its $\ket{n566}$ daughters. Numbers indicate the principal quantum numbers of daughters whose peak occupations exceed $x=10^{-12}$ in the full model. (b) The parent follows the balance value for $n=7$ (orange dashed) toward its dilute threshold (upper dotted). The lower dotted line is the threshold for $n=13$. (c) BH spin in the three models, with instantaneous saturation spins from the full evolution (dotted).}
\label{fig:tower}
\end{figure}

For the evolving cloud, we integrate each daughter's contribution to the parent equation without assuming a steady state (Appendix~\ref{app:catalysis}). In the $\alpha_0=0.20$ example of Fig.~\ref{fig:overview}(c), the first overtone $\ket{7566}$ reaches a peak occupation of only $x_{7566}=8.19\times10^{-6}$ [Fig.~\ref{fig:tower}(a)], yet accounts for a net loss of $7.41\times10^{-3}$ in $x_{3233}$ over $10$ Gyr. This cumulative loss exceeds even the peak parent occupation, $2.96\times10^{-3}$, because superradiance replenishes $\ket{3233}$ as scattering depletes it.

\subsection{Selection of the daughter levels}
\label{sec:3233-selection}

To compare growth thresholds across daughter levels, we need the ratio of the radiative return coefficient to the feeding coefficient, $x_{{\rm crit},n}=\gamma_{{\rm tr},n}/(GM_0^2\gamma_{H,n})$ [Eq.~\eqref{eq:marginal}]. The leading channels are set by the lowest angular-momentum barrier encountered by the partner wave $X$; the axial angular momentum $m_X$ absorbed by the BH then fixes how much the daughter must radiate on its return.

Let $(\ell_X,j_X,m_X)$ denote the orbital, total and azimuthal angular momenta of the partner wave $X$. Near saturation of $\ket{3233}$ and away from corotation of $X$, the stimulated feeding rate per daughter scales as $\mu\alpha^{2(\ell_X+j_X)+5}\sigma_{3233}^2$ [Eq.~\eqref{eq:point-absorber}]. Since the vector has spin one, $|\ell_X-1|\le j_X\le\ell_X+1$. Only an s wave with $(\ell_X,j_X)=(0,1)$ and a p wave with $(1,0)$ attain the minimum $\ell_X+j_X=1$. Both contribute at order $\alpha^7$; all other partial waves are suppressed by at least two more powers of $\alpha$.

For a stretched parent $b$ ($j_b=m_b=\ell_b+1$), the leading Newtonian source selects the $m_s=+1$ components of the daughter $a$ and the partner wave $X$ [Eqs.~\eqref{eq:source} and~\eqref{eq:app-a-gaunt}]. Their orbital projections, $m_{\ell,a}=m_a-1$ and $m_{\ell,X}=m_X-1$, must therefore share the orbital projection $2\ell_b$ of the pair, subject to the triangle inequalities of Appendix~\ref{app:channels}:
\begin{equation}
 m_{\ell,a}+m_{\ell,X}=2\ell_b,\qquad
 \ell_a\le 2\ell_b+\ell_X .
 \label{eq:daughter-projections}
\end{equation}

For the s wave, $m_{\ell,X}=0$ gives $m_X=+1$. For the $j_X=0$ p wave, $m_X=0$ forces $m_{\ell,X}=-1$ to cancel the spin projection. For the $\ell_b=2$ parent these choices give $m_{\ell,a}=\ell_a=4$ and $5$, respectively, so both daughters are stretched:
\begin{equation}
 \begin{aligned}
  m_X=+1:\quad 3233+3233&\to n455+X_{011},\\
  m_X=0:\quad 3233+3233&\to n566+X_{100},
 \end{aligned}
 \label{eq:daughter-families}
\end{equation}
writing $X_{\ell_X j_X m_X}$. Both waves satisfy $\omega_X>m_X\Omega_H$ at the $\ket{3233}$ saturation spin and are absorbed. Since both have $\ell_X+j_X=1$, their stimulated feeding rates per daughter particle scale as $\mu\alpha^7\sigma_{3233}^2$ [Eq.~\eqref{eq:point-absorber}].

Absorption of $m_X$ units of angular momentum by the BH leaves the daughter to shed $\Delta m=3-m_X$ on its return to $\ket{3233}$. A graviton of gravitational-wave multipole order $L$ can carry at most $L$ units of axial angular momentum. For $\ket{n455}$, $\Delta m=2$ and equal orbital parities allow a \emph{mass quadrupole}, as in the scalar transition $\ket{n44}\to\ket{322}$~\cite{Foster:2026nuz,Boskovic:2026boh,Zhong:2026hci,Benabou:2026dqi}. For $\ket{n566}$, $\Delta m=3$ excludes both mass and current quadrupoles, and the opposite parities allow a \emph{mass octupole}.

The lowest radial states of the two families, $\ket{5455}$ and $\ket{6566}$, show how the return multipole reverses the ordering of the growth thresholds $x_{{\rm crit},n}$. Near the onset of the third stage, where the BH spin is still close to the $\ket{2122}$ Bohr saturation value $\chi_{s2}$, we evaluate the rates at $\alpha=0.20$. Both feeding channels enter at order $\alpha^7$, but the Newtonian feeding coefficient for $\ket{6566}$ is only $0.76\%$ of that for $\ket{5455}$. With hydrogenic wave functions and Bohr spacings, the leading stimulated return rates are
\begin{equation}
 \begin{aligned}
 \frac{R^{\rm tr}_{5455\to3233}}{N_{5455}}
 &\simeq 5.43\times10^{-5}\,\mu\alpha^7\sigma_{3233},\\
 \frac{R^{\rm tr}_{6566\to3233}}{N_{6566}}
 &\simeq 3.27\times10^{-7}\,\mu\alpha^9\sigma_{3233}.
 \end{aligned}
 \label{eq:daughter-returns}
\end{equation}
At the same parent occupation, the return rate per $\ket{6566}$ particle is suppressed both by the extra factor $\alpha^2=0.04$ and by a numerical coefficient smaller by about $166$, giving a ratio of $2.4\times10^{-4}$ relative to $\ket{5455}$. Taking the ratio of radiative return to feeding as in Eq.~\eqref{eq:marginal} yields
\[
 \frac{x_{\rm crit}(\ket{6566})}{x_{\rm crit}(\ket{5455})}
 \simeq \frac{2.4\times10^{-4}}{0.0076}\simeq\frac{1}{32}.
\]
The extra factor of $\alpha^2$ alone would leave $\ket{6566}$ with the higher threshold; the much smaller octupole coefficient is what makes it far easier to sustain.

The analytic comparisons above use Newtonian scattering rates, hydrogenic wave functions and Bohr level spacings. Can Kerr corrections enhance the feeding of $\ket{n455}$ enough for these levels to grow? For a dilute daughter in the stimulated limit, $R_{H,n}/R_{{\rm tr},n}\simeq x_{3233}/x_{{\rm crit},n}$. If the rate coefficients vary slowly, feeding is therefore most effective relative to GW return at the peak of $x_{3233}$. We test each daughter at this peak on a stimulated-only trajectory with $\alpha_0=0.20$, including superradiance and transitions to other populated levels (Appendix~\ref{app:channels}). For $\ket{5455}$, the horizon feeding rate would have to exceed $9.75$ times its Newtonian value for the daughter to grow. The driven Kerr calculation gives an enhancement of only $K_{H,\mathrm{full}}=2.28$. At this parent peak, none of the tested $\ket{n455}$ levels has positive stimulated growth.

The $+1$ in the receiving factor $N_{n455}+1$ nevertheless supplies daughters even at vanishing occupation. To determine whether this continuous feeding appreciably depletes $\ket{3233}$, we follow direct feeding and GW return for 21 members of the $\ket{n455}$ family on the prescribed histories of Fig.~\ref{fig:overview}(b,c). Even before crediting returns, the cumulative loss is negligible compared with the surviving $\ket{3233}$ population at $10$ Gyr (Appendix~\ref{app:channels}).

In contrast, several members of the $\ket{n566}$ family can grow because of their lower thresholds. Two different members can scatter back into $\ket{3233}$ through $n566+n'566\to3233+X_\infty$ with $n\ne n'$, while a daughter can scatter with the parent through $3233+n566\to2122+X_\infty$. We therefore add the 19 members with $6\le n\le24$ to the nine levels of Sec.~\ref{sec:2122-network}. We refer to the resulting 28-level system with self-gravitational scattering as the \emph{full model}. Figure~\ref{fig:overview}(b,c) compares this model with its free-field counterpart using the prescriptions summarized in Table~\ref{tab:evolution-inputs}.

\subsection{Competition among radial overtones}
\label{sec:3233-overtones}

Which members of the $\ket{n566}$ family dominate the depletion of $\ket{3233}$? Figure~\ref{fig:tower}(a) shows two distinct episodes at $\alpha_0=0.20$. The early decline is driven by $\ket{7566}$, the first radial overtone of $\ket{6566}$, whereas higher overtones, particularly those with $n=12$ and $13$, become populated much later. This succession reflects a competition between the rate at which scattering feeds each overtone and the minimum parent occupation needed to sustain its growth.

The first decline of $\ket{3233}$ begins as $\ket{7566}$ peaks near $23$ Myr. The parent then follows $x_{{\rm bal},7}$ [Eq.~\eqref{eq:marginal}, orange dashed curve in Fig.~\ref{fig:tower}(b)]. Escape initially dominates the daughter losses, raising this balance value well above $x_{{\rm crit},7}\simeq3.98\times10^{-4}$ (upper dotted line). At fixed parent occupation the escape loss per daughter scales as $N_{7566}$, whereas the GW return rate per daughter is independent of $N_{7566}$ [Eq.~\eqref{eq:member-rates}]. As $\ket{7566}$ decays, $x_{{\rm bal},7}$ approaches the dilute threshold, which the parent nearly reaches by $1$ Gyr.

Why does $\ket{6566}$ remain scarce despite its low threshold? Once $\ket{7566}$ is abundant, the loss rate per $\ket{6566}$ particle through $6566+7566\to3233+X_\infty$ grows with $N_{7566}$. This is the same mechanism that suppresses the higher $\ket{n233}$ overtones [Sec.~\ref{sec:2122-network}, Eq.~\eqref{eq:overtone-growth}]. Over $10$ Gyr this mixed channel accounts for $84\%$ of the $\ket{6566}$ particles lost through escape or GW return to $\ket{3233}$.

As $\ket{7566}$ subsides, the parent still exceeds the lower threshold $x_{{\rm crit},13}\simeq3.52\times10^{-4}$ [lower dotted line in Fig.~\ref{fig:tower}(b)]. Can the longer growth interval compensate for weaker feeding? To compare the accumulated logarithmic gains, we integrate Eq.~\eqref{eq:marginal} over an interval $[t_i,t_f]$ in which the daughter is dilute but contains many quanta. Neglecting mixed returns and transitions between members gives
\begin{equation}
 \begin{aligned}
 \Delta\ln x_{n566}&\simeq (GM_0^2)^2\int_{t_i}^{t_f}\!\dd t\,\gamma_{H,n}\,x_{3233}\\
 &\qquad\times\left(x_{3233}-x_{{\rm crit},n}\right).
 \end{aligned}
\label{eq:tower-gain}
\end{equation}
At high parent occupation the larger feeding coefficient favors $n=7$. When $x_{{\rm crit},13}<x_{3233}<x_{{\rm crit},7}$, however, the integrand in Eq.~\eqref{eq:tower-gain} is positive for $n=13$ but negative for $n=7$. How much the higher overtone grows then depends on how long the parent remains in this interval. Since $x_{3233}$ barely exceeds $x_{{\rm crit},13}$, even a modest reduction in feeding can raise the threshold enough to suppress appreciable late growth (Appendix~\ref{app:catalysis}).

The higher overtones produce the second, smaller decline in Fig.~\ref{fig:tower}(a). The $n=12$ population peaks at $3.61$ Gyr, followed by $n=13$ at $3.70$ Gyr with $x_{n566}=3.35\times10^{-7}$, the largest late peak. The latter declines even before $x_{3233}$ falls below $x_{{\rm crit},13}$ because escape raises the occupation needed for balance at finite daughter density [Eq.~\eqref{eq:marginal}]. Annihilation continues to deplete the parent after the overtones subside.

The second decline occurs at nearly constant spin [Fig.~\ref{fig:tower}(c)]. During the earlier superradiant growth of $\ket{3233}$, each particle supplied by the BH extracts three units of angular momentum [Eq.~\eqref{eq:ledger}], driving the spin from $\chi_{s2}$ to $\chi_{s3}\simeq0.24$. At this spin $\ket{4344}$ is still superradiant but would gain only about $0.003$ $e$-folds in $10$ Gyr, too little to form a macroscopic cloud.

The higher overtones return a larger fraction of their particles by GW emission but deplete the parent much less. We count both daughters lost per escape and divide each mixed pair's single parent return equally between the donors (Appendix~\ref{app:catalysis}). Of the daughters lost through escape or GW return by $10$ Gyr, GW emission accounts for $21\%$ for $n=7$ and $98\%$ for $n\ge10$. Since feeding scales as $N_{3233}^2$ at fixed daughter occupation, the dilute parent supplies far fewer particles to the late overtones. The $n\ge10$ group accounts for less than $1\%$ of the net parent loss through $\ket{n566}$.

\subsection{Remnant occupation and the timing of depletion}
\label{sec:3233-remnant}

Even without the $\ket{n566}$ levels, the $\ket{3233}$ cloud can lose particles through $3233+3233\to2122+X_\infty$, followed by reabsorption of the returned $\ket{2122}$ particles once the BH spin falls below $\chi_{s2}$. To isolate the additional depletion through $\ket{n566}$, Table~\ref{tab:remnant} compares the free-field, nine-level and full 28-level models. At $\alpha_0=0.20$ with the BLT annihilation coefficient $C_{2122}^{\rm GW}=1/126$, the full model retains only about one eighth of the free-field $\ket{3233}$ occupation at $10$ Gyr. The nine-level comparison indicates that scattering among the lower levels halves the remnant and that including $\ket{n566}$ reduces it by a further factor of four.

\begin{table*}[t]
\centering
\caption{Remnant occupation and GW emission for $M_0=10\,\Msun$ and $\chi_0=0.9$. The free and full models evolve the same 28 levels without and with scattering, respectively. The nine-level model retains scattering but omits $\ket{n566}$. BLT and \GuoEtAl\ denote the two $\ket{2122}$ annihilation coefficients of Sec.~\ref{sec:setup-radiation}. We report the BH age $t_{2122}^{\rm end}$ at the end of the second stage for the free-field and full models (Appendix~\ref{app:evolution}). We evaluate $x_{3233}$ at $10$ Gyr and integrate both line powers from birth to that age. The last two columns give the ratios of the energies in the full model to those in the free field for $\ket{3233}$ annihilation and the $3233\to2122$ transition. Comparisons involving the nine-level model remain provisional.}
\label{tab:remnant}
\small
\setlength{\tabcolsep}{2.5pt}
\begin{tabular*}{\textwidth}{@{\extracolsep{\fill}}lc*{10}{c}@{}}
\toprule
 & & \multicolumn{2}{c}{$t_{2122}^{\rm end}$ (Myr)}
 & \multicolumn{3}{c}{$10^3 x_{3233}$}
 & \multicolumn{3}{c}{$10^6 E_{3233}^{\rm ann}/M_0$}
 & \multicolumn{2}{c}{Full/free energy ratios}\\
\cmidrule(lr){3-4}\cmidrule(lr){5-7}\cmidrule(lr){8-10}\cmidrule(l){11-12}
$\alpha_0$ & $C_{2122}^{\rm GW}$ & free & full & free & nine & full & free & nine & full
 & $E_{3233}^{\rm ann}$ & $E_{3233\to2122}$\\
\midrule
$0.15$ & BLT & $6210$ & $1410$ & $24.70$ & $1.042$ & $0.8953$ & $66.55$ & $0.2527$ & $0.2424$ & $0.00364$ & $2.12\times10^4$\\
       & \GuoEtAl & $5890$ & $1170$ & $24.66$ & $1.040$ & $0.8821$ & $72.39$ & $0.2592$ & $0.2471$ & $0.00341$ & $3.38\times10^4$\\
$0.20$ & BLT & $63.7$ & $6.40$ & $2.477$ & $1.234$ & $0.3104$ & $5893$ & $369.7$ & $14.30$ & $0.00243$ & $3.99\times10^4$\\
       & \GuoEtAl & $62.0$ & $5.45$ & $2.476$ & $1.236$ & $0.3104$ & $5893$ & $368.2$ & $14.24$ & $0.00242$ & $6.69\times10^4$\\
\bottomrule
\end{tabular*}
\end{table*}

The lifetime of the preceding $\ket{2122}$ cloud affects the timing of depletion more than the remnant in this example. A larger surviving $\ket{2122}$ population stimulates more $3233\to2122$ transitions [Eq.~\eqref{eq:gw-transition}], delaying superradiant growth of $\ket{3233}$. Increasing $C_{2122}^{\rm GW}$ from the BLT value to that of \GuoEtAl\ advances the end of the second stage from a BH age of $6.40$ Myr to $5.45$ Myr, yet leaves nearly the same $\ket{3233}$ occupation at $10$ Gyr. Once $\ket{2122}$ becomes dilute, the competition between feeding and return in the $\ket{n566}$ family governs the catalytic loss [Eq.~\eqref{eq:marginal}]. At $\alpha_0=0.20$ both episodes end well before $10$ Gyr. A sensitivity test with a substantially smaller annihilation coefficient gives the same qualitative result (Sec.~\ref{sec:obs-sensitivity}).

At $\alpha_0=0.15$, by contrast, much less time is available for catalytic depletion. In the evolution underlying Fig.~\ref{fig:overview}(b), $\ket{7566}$ peaks only at $7.67$ Gyr and remains appreciably populated as the higher overtones grow. The two episodes therefore overlap, allowing the higher overtones to scatter with $\ket{7566}$ through $7566+n566\to3233+X_\infty$. At $10$ Gyr the $n=12$ and $13$ populations are still growing. With the BLT value of $C_{2122}^{\rm GW}$, the nine-level comparison indicates that adding $\ket{n566}$ reduces the remnant by only $14\%$, compared with $75\%$ at $\alpha_0=0.20$.

The extent of catalytic depletion thus depends on both the growth thresholds of the daughters and the time available for successive overtones to grow. Scattering can drain the parent by repeatedly replenishing a sparsely populated daughter. Each time a daughter returns by a GW transition, the cycle removes one parent particle and emits one graviton. The same cycles that deplete the cloud can therefore sustain its transition lines.

\section{Gravitational-wave and spin signatures}
\label{sec:obs}

Scattering can affect the two sources of GW emission in opposite ways. It shortens the period of high occupation that dominates annihilation, yet allows different levels to coexist and radiate through transitions. At fixed BH mass and spin, the power in the transition $b\to a$ scales as $N_b(N_a+1)$ (Sec.~\ref{sec:setup-radiation}). Scattering populates $\ket{3233}$ while $\ket{2122}$ is still abundant, enhancing $3233\to2122$. In the third stage, $\ket{3233}$ itself stimulates the return $7566\to3233$.

By contrast, the power in the annihilation line at angular frequency $2\omega_a$ scales as $N_a^2$. For a stretched level $a$, the energy radiated in this line over $[t_i,t_f]$ follows from Eq.~\eqref{eq:gw-power}:
\begin{equation}
 E_a^{\rm ann}=\int_{t_i}^{t_f}P_a\,\dd t
 =\int_{t_i}^{t_f} C_a^{\rm GW}\alpha^{4\ell_a+12}
 \frac{G N_a^2}{r_g^4}\,\dd t .
\label{eq:line-energy}
\end{equation}
The factor $N_a^2$ weights the dense phase most heavily. The integral follows the evolving $\alpha$ and $r_g=GM$, as well as $C_a^{\rm GW}$ when it depends on $\alpha$.

For each example in Fig.~\ref{fig:overview}, we compare the GW emission and BH spin with those of the free-field reference of Sec.~\ref{sec:setup-overview}. Unless otherwise specified, we use $M_0=10\,\Msun$, $\chi_0=0.9$ and the BLT annihilation coefficient $C_{2122}^{\rm GW}=1/126$.

\subsection{Annihilation of the \texorpdfstring{$\ket{2122}$}{2122} cloud}
\label{sec:obs-annihilation}

The occupation ratio in Fig.~\ref{fig:benchmark}(b) approaches unity as both clouds decay. How closely does the annihilation strain track this recovery? For a GW line of power $P$ and frequency $f$ at distance $D$, the mean square strain averaged over source orientations and a wave period is $h^2=GP/(\pi^2D^2f^2)$. Annihilation in level $a$ gives $f_a^{\rm ann}=\omega_a/\pi$. At fixed $\mu$, both $r_g$ and $\alpha$ are proportional to $M$, so Eq.~\eqref{eq:gw-power} gives $P_{2122}\propto M^{12}N_{2122}^2$. At equal distance and for the same $C_{2122}^{\rm GW}$, the strain ratio is therefore
\begin{equation}
 \frac{h_{2122}}{h_{2122}^{\rm free}}
 =\frac{N_{2122}}{N_{2122}^{\rm free}}
 \left(\frac{M}{M^{\rm free}}\right)^6
 \frac{\omega_{2122}^{\rm free}}{\omega_{2122}} .
\label{eq:strain-ratio}
\end{equation}
In the nine-level evolution of Fig.~\ref{fig:overview}(a), we compare the two clouds at the same BH age, one free annihilation lifetime after the free cloud forms. The occupation ratio of $0.376$ then gives a strain ratio of $0.383$. By $10$ Gyr the strain ratio has risen to $0.96$. In contrast, the cumulative energy radiated in the $\ket{2122}$ annihilation line from birth to this age is only $24.5\%$ of the free-field value [Eq.~\eqref{eq:line-energy}], reflecting the rapid depletion of the cloud during its dense phase.

Scattering suppresses annihilation by reducing the occupation of $\ket{2122}$ and, at the two larger couplings, by shortening the second stage [Fig.~\ref{fig:overview}(b,c)]. To compare the emission over equal durations, we first evaluate Eq.~\eqref{eq:line-energy} over one free annihilation lifetime $\tau_{2122}^{\rm GW}$ (Sec.~\ref{sec:2122-network}) starting at cloud formation in each model. For the three examples in Fig.~\ref{fig:overview}, the energy ratios relative to the free field are $0.276$, $0.139$ and $0.0674$ in order of increasing $\alpha_0$. To account for the different durations of the second stage at $\alpha_0=0.15$ and $0.20$, we instead integrate the power from birth to each model's own $t_{2122}^{\rm end}$ (Table~\ref{tab:remnant}). The corresponding ratios fall to $0.120$ and $0.055$, respectively.

Table~\ref{tab:second-scan} extends the comparison over one free lifetime to a wider range of couplings and two choices of the $\ket{2122}$ annihilation coefficient. This separate nine-level survey uses stimulated rates and Bohr transition spacings (Appendix~\ref{app:evolution}). For either coefficient, scattering suppresses both the strain and the radiated energy more strongly as $\alpha_0$ increases. The smaller BLT coefficient leaves more time for scattering to deplete the cloud before its particles annihilate.

\begin{table}[!tb]
\caption{Annihilation of $\ket{2122}$ in the nine-level survey with stimulated rates and Bohr transition spacings ($M_0=10\,\Msun$, $\chi_0=0.9$). Each ratio compares scattering with the free field at the same annihilation coefficient. We integrate the line power for one free lifetime from formation in each model and evaluate the strain at the end of that interval. Both clouds remain in the second stage.}
\label{tab:second-scan}
\centering
\begin{tabular*}{\columnwidth}{@{\extracolsep{\fill}}lcccc@{}}
\toprule
 & \multicolumn{2}{c}{$h_{2122}/h_{2122}^{\rm free}$}
 & \multicolumn{2}{c}{$E_{2122}^{\rm ann}/E_{2122}^{\rm ann,free}$}\\
\cmidrule(lr){2-3}\cmidrule(l){4-5}
$\alpha_0$ & BLT & \GuoEtAl & BLT & \GuoEtAl\\
\midrule
$0.075$ & $0.473$ & $0.536$ & $0.375$  & $0.448$\\
$0.10$  & $0.383$ & $0.440$ & $0.276$  & $0.340$\\
$0.15$  & $0.239$ & $0.279$ & $0.139$  & $0.179$\\
$0.20$  & $0.137$ & $0.163$ & $0.0675$ & $0.0903$\\
\bottomrule
\end{tabular*}
\end{table}

\begin{figure*}[t]
\centering
\includegraphics[width=\textwidth]{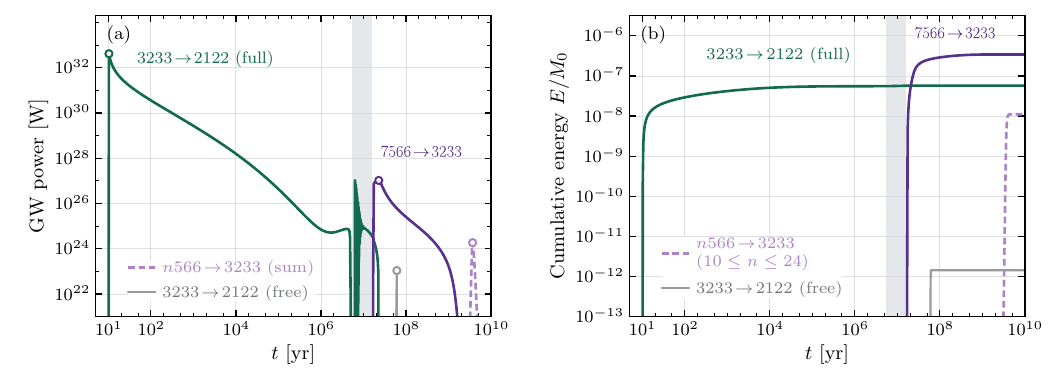}
\caption{In the full model, $3233\to2122$ reaches the highest GW power (a), but $7566\to3233$ overtakes it in cumulative energy at $20.9$ Myr (b). We use the parameters of Fig.~\ref{fig:overview}(c) ($M_0=10\,\Msun$, $\chi_0=0.9$, $\alpha_0=0.20$) and the BLT annihilation coefficient $C_{2122}^{\rm GW}=1/126$. The dark green and dark purple curves show $3233\to2122$ and $7566\to3233$, respectively. The light purple dashed curve sums $n566\to3233$ over $10\le n\le24$; the gray curve shows $3233\to2122$ in the free-field reference. Open circles mark the sampled power maxima in (a). We integrate the power from BH birth ($t=0$), including the bursts in the shaded interval, where individual amplitudes are sensitive to the prescription for spontaneous production.}
\label{fig:transition-budget}
\end{figure*}

\subsection{Suppression of \texorpdfstring{$\ket{3233}$}{3233} annihilation}
\label{sec:obs-3233}

The remnant of $\ket{3233}$ measures how many particles survive, whereas the annihilation energy depends on when the cloud was depleted. Since the power scales as $N_{3233}^2$ at fixed mass [Eq.~\eqref{eq:line-energy}], removing particles near the occupation peak suppresses the integrated emission more strongly than losing the same number late in the decay.

This sensitivity to the timing of depletion is evident in Table~\ref{tab:remnant}. At $\alpha_0=0.20$, the full model retains about $1/8$ of the free-field occupation at $10$ Gyr but radiates only $1/412$ of the free-field annihilation energy. The nine-level comparison suggests that scattering among the lower levels suppresses this energy by a factor of about $16$, while the early growth of the $\ket{n566}$ levels [Fig.~\ref{fig:tower}(a)] suppresses it by a further factor of $26$. At $\alpha_0=0.15$, by contrast, catalytic depletion sets in much later (Sec.~\ref{sec:3233-remnant}), and including the $\ket{n566}$ levels reduces the annihilation energy by only $4\%$ relative to the nine-level model. Despite their limited effect on annihilation at this coupling, the same sparsely populated levels can dominate the energy radiated through GW transitions.

\subsection{Peak power and cumulative transition energy}
\label{sec:obs-transitions}

The transition with the highest peak power need not radiate the most energy. The $3233\to2122$ and $7566\to3233$ lines turn on at different stages and persist for very different durations, so their relative contributions depend on the age of the cloud. As in the scalar case~\cite{Benabou:2026dqi}, we compare the energy emitted up to a given age $t$. Each transition $b\to a$ emits a graviton of energy $\Delta\omega=\omega_b-\omega_a$. Weighting the event rate in Eq.~\eqref{eq:occupations} by this instantaneous spacing gives
\begin{equation}
 E_{b\to a}(t)=\int_0^t \Delta\omega(t')\,R^{\rm tr}_{b\to a}(t')\,\dd t' .
 \label{eq:transition-energy}
\end{equation}
The integrand is the instantaneous GW power of the line. We rank individual transition lines by their peak power and cumulative radiated energy at the source. Figure~\ref{fig:transition-budget} compares these quantities at $\alpha_0=0.20$, where the two episodes of emission are well separated.

In the free field, stimulated GW transitions back to $\ket{2122}$ inhibit the growth of $\ket{3233}$ until the $\ket{2122}$ cloud has largely decayed [Eqs.~\eqref{eq:sr-source} and~\eqref{eq:gw-transition}]. The two levels thus have little overlap in time, and the $3233\to2122$ line peaks only at $61.1$ Myr [gray curve in Fig.~\ref{fig:transition-budget}(a)]. Self-gravitational scattering instead populates $\ket{3233}$ while $\ket{2122}$ is still abundant. The resulting transition power peaks at $4.14\times10^{32}$ W just $10.3$ yr after BH birth. By $91$ yr, the line has already radiated half the energy it emits over $10$ Gyr.

The catalytic cycle through $\ket{7566}$ produces a much weaker but longer-lived signal. Scattering continually replenishes $\ket{7566}$ as it decays through the mass-octupole transition to $\ket{3233}$ [Eqs.~\eqref{eq:member-rates} and~\eqref{eq:tower}]. The peak power of $3233\to2122$ exceeds that of $7566\to3233$ by a factor of nearly $4\times10^5$ [Fig.~\ref{fig:transition-budget}(a)]. Yet $7566\to3233$ overtakes $3233\to2122$ in cumulative energy at $20.9$ Myr [Fig.~\ref{fig:transition-budget}(b)] and radiates about six times as much energy by $10$ Gyr.

The declining population of $\ket{3233}$ limits the supply of particles to higher overtones (Sec.~\ref{sec:3233-overtones}). At $\alpha_0=0.20$, the transitions from $\ket{n566}$ to $\ket{3233}$ with $10\le n\le24$ together account for only $2.7\%$ of the cumulative transition energy at $10$ Gyr [light purple dashed curve in Fig.~\ref{fig:transition-budget}(b)], compared with $83\%$ from $\ket{7566}$ alone. At $\alpha_0=0.15$, catalytic depletion begins much later, and $7566\to3233$ overtakes $3233\to2122$ only at $8.95$ Gyr. Its share of the cumulative transition energy reaches $54\%$ by $10$ Gyr.

At both couplings, self-gravity thus changes which transitions dominate the GW spectrum. The largest peak power shifts from $2122\to1011$ to $3233\to2122$, while the largest cumulative energy by $10$ Gyr shifts from $3233\to2122$ to $7566\to3233$. Unlike annihilation lines at $f_a^{\rm ann}\simeq\mu/\pi$, transition lines probe the level spacing, $f_{b\to a}=\Delta\omega/(2\pi)$, and therefore occur at much lower frequencies of order $\mu\alpha^2$. For the system in Fig.~\ref{fig:transition-budget}, the relativistic level spacings [Eq.~\eqref{eq:kerr-spacing}] give frequencies of $1.52$ and $0.99$ Hz at the respective power maxima of $3233\to2122$ and $7566\to3233$. At a distance of $10$ kpc, the corresponding root mean square strains are $2.18\times10^{-23}$ and $5.29\times10^{-26}$.

\subsection{Sensitivity to the annihilation rate}
\label{sec:obs-sensitivity}

The lifetime of $\ket{2122}$ affects both the growth of $\ket{3233}$ and the strength of the $3233\to2122$ line. To test this dependence, we replace the BLT value of $C_{2122}^{\rm GW}$ in the full and free models by the smaller coefficient from the SuperRad saturation fit~\cite{Siemonsen:2022yyf}. Since our couplings lie below the range of the tabulated powers, we use the fit only as a sensitivity test. At $\alpha_0=0.20$ the $\ket{3233}$ cloud in the full model reaches the reference occupation $x_{\rm macro}$ (Appendix~\ref{app:evolution}) at $27.00$ rather than $10.42$ Myr, yet its $10$ Gyr remnant decreases by only $0.016\%$.

The enhancement of $3233\to2122$ is much more sensitive to this change because slower annihilation leaves more $\ket{2122}$ particles to stimulate the transition when $\ket{3233}$ grows. The energy emitted in this line by $10$ Gyr increases by a factor of $1.49$ with scattering but about $39$ without it. The larger increase in the free field reduces the full-to-free energy ratio from $3.99\times10^4$ to $1.53\times10^3$.

In the full model, $7566\to3233$ overtakes $3233\to2122$ in cumulative energy at $38.9$ Myr with the fit, compared with $20.9$ Myr for the BLT coefficient [Fig.~\ref{fig:transition-budget}(b)]. Despite the delay, $7566\to3233$ supplies $78.12\%$ of the transition energy by $10$ Gyr. The full-to-free $\ket{3233}$ annihilation-energy ratio changes only from about $1/412$ to $1/408$. At $\alpha_0=0.15$, however, the fit delays $\ket{3233}$ growth enough that $2122\to1011$ leads in free-field transition energy. The corresponding full evolution lacks a converged $10$ Gyr result (Appendix~\ref{app:evolution}).

\subsection{Effect of scattering on BH spin evolution}
\label{sec:obs-spin}

The same stimulated transitions that power the $3233\to2122$ line also delay spin extraction by $\ket{3233}$. While $\ket{2122}$ is abundant, the return rate per $\ket{3233}$ particle can exceed its superradiant growth rate. Scattering shortens this delay by depleting $\ket{2122}$. Consider the two evolutions in Fig.~\ref{fig:tower}(c), with $\alpha_0=0.20$ and the BLT annihilation coefficient for $\ket{2122}$. At a BH age of $10$ Myr, $\ket{3233}$ is already extracting angular momentum in the full model, whereas the free-field evolution is still in the second stage. The spin is therefore lower with scattering, $\chi_{\rm full}-\chi_{\rm free}=-0.0187$.

At late times the spin difference reverses sign because the two BHs approach different saturation spins. At fixed boson mass, the more massive BH has a larger $\alpha=GM\mu$ and hence a higher $\chi_{s3}$, since corotation with $\ket{3233}$ gives $\chi_{s3}\simeq4\alpha/3$ at leading order (Sec.~\ref{sec:setup-field}). By $10$ Gyr the BH retains $0.916M_0$ with scattering and $0.900M_0$ without it, giving a spin difference of $+0.0040$. At $\alpha_0=0.15$ the difference at $10$ Gyr is also positive ($+0.0016$). Scattering can thus advance the onset of spin extraction while leaving the BH with a higher spin at saturation.

\section{Discussion and conclusions}
\label{sec:robustness}
\label{sec:conclusions}

Self-gravity has little effect on the decay of the fastest-growing vector level, yet it can dominate the depletion of the excited states that grow as the BH spins down. We followed the evolution of a massive vector cloud around an isolated Kerr BH by coupling the level occupations to the BH mass and spin. For the dominant gravitational scattering channels, we obtained the transfer rates from the fluxes of driven Proca waves on Kerr. Two effects protect the vector ground state from the rapid depletion that self-gravity can cause in the scalar $\ket{211}$ cloud~\cite{Foster:2026nuz,Boskovic:2026boh,Zhong:2026hci}. The vector ground state carries its angular momentum in the spin of the field, which changes the allowed partner waves. At saturation of $\ket{1011}$, the BH amplifies the s-wave partners allowed at leading order, returning particles to the ground state. The vector ground state also annihilates more rapidly~\cite{Baryakhtar:2017ngi,Siemonsen:2019ebd}, leaving too little time for the leading forward channels, which require a p-wave partner, to drain it in the regime studied here.

At the lower saturation spin of $\ket{2122}$, the BH can absorb an s-wave partner. Pairs of $\ket{2122}$ particles then feed $\ket{3233}$, while pairs of $\ket{3233}$ particles scatter back into $\ket{2122}$ and eject a vector particle to infinity. In the resulting quasi-equilibrium, the two populations decline at nearly the same fractional rate. The angular momentum deposited in the BH revives superradiance and partially replenishes $\ket{2122}$.

When $\ket{3233}$ itself grows by superradiance, a different mechanism becomes important. Both scalar and vector clouds can sustain a succession of radiative returns through higher overtones~\cite{Foster:2026nuz,Boskovic:2026boh,Zhong:2026hci,Benabou:2026dqi}. For vectors, the return multipole helps select which family can grow. Rapid quadrupole emission keeps the tested $\ket{n455}$ levels dilute, whereas the slower octupole return allows feeding to outpace radiative losses for several $\ket{n566}$ levels. A pair of $\ket{3233}$ particles can produce a $\ket{n566}$ daughter and a partner that falls into the BH. A GW return restores one parent particle for every two consumed. Escape scattering restores one for every four consumed in the two feeding events. Repeating either cycle can drain the parent even if the daughter remains sparsely populated.

Depleting a dense cloud suppresses annihilation, whereas maintaining two populations simultaneously enhances GW transitions between them. In our 28-level evolution with $M_0=10\,\Msun$, $\chi_0=0.9$, $\alpha_0=0.20$ and the BLT annihilation coefficient for $\ket{2122}$, scattering reduces the energy radiated by $\ket{3233}$ annihilation over $10$ Gyr by a factor of about $400$ relative to the free field (Table~\ref{tab:remnant}). Among the transitions, $3233\to2122$ reaches the highest peak power. The much weaker $7566\to3233$ line radiates about six times as much energy over the same interval because scattering sustains it for millions of years (Fig.~\ref{fig:transition-budget}). In this example $\ket{3233}$ begins to extract spin earlier with scattering, yet the BH retains more mass and hence has a higher saturation spin at $10$ Gyr.

The identity of the dominant late overtone can be more sensitive to the scattering rates than the cumulative depletion through the entire $\ket{n566}$ family. For the dominant scattering channels, we compute the driven Proca response on Kerr while retaining Newtonian self-gravity and BH recoil (Appendix~\ref{app:kerr}). Partial cancellation between the direct and recoil terms can amplify the effect of relativistic corrections to the interaction. The GW transition rates likewise retain hydrogenic matrix elements despite the relativistic corrections to the level spacings. In the $\alpha_0=0.20$ example, modest changes in the feeding coefficients of the $n\ge10$ overtones can suppress the late burst or change which overtone dominates. The cumulative loss through the family changes little because $\ket{7566}$ accounts for nearly all of it and we do not vary its feeding coefficient in this test (Appendix~\ref{app:catalysis}).

A relativistic treatment of the interaction itself would help determine which daughter levels can grow near threshold. The contribution of additional levels also deserves further study, particularly when the driving frequency approaches a bound-state resonance (Appendix~\ref{app:channels}). Near such degeneracies, evolving the mode amplitudes rather than their occupations alone would allow for coherent mixing. A statistical description of particle production and absorption could also clarify how strongly damped levels are repopulated when their mean occupations fall below unity and test the origin of the short bursts in Fig.~\ref{fig:transition-budget}.

The distinction between peak power and cumulative energy has important implications for GW searches. Observations of an individual continuous-wave source sample only a short interval in the life of a cloud, whereas a stochastic background receives contributions from clouds at different evolutionary stages~\cite{Benabou:2026dqi}. Assessing the relative importance of annihilation and transition signals will require following their frequencies and luminosities across the astrophysical distribution of BH masses, spins and ages. The sustained emission from $\ket{7566}$ illustrates a more general feature of gravitational atoms: even a sparsely populated level can strongly influence both the cloud dynamics and its radiation if scattering continually replenishes it.

\noindent\emph{Note added.} While this manuscript was in preparation, a preprint~\cite{Baryakhtar:2026v1} on self-gravity in superradiant vector clouds appeared on arXiv. Both studies find that self-gravity leaves the vector ground state largely unaffected while accelerating the depletion of $\ket{2122}$. For the dominant scattering channels we adopt the hybrid Kerr treatment summarized in Table~\ref{tab:scattering-methods}. We solve the sourced Proca equation on Kerr and determine the absorption and escape rates from the particle-number fluxes through the horizon and at infinity, respectively. We show how competition between gravitational feeding and radiative return selects $\ket{n566}$ over $\ket{n455}$ for catalytic depletion of $\ket{3233}$ and allows the resulting GW transition lines to dominate the cumulative transition energy despite their lower peak power.

\begin{acknowledgments}
This work is supported by the National Natural Science Foundation of China Grants No. 12588101, No. 12422502, No. 12547110,  No. 12235019, and No. 12447101.
\end{acknowledgments}

\appendix
\addtocontents{toc}{\protect\AppendixContents}

\section{Newtonian scattering amplitudes and rates}
\label{app:newtonian}

For a channel $b+c\to a+X$, the three bound states determine the source $\mathbf S$ in Eq.~\eqref{eq:source}. We derive the two quantities needed for the rates in Sec.~\ref{sec:setup-rates}: the coefficient of the regular wave at small radius for absorption, and the amplitude of the outgoing wave for escape. We follow $1011+1011\to2122+X_H$ from the bound wave functions to the p-wave absorption rate.

We measure position $\mathbf r$ in units of $r_{\rm B}$ and time $\tau=\mu\alpha^2t$ in units of the inverse Bohr energy. The dimensionless Hamiltonian is $h_0=-\nabla^2/2-1/r$ and $\epsilon_a=-1/(2n_a^2)$. Thus $\epsilon_X=\epsilon_b+\epsilon_c-\epsilon_a$ and $m_X=m_b+m_c-m_a$ [Eq.~\eqref{eq:conservation}].

\subsection{Angular reduction of the gravitational source}

We write $R_a=R_{n_a\ell_a}$ for the real radial function in Eq.~\eqref{eq:vsh}. With $L_d^{(\lambda)}$ the generalized Laguerre polynomial of degree $d$ and parameter $\lambda$, the solution normalized to $\int_0^\infty r^2 R_{n\ell}^2\,\dd r=1$ is
\begin{equation}
 \begin{aligned}
 R_{n\ell}(r)&=\frac{2}{n^2}\sqrt{\frac{(n-\ell-1)!}{(n+\ell)!}}\,
 e^{-r/n}\left(\frac{2r}{n}\right)^\ell\\
 &\quad\times L_{n-\ell-1}^{(2\ell+1)}(2r/n).
 \end{aligned}
 \label{eq:app-a-orbital}
\end{equation}
For $s=-1,0,1$, write $C_{a,s}=\langle 1\,s;\ell_a\,m_a{-}s|j_a\,m_a\rangle$ for the coefficient of $Y_{\ell_a,m_a-s}\boldsymbol\chi^s$ in Eq.~\eqref{eq:vsh}. Polarization orthogonality pairs equal $s$ in $\rho^{ab}=\boldsymbol\psi_a^*\!\cdot\boldsymbol\psi_b$, so each product has azimuthal number $p=(m_b-s)-(m_a-s)=m_b-m_a$. Thus $\rho^{ab}=\sum_L\rho^{ab}_{Lp}(r)Y_{Lp}(\hat{\mathbf r})$, with
\begin{equation}
 \begin{aligned}
 \rho^{ab}_{Lp}(r)&=R_a R_b\sum_s C_{a,s}^* C_{b,s}\\
 &\quad\times\int\dd\Omega\,Y_{Lp}^*
 Y_{\ell_a,m_a-s}^*Y_{\ell_b,m_b-s} .
 \end{aligned}
 \label{eq:app-a-gaunt}
\end{equation}
With $r_<=\min(r,y)$ and $r_>=\max(r,y)$, the expansion
\[
 \frac{1}{|\mathbf r-\mathbf y|}=
 \sum_{L,p'}\frac{4\pi}{2L+1}\frac{r_<^L}{r_>^{L+1}}
 Y_{Lp'}(\hat{\mathbf r})Y_{Lp'}^*(\hat{\mathbf y})
\]
selects $p'=p$ in Eq.~\eqref{eq:vab}. Splitting the radial integral at $y=r$ gives
\begin{equation}
 \begin{aligned}
 V^{\rm N}_{ab}&=-\sum_L\frac{4\pi}{2L+1}Y_{Lp}\,K_L[\rho^{ab}_{Lp}](r),\\
 K_L[\rho](r)&=\int_0^\infty y^2\dd y\,\frac{r_<^L}{r_>^{L+1}}\rho(y)\\
 &=\frac{1}{r^{L+1}}\int_0^r y^{L+2}\rho(y)\,\dd y\\
 &\quad+r^L\int_r^\infty y^{1-L}\rho(y)\,\dd y .
 \end{aligned}
 \label{eq:app-a-kernel}
\end{equation}
Only the dipole contributes to the recoil subtraction $\mathbf r\cdot\nabla V_{ab}^{\rm N}(0)$: $rY_{1p}$ is linear in $\mathbf r$ and Eq.~\eqref{eq:app-a-kernel} gives $\lim_{r\to0}K_1[\rho](r)/r=\int_0^\infty\rho(y)\,\dd y$. The BH-frame potential $V_{ab}$ thus uses $K_L^{\rm eff}=K_L$ for $L\ne1$ and
\begin{equation}
 \begin{aligned}
 K_1^{\rm eff}[\rho](r)
 &=K_1[\rho](r)-r\int_0^\infty\rho(y)\,\dd y\\
 &=-r\int_0^r\!\left[1-(y/r)^3\right]\rho(y)\,\dd y .
 \end{aligned}
 \label{eq:app-a-k1-eff}
\end{equation}
The exterior shells drop out because their dipole field accelerates the BH and the particle equally.

Acting on the spin-$s$ component of donor $c$, the potential adds $p$ to its orbital projection, giving $p+m_c-s=m_X-s$. For partner orbital angular momentum $\ell$, the contribution of the $ab$ density to this source component is
\begin{equation}
 \begin{aligned}
 S_{\ell s}^{ab|c}(r)
 &=\int\dd\Omega\,Y_{\ell,m_X-s}^*
 \boldsymbol\chi^{s*}\!\cdot(V_{ab}\boldsymbol\psi_c)\\
 &=-R_c C_{c,s}\sum_L\frac{4\pi}{2L+1}K_L^{\rm eff}[\rho^{ab}_{Lp}](r)\\
 &\quad\times\int\dd\Omega\,Y_{\ell,m_X-s}^*Y_{Lp}Y_{\ell_c,m_c-s}.
 \end{aligned}
 \label{eq:app-a-projection}
\end{equation}
The triples $(\ell_a,\ell_b,L)$ and $(L,\ell_c,\ell)$ in Eqs.~\eqref{eq:app-a-gaunt} and~\eqref{eq:app-a-projection} must satisfy the triangle inequalities and have even sums. For $b\ne c$ both orderings drive the same harmonic, so $S_{\ell s}=S_{\ell s}^{ab|c}+S_{\ell s}^{ac|b}$. Identical donors contribute only $S_{\ell s}=S_{\ell s}^{ab|b}$ [Eq.~\eqref{eq:source}].

For $b=c=1011$ and $a=2122$, both levels have $s=+1$, with $R_{10}=2e^{-r}$ and $R_{21}=re^{-r/2}/(2\sqrt{6})$ [Eq.~\eqref{eq:app-a-orbital}]. Using $Y_{11}^*=-Y_{1,-1}$ gives $\rho^{ab}=-R_{21}R_{10}Y_{1,-1}/\sqrt{4\pi}$. The minus signs in the density and Eq.~\eqref{eq:app-a-kernel} cancel, and the two donor harmonics give $(4\pi/3)Y_{00}^2=1/3$. Hence
\begin{equation}
 \begin{aligned}
 \mathbf S&=S_{1,+1}Y_{1,-1}\boldsymbol\chi^{+1},\\
 S_{1,+1}&=\frac{R_{10}}{3}K_1^{\rm eff}[R_{21}R_{10}].
 \end{aligned}
 \label{eq:app-a-p-source}
\end{equation}
The partner is a p wave with $m_X=0$ and $\epsilon_X=-7/8$. Its absorption depends on the slope of the radial response at the origin.

\subsection{Recoil and the frame of the absorber}

The slope in Eq.~\eqref{eq:kappa-leading} is measured in the BH rest frame. To relate it to the center-of-mass description, let $\mathbf p=-i\nabla$ be the momentum in Bohr units and $\mathbf v$ the BH velocity in units of $\alpha$. In the center-of-mass frame the BH momentum is opposite to the total cloud momentum. Its kinetic energy in Bohr units is therefore $q(\sum_i\mathbf p_i)^2/2$, where $i$ labels the particles and $q=\mu/M$~\cite{Foster:2026nuz,Boskovic:2026boh}. The diagonal terms give a reduced-mass correction that we neglect in $h_0$. The cross terms $q\sum_{i<j}\mathbf p_i\cdot\mathbf p_j$ give the mean-field interaction $-\mathbf v\cdot\mathbf p$, with $\mathbf v=-q\langle\sum_i\mathbf p_i\rangle$.

Write the direct cloud potential in Bohr units as $\phi=\Phi/\alpha^2$. The boost $U=\exp[-i\mathbf v(\tau)\cdot\mathbf r]$ to the instantaneous BH frame shifts the momentum by $U\mathbf p U^\dagger=\mathbf p+\mathbf v$. Since $\phi$ commutes with $U$, the transformed Hamiltonian is
\begin{equation}
 \begin{aligned}
 h_{\BH}&=U(h_0+\phi-\mathbf v\cdot\mathbf p)U^\dagger
 +i(\partial_\tau U)U^\dagger\\
 &=h_0+\phi+\mathbf r\cdot\partial_\tau\mathbf v
 -\tfrac12\mathbf v^2 .
 \end{aligned}
 \label{eq:app-a-boost}
\end{equation}
The last term changes only the common phase. Since $\partial_\tau\mathbf v=-\nabla\phi(0)$, the other two potential terms give precisely the subtraction in Eq.~\eqref{eq:bh-frame}.

For identical donors $b=c$, let $\delta=\epsilon_b-\epsilon_a$ and $\mathbf D=\langle a|\mathbf r|b\rangle$. Taking the $ab$ matrix element of $[h_0,\mathbf r]=-i\mathbf p$ gives $\langle a|\mathbf p|b\rangle=-i\delta\mathbf D$. The corresponding harmonic of the BH velocity in the mode expansion~\eqref{eq:modes} is
\[
 \mathbf v_{ab}=-q c_a^*c_b e^{-i\delta\tau}\langle a|\mathbf p|b\rangle
 =i q c_a^*c_b e^{-i\delta\tau}\delta\mathbf D .
\]
Acting on donor $b$, the first-order boost $-i\mathbf v_{ab}\cdot\mathbf r$ produces a component at $\epsilon_b+\delta=\epsilon_X$. After factoring out the common amplitude in Eq.~\eqref{eq:source}, the boost adds $\delta(\mathbf D\cdot\mathbf r)\boldsymbol\psi_b$ to the center-of-mass response. Thus
\begin{equation}
 \mathbf X_{\rm cm}-\mathbf X_{\BH}
 =-\delta(\mathbf D\cdot\mathbf r)\boldsymbol\psi_b .
 \label{eq:app-a-partner-diff}
\end{equation}
The difference vanishes at the origin and decays exponentially at infinity. It leaves the s-wave value and the outgoing amplitude unchanged but can shift the p-wave slope for $\ell_b=0$. For the channel in Eq.~\eqref{eq:app-a-p-source}, the addition theorem gives $\mathbf D\cdot\mathbf r=-\sqrt{4\pi}\,D_r rY_{1,-1}/3$, where $D_r=\int_0^\infty y^3R_{21}R_{10}\,\dd y=256/(81\sqrt{6})$. Projecting Eq.~\eqref{eq:app-a-partner-diff} onto $Y_{1,-1}\boldsymbol\chi^{+1}$ gives the slope difference for the radial coefficient $R_{X,1}$:
\begin{equation}
 R_{X,1}^{{\rm cm}\,\prime}(0)-R_{X,1}^{\BH\,\prime}(0)
 =\frac{\delta}{3}D_r R_{10}(0),
 \label{eq:app-a-slope}
\end{equation}
where primes denote $\dd/\dd r$ and $\delta=-3/8$. In the center-of-mass frame we therefore apply $\nabla-i\mathbf v$ to the envelope before projecting onto the p wave.

\subsection{Coulomb Green function}

We now work in the BH frame. For a fixed polarization $s$ write $S_\ell=S_{\ell s}$ and let $R_{X,\ell}$ multiply $Y_{\ell,m_X-s}\boldsymbol\chi^s$ in $\mathbf X$. Since the radial part of $\nabla^2$ acts as $R\mapsto (rR)''/r$ and the angular Laplacian has eigenvalue $-\ell(\ell+1)$, multiplying Eq.~\eqref{eq:source} by $2r$ gives
\begin{equation}
 \underbrace{\left[\partial_r^2+2\epsilon_X+\frac{2}{r}
 -\frac{\ell(\ell+1)}{r^2}\right]}_{\mathcal L_\ell}
 (rR_{X,\ell})=2r S_\ell .
 \label{eq:app-a-radial}
\end{equation}
Let $f_\ell$ and $w_\ell$ be homogeneous solutions regular at the origin and decaying or outgoing at infinity, respectively. Their Wronskian $\mathcal W_\ell=f_\ell w_\ell'-f_\ell'w_\ell$ is constant. For $\mathcal L_\ell G_\ell(r,y)=\delta(r-y)$, continuity and the unit jump $\partial_r G_\ell|_{y^-}^{y^+}=1$ fix the Green function. Convolution with $2yS_\ell(y)$ gives
\begin{equation}
 \begin{aligned}
 G_\ell(r,y)&=\frac{f_\ell(r_<)w_\ell(r_>)}{\mathcal W_\ell},\\
 rR_{X,\ell}(r)&=\frac{2}{\mathcal W_\ell}
 \bigg[w_\ell(r)\int_0^r\!\dd y\,y f_\ell(y)S_\ell(y)\\
 &\qquad+f_\ell(r)\int_r^\infty\!\dd y\,y w_\ell(y)S_\ell(y)\bigg].
 \end{aligned}
 \label{eq:app-a-green}
\end{equation}
The second integral fixes the leading behavior at the origin; the first determines the outgoing amplitude.

For $\epsilon_X<0$, put $\beta=\sqrt{-2\epsilon_X}$, $\nu=1/\beta$ and $z=2\beta r$. Dividing the homogeneous equation by $4\beta^2$ gives the Whittaker operator $\partial_z^2-1/4+\nu/z-\ell(\ell+1)/z^2$. Its regular and decaying solutions are $f_\ell=M_{\nu,\ell+1/2}(z)$ and $w_\ell=W_{\nu,\ell+1/2}(z)$, respectively. At small $z$,
\[
 f_\ell\sim z^{\ell+1},\qquad
 w_\ell\sim\frac{\Gamma(2\ell+1)}{\Gamma(\ell+1-\nu)}z^{-\ell},
\]
where $\Gamma$ is the Euler gamma function. Taking derivatives with respect to $r$ gives $\mathcal W_\ell=-2\beta\Gamma(2\ell+2)/\Gamma(\ell+1-\nu)$. At $\nu=\ell+1,\ell+2,\ldots$ the Wronskian vanishes at a hydrogenic pole (Appendix~\ref{app:poles}). Away from the poles, a regular BH-frame source $S_\ell=O(r^\ell)$ makes the first term in brackets in Eq.~\eqref{eq:app-a-green} of order $r^{\ell+3}$. Dividing by $r^{\ell+1}$ and taking $r\to0$ therefore gives
\begin{equation}
 \begin{aligned}
 a_\ell&\equiv\lim_{r\to0}\frac{R_{X,\ell}(r)}{r^\ell}\\
 &=\frac{2(2\beta)^{\ell+1}}{\mathcal W_\ell}
 \int_0^\infty\!\dd r\,r w_\ell(r)S_\ell(r)\\
 &=-\frac{2(2\beta)^\ell\Gamma(\ell+1-\nu)}{\Gamma(2\ell+2)}\\
 &\quad\times\int_0^\infty\!\dd r\,r W_{\nu,\ell+1/2}(2\beta r)S_\ell(r) .
 \end{aligned}
 \label{eq:app-a-origin}
\end{equation}
In the center-of-mass frame $-\mathbf v\cdot\mathbf p$ differentiates $R_{10}$, giving $S_1=O(1)$, but the first term in Eq.~\eqref{eq:app-a-green} is still $O(r^3)$ and does not affect the p-wave slope.

For the source in Eq.~\eqref{eq:app-a-p-source}, $\beta=\sqrt{7}/2$. Inserting the dipole integral~\eqref{eq:app-a-k1-eff} gives the BH-frame slope $a_1=R_{X,1}'(0)$ as a single radial integral over the known potential:
\[
 \begin{aligned}
 a_1={}&-\frac{2\beta\,\Gamma(2-\nu)}{9}
 \int_0^\infty\!\dd r\,r W_{\nu,3/2}(2\beta r)\\
 &\quad\times R_{10}(r)K_1^{\rm eff}[R_{21}R_{10}](r).
 \end{aligned}
\]

For $\epsilon_X>0$ let $k=\sqrt{2\epsilon_X}$. The regular and irregular Coulomb functions $F_\ell^{\rm C}$ and $G_\ell^{\rm C}$ at $(-1/k,kr)$ approach the sine and cosine of a common phase whose radial derivative tends to $k$. Hence $f_\ell=F_\ell^{\rm C}$ and the outgoing solution $w_\ell=G_\ell^{\rm C}+iF_\ell^{\rm C}$ have $\mathcal W_\ell=-k$. The source decays exponentially, leaving only the first integral in Eq.~\eqref{eq:app-a-green} at infinity:
\begin{equation}
 rR_{X,\ell}\ \sim\
 -\frac{2}{k}\,w_\ell(r)
 \int_0^\infty\!\dd y\,y F_\ell^{\rm C}(-1/k,ky)S_\ell(y).
 \label{eq:app-a-outgoing}
\end{equation}

\subsection{Horizon absorption and escape rates}

We factor $N_a\sigma_b\sigma_c$ out of both fluxes as in Eq.~\eqref{eq:rate-norm}. To normalize the absorption rate, we compare the regular wave with a bound mode of unit occupation.

Let $a_{n\ell}=\lim_{r\to0}R_{n\ell}(r)/r^\ell$. Using $L_d^{(\lambda)}(0)=(d+\lambda)!/(d!\lambda!)$ for integer $\lambda\ge0$ in Eq.~\eqref{eq:app-a-orbital} gives
\begin{equation}
 |a_{n\ell}|^2=\frac{2^{2\ell+2}(n+\ell)!}
 {n^{2\ell+4}(n-\ell-1)![(2\ell+1)!]^2}.
 \label{eq:app-a-hydrogenic-origin}
\end{equation}
Dividing $C_{n\ell j}$ of Ref.~\cite{Baumann:2019eav} in the convention of Eq.~\eqref{eq:sr-rate} by $|a_{n\ell}|^2$ in Eq.~\eqref{eq:app-a-hydrogenic-origin} cancels all dependence on $n$ and gives the matching factor
\begin{equation}
 \begin{aligned}
 D_{\ell j}&=2^{2j-1}\left[\frac{\ell!(2\ell+1)!}{(\ell+j)!(\ell+j+1)!}\right]^2\\
 &\quad\times\left[1+\frac{2[1-(\ell-j)^2]}{\ell+j}\right]^2 .
 \end{aligned}
 \label{eq:app-a-dlj}
\end{equation}
In particular, $D_{01}=1/2$ and $D_{10}=9/2$.

At fixed $\ell,j,m_X$ the point absorber matches the driven and unforced waves in the same way. Writing $a_\ell^{(s)}$ for the origin coefficient in Eq.~\eqref{eq:app-a-origin} for polarization $s$, we invert Eq.~\eqref{eq:vsh} to obtain
\[
 a_{\ell j m_X}=\sum_s
 \langle 1\,s;\ell\,m_X{-}s|j\,m_X\rangle^*a_\ell^{(s)} .
\]
The amplitudes within each partial wave therefore add before squaring. For a bound mode of unit occupation the inward number flux is $-\Gamma_{n\ell jm}$. Replacing $C_{n\ell j}$ in Eq.~\eqref{eq:sr-rate} by $D_{\ell j}|a_{\ell j m_X}|^2$ and evaluating $g_{jm_X},d_{jm_X}$ at $\omega_X$ gives
\[
 \begin{aligned}
 \mu\alpha^7\kappa^{\rm NR}_{\ell j m_X}
 &=-\frac{2}{GM}D_{\ell j}|a_{\ell j m_X}|^2\\
 &\quad\times g_{jm_X}d_{jm_X}\alpha^{2\ell+2j+5}.
 \end{aligned}
\]
With $GM\mu=\alpha$ and $d_{jm_X}=-2\rp GM\varpi_X$, this is Eq.~\eqref{eq:point-absorber}. The fluxes of orthogonal partial waves add.

For $1011+1011\to2122+X_H$, the squared projections of $Y_{1,-1}\boldsymbol\chi^{+1}$ onto $j=0,1,2$ are $1/3,1/2,1/6$. The leading $j=0$ wave has $g_{00}=1$ and $\varpi_X=\omega_X$, so its weight gives the p-wave prefactor $4D_{10}/3=6$ in Eq.~\eqref{eq:kappa-leading}. For $2122+2122\to3233+X_H$, the s wave $Y_{00}\boldsymbol\chi^{+1}$ lies entirely in $j=m_X=1$, giving $4D_{01}=2$.

For escape, the speed $k/(\mu r_{\rm B})=\alpha k$, area element $r_{\rm B}^2r^2\dd\Omega$ and density $r_{\rm B}^{-3}N_a\sigma_b\sigma_c|\mathbf X|^2$ give the scale $\alpha/r_{\rm B}=\mu\alpha^2$ in Eq.~\eqref{eq:rate-norm}. Each angular component contributes $\lim_{r\to\infty}k|rR_{X,\ell}|^2$ to $c_\infty^{\rm NR}$. The unit sine amplitude of $F_\ell^{\rm C}$ requires a factor $\sqrt{2/\pi}$ for normalization per unit $k$. Since $\dd\epsilon_X=k\,\dd k$, the energy-normalized solution and its overlap are
\[
 u_\ell=\sqrt{\frac{2}{\pi k}}\,F_\ell^{\rm C},\qquad
 I_{\ell s}=\int_0^\infty\!\dd r\,r u_\ell(r)S_{\ell s}(r).
\]
Equation~\eqref{eq:app-a-outgoing} then gives $rR_{X,\ell}\sim-\sqrt{2\pi/k}\,w_\ell I_{\ell s}$. With $|w_\ell|\to1$, the flux is $2\pi|I_{\ell s}|^2$ per component, giving Eq.~\eqref{eq:cinf} upon summation over $\ell$.

For $1011+1011\to2122+X_H$ at $\rp=2$ and $\omega_X/\mu\to1$, Eq.~\eqref{eq:app-a-slope} brings both frames into agreement (Table~\ref{tab:coefficients}). Using the uncorrected center-of-mass slope overestimates the BH-frame rate by a factor of about $96$; omitting recoil gives a factor of $2.2$.

The orbitals in $2122+2122\to3233+X_H$ match those in scalar $211+211\to322+X_H$~\cite{Foster:2026nuz,Boskovic:2026boh}. Applying the scalar absorption factor to $|R_{X,0}(0)|^2=0.033414$ gives $0.067\rp$ [Eq.~(S58) of Ref.~\cite{Boskovic:2026boh}]. Our event rates~\eqref{eq:rate-coefficients} reproduce the two absorption and two escape coefficients in Eqs.~(19)--(21) of Ref.~\cite{Baryakhtar:2026v1} to the quoted precision. For absorption we compare $\kappa=\rp c_{\rm abs}$ at $\alpha=0.10$: the leading p wave at $\chi=0.38$ for $1011$ pairs and the seven-wave sum at $\chi=0.19$ for $2122$ pairs.

\subsection{Bound-state poles in the driven response}
\label{app:poles}

In $2122+4233\to4344+X_H$ the two $n=4$ Bohr energies cancel, leaving $\epsilon_X=-1/8$ and $m_X=1$. The angular projections in Eqs.~\eqref{eq:app-a-gaunt} and~\eqref{eq:app-a-projection} allow an s wave in both donor orderings. This wave lies exactly at the $\ket{2011}$ pole at Bohr order, so level splittings and exchange with the horizon become important even at weak coupling.

For a sourced partial wave with $\ell=\ell_X$, the regular and decaying Coulomb solutions become proportional at $\epsilon_{n_p}=-1/(2n_p^2)$ for integer $n_p>\ell$. The Wronskian in Eq.~\eqref{eq:app-a-origin} then vanishes. To isolate the pole~\cite{Boskovic:2026boh}, project Eq.~\eqref{eq:source} at energy $\epsilon$ onto the normalized radial eigenfunction $R_{n_p\ell}$. Its coefficient in the response is the source overlap divided by $\epsilon-\epsilon_{n_p}$. Taking the origin limit gives, for each polarization,
\begin{equation}
 \begin{aligned}
 a_\ell(\epsilon)&=a_\ell^{\rm reg}(\epsilon)
 +\frac{a_{n_p\ell}\mathcal M_{n_p\ell}}{\epsilon-\epsilon_{n_p}},\\
 \mathcal M_{n_p\ell}&=\int_0^\infty\!\dd r\,r^2 R_{n_p\ell}^* S_\ell .
 \end{aligned}
 \label{eq:app-d-residue}
\end{equation}
The coefficient $a_{n_p\ell}$ of $r^\ell$ belongs to the same orbital, so its phase cancels in the residue. The source includes both donor orderings for $b\ne c$ and only one for $b=c$.

Projecting the overlaps onto $p=(n_p,\ell,j,m_X)$ with the conjugate coefficients of Eq.~\eqref{eq:vsh} gives $\mathcal M_p$. We retain the hydrogenic residue but move the pole to the quasibound frequency $\tilde\omega_p=\omega_p+i\Gamma_p/2$. For the real drive $\omega_X$ of Eq.~\eqref{eq:conservation}, we express the detuning $\delta_p$ and the occupation growth or decay rate $\gamma_p$ in Bohr units:
\begin{equation}
 \begin{aligned}
 \delta_p-i\gamma_p/2&=\frac{\omega_b+\omega_c-\omega_a-\tilde\omega_p}{\mu\alpha^2},\\
 \gamma_p&=\frac{\Gamma_p}{\mu\alpha^2} .
 \end{aligned}
 \label{eq:app-d-gap}
\end{equation}
The factor of two arises because the amplitude varies as $e^{\Gamma_p t/2}$ and the occupation as $e^{\Gamma_p t}$. For frequencies in units of $(GM)^{-1}$ the divisor in both expressions is $GM\mu\alpha^2=\alpha^3$.

For each resonant partial wave retained in the evolution we add the shifted pole amplitude to the projected regular part at $\epsilon_{n_p}$ before squaring. We evaluate the horizon factors in Eq.~\eqref{eq:point-absorber} at $\omega_p$. With $d_p=2\rp GM(m_X\Omega_H-\omega_p)$, the pole term alone gives
\[
 \kappa^{\rm pole}=-2D_{\ell j}g_{jm_X}d_p\,\alpha^{2\ell+2j-3}
 \frac{|a_{n_p\ell}\mathcal M_p|^2}{\delta_p^2+(\gamma_p/2)^2} .
\]
The angular projection is already included in $\mathcal M_p$. For $\gamma_p<0$ the BH absorbs the partner and feeds $a$, whereas for $\gamma_p>0$ it amplifies the partner and reverses the transfer into $b,c$. A change of sign of $\delta_p$ alone can alter the interference but cannot reverse the flux.

Fitting the regular part with a quartic on both sides of $\epsilon_{n_p}$ and restoring the Coulomb pole at independent offsets reproduces the full amplitude in all 33 resonant channels of the nine-level basis to within $0.12\%$ of the larger of the full and pole amplitudes in magnitude.

\section{Driven Proca field on Kerr and particle-number fluxes}
\label{app:kerr}

For $2122+2122\to3233+X_H$, the bound modes determine the spatial source $\mathbf S=V_{3233,2122}\boldsymbol\psi_{2122}$ at $\omega_X=2\omega_{2122}-\omega_{3233}$. To obtain the horizon flux we need the four-vector source and the field it drives on Kerr. We match the two source descriptions in the cloud and derive the fluxes that determine both rates in Eq.~\eqref{eq:rate-norm}.

\subsection{Matching to the nonrelativistic source}
\label{app:kerr-source}

At $r\sim r_{\rm B}$ and $\alpha\ll1$, the spatial part of Eq.~\eqref{eq:proca-sourced} must reduce to Eq.~\eqref{eq:source}. In weak-field Cartesian coordinates write $\mathcal A^i=e^{-i\omega_X t}[\boldsymbol{\mathcal A}(\mathbf r)]^i$ and $J^i=e^{-i\omega_X t}[\mathbf J(\mathbf r)]^i$ for $i=1,2,3$. The positive-frequency part of Eq.~\eqref{eq:nr-field} and the envelope in Eq.~\eqref{eq:source} then give
\[
 \boldsymbol{\mathcal A}\simeq
 \frac{e^{i(\omega_X-\mu)t}}{\sqrt{2\mu}}\boldsymbol\Psi_X
 =\underbrace{\frac{q c_a^*c_bc_c}{\sqrt{2\mu r_{\rm B}^3}}}_{\mathcal N_{abc}}\mathbf X .
\]

For $J^t=O(\alpha|\mathbf J|)$ or smaller, both $\partial_t J^t$ and the spatial divergence are at most of order $|\mathbf J|/r_{\rm B}$, since $\omega_X\simeq\mu$ and $r_{\rm B}^{-1}=\mu\alpha$. Thus the gradient term in Eq.~\eqref{eq:proca-sourced} scales as
\[
 \frac{|\nabla_i(\nabla_\nu J^\nu)|}{\mu^2}
 =O\!\left(\frac{|\mathbf J|}{(\mu r_{\rm B})^2}\right)
 =O(\alpha^2|\mathbf J|) .
\]
The leading spatial forcing is therefore $-\mathbf J$. On the left, $g^{tt}\partial_t^2$ gives $(1+2GM/r)\omega_X^2$ to first order in $GM/r$. After the rest-mass cancellation the redshift term contributes $2GM\mu^2/r$: since $GM/r=O(\alpha^2)$ and $\omega_X-\mu=O(\mu\alpha^2)$, the error is $O(\mu^2\alpha^4)$. Spatial metric corrections multiply derivatives of order $r_{\rm B}^{-2}$ and enter at this higher order. Connection terms and frame dragging are also subleading.

Using $\omega_X^2-\mu^2\simeq2\mu(\omega_X-\mu)$ and $H_0=-\nabla^2/(2\mu)-\alpha/r$ from Eq.~\eqref{eq:schrodinger}, we obtain
\begin{equation}
 \begin{aligned}
 -\mathbf J
 &\simeq\left[\nabla^2+\omega_X^2-\mu^2
                  +\frac{2GM\mu^2}{r}\right]\boldsymbol{\mathcal A}\\
 &\simeq 2\mu\big[(\omega_X-\mu)-H_0\big]\boldsymbol{\mathcal A}\\
 &\simeq 2\mu^2\alpha^2\mathcal N_{abc}(\epsilon_X-h_0)\mathbf X\\
 &=2\mu^2\alpha^2\mathcal N_{abc}\mathbf S .
 \end{aligned}
 \label{eq:app-b-match}
\end{equation}
Here $H_0=\mu\alpha^2h_0$ and $\omega_X-\mu=\mu\alpha^2\epsilon_X$, so Eq.~\eqref{eq:source} gives the last line. Matching fixes the spatial source in the cloud but leaves its time component and strong-field continuation undetermined.

\subsection{Kerr bound states and the four-vector source}
\label{app:kerr-embedding}

We use Kerr modes for the bound states $a,b,c$ in Eq.~\eqref{eq:source}, retaining the Newtonian interaction and BH recoil in Eq.~\eqref{eq:vab}. From here on we measure lengths and times in units of $GM$, so $\mu=\alpha$, $r_{\rm B}=\alpha^{-2}$ and $r_\pm=1\pm\sqrt{1-\chi^2}$. Write $\Delta=(r-r_+)(r-r_-)$ and $\Sigma=r^2+\chi^2\cos^2\theta$.

For one bound mode let $w=\tilde\omega_a$ be its complex frequency and $m=m_a$. The separation of Frolov, Krtou\v{s}, Kubiz\v{n}\'ak and Santos~\cite{Frolov:2018ezx,Dolan:2018dqv} expresses its positive-frequency field $A^{+\mu}$ in terms of a scalar potential $Z$. In Boyer--Lindquist coordinates $(t,r,\theta,\phi)$,
\begin{equation}
 \begin{gathered}
 A^{+\mu}=B^{\mu\lambda}\partial_\lambda Z,\qquad
 Z=R(r)\Theta(\theta)e^{-iwt+im\phi},\\
 B^{\mu\rho}(g_{\rho\lambda}+i\nu h_{\rho\lambda})=\delta^\mu{}_{\lambda}.
 \end{gathered}
 \label{eq:app-b-separation}
\end{equation}
Here $\nu$ is the separation parameter. Our sign convention for the principal two-form $h$ is
\[
 \begin{aligned}
 h={}&r(\dd t-\chi\sin^2\theta\,\dd\phi)\wedge\dd r\\
 &+\chi\sin\theta\cos\theta\,\dd\theta\wedge
 [(r^2+\chi^2)\dd\phi-\chi\,\dd t].
 \end{aligned}
\]
Define $q_r=1+\nu^2r^2$, $q_\theta=1-\chi^2\nu^2\cos^2\theta$, $K_r=(r^2+\chi^2)w-\chi m$, $K_\theta=m-\chi w\sin^2\theta$ and $\eta=w+\chi\nu^2(m-\chi w)$. The radial and angular equations of Ref.~\cite{Dolan:2018dqv} are
\begin{equation}
 \begin{aligned}
 0={}&q_r\partial_r\!\left(\frac{\Delta}{q_r}\partial_r R\right)\\
 &+\left[\frac{K_r^2}{\Delta}+\left(\frac{2}{q_r}-1\right)
 \frac{\eta}{\nu}-\frac{\mu^2q_r}{\nu^2}\right]R ,
 \end{aligned}
 \label{eq:app-b-radial}
\end{equation}
\begin{equation}
 \begin{aligned}
 0={}&\frac{q_\theta}{\sin\theta}\partial_\theta
 \!\left(\frac{\sin\theta}{q_\theta}\partial_\theta\Theta\right)\\
 &-\left[\frac{K_\theta^2}{\sin^2\theta}
 +\left(\frac{2}{q_\theta}-1\right)\frac{\eta}{\nu}
 -\frac{\mu^2q_\theta}{\nu^2}\right]\Theta .
 \end{aligned}
 \label{eq:app-b-angular}
\end{equation}
For each trial $w$, we multiply Eq.~\eqref{eq:app-b-angular} by $q_\theta$ to remove apparent singularities and project onto spherical harmonics of fixed $m$ and parity. Regularity on the axis selects $\nu$. For the stretched modes we follow the branch $\nu\simeq-w/j$ at small $\alpha$, setting the coefficient of $Y_{jm}$ in $\Theta e^{im\phi}$ to unity.

The radial boundary conditions select $w$. Equation~\eqref{eq:app-b-radial} gives horizon exponents $\pm i\rho_+$, with $\rho_\pm=(2r_\pm w-\chi m)/(r_+-r_-)$. At infinity it reduces through order $1/r$ to $R''+[-k^2+2(2w^2-\mu^2)/r]R=0$, where $k=\sqrt{\mu^2-w^2}$ and $\mathrm{Re}\,k>0$. The ingoing and decaying solutions thus satisfy~\cite{Percival:2020skc}
\begin{equation}
 \begin{aligned}
 R_{\rm in}&\sim(r-r_+)^{-i\rho_+},\\
 R_{\rm dec}&\sim e^{-kr}r^{(2w^2-\mu^2)/k}.
 \end{aligned}
 \label{eq:app-b-boundaries}
\end{equation}

We match the logarithmic derivatives $R_{\rm in}'/R_{\rm in}=R_{\rm dec}'/R_{\rm dec}$ at a common radius, selecting the root with $\mu^2/k\to n$ in the hydrogenic limit. Matching the amplitudes fixes the relative normalization.

To reconstruct the field at the horizon we use ingoing coordinates $(T,r,\theta,\varphi)$ with $T=v-r$, where $v$ is advanced time. Writing $T=t+f(r)$ and $\varphi=\phi+g(r)$ gives
\[
 f'=\frac{2r}{\Delta},\qquad g'=\frac{\chi}{\Delta}.
\]
In this chart the Kerr line element is
\begin{equation}
 \begin{aligned}
 \dd s^2={}&-\dd T^2+\dd r^2-2\chi\sin^2\theta\,\dd r\,\dd\varphi
 +\Sigma\,\dd\theta^2\\
 &+(r^2+\chi^2)\sin^2\theta\,\dd\varphi^2\\
 &+\frac{2r}{\Sigma}
 (\dd T+\dd r-\chi\sin^2\theta\,\dd\varphi)^2 .
 \end{aligned}
 \label{eq:app-b-metric}
\end{equation}
The Fourier factor transforms as $e^{-iwt+im\phi}=e^{-iwT+im\varphi}P_{wm}(y)$, where $y=r-r_+$ and $d=r_+-r_-$. Since $wf'-mg'=\rho_+/y-\rho_-/(y+d)$, we obtain, up to a constant normalization,
\begin{equation}
 P_{wm}(y)=
 \exp\!\left[i\rho_+\ln\frac{y}{d}
 -i\rho_-\ln\!\left(1+\frac{y}{d}\right)\right].
 \label{eq:app-b-phase}
\end{equation}
The factor $y^{i\rho_+}$ cancels the singular power in $R_{\rm in}$. We therefore use $P_{wm}R$ in Eq.~\eqref{eq:app-b-separation} in the regular chart. In $h$, the combinations wedged with $\dd r$ and $\dd\theta$ become $\dd T-\chi\sin^2\theta\,\dd\varphi$ and $(r^2+\chi^2)\dd\varphi-\chi(\dd T+\dd r)$, respectively.

Lowering the index gives $A^+_\lambda=g_{\lambda\mu}B^{\mu\rho}\partial_\rho Z$. In particular, the radial component on a slice of constant $T$ is $A_r^{+(T)}=A_r^{+(t)}-f'A_t^+-g'A_\phi^+$. For the Newtonian integral we identify $(r,\theta,\varphi)$ on this slice with Euclidean spherical coordinates. At $T=0$ the spatial covector in the corresponding unit basis is
\[
 \mathbf U_a=\left(A_r^{+(T)},\frac{A_\theta^+}{r},
 \frac{A_\varphi^+}{r\sin\theta}\right)_{T=0}.
\]
We normalize the bound mode by $2\mu\int_{r_+}^\infty r^2\dd r\int\dd\Omega\,|\mathbf U_a|^2=1$.

The potential in Eq.~\eqref{eq:vab} couples different radii, so a radial phase in the density affects the result. To construct the source we remove the coordinate phase of each mode at its real frequency $\omega_a=\mathrm{Re}\,w$. We continue this phase smoothly to the horizon by replacing $y$ in Eq.~\eqref{eq:app-b-phase} by $y_* = y+0.4e^{-y/6}$ in the source alone. In Bohr coordinates $x=\alpha^2 r$ the normalized input is
\begin{equation}
 \boldsymbol\psi_a(\mathbf x)=
 \sqrt{2\mu r_{\rm B}^3}\,
 P_{\omega_a m_a}^{-1}(y_*)\,\mathbf U_a .
 \label{eq:app-b-envelope}
\end{equation}
Indeed, $\dd^3x=r_{\rm B}^{-3}r^2\dd r\,\dd\Omega$ and $|P_{\omega_a m_a}|=1$. We evaluate the multipole integrals of Appendix~\ref{app:newtonian} with these profiles, taking the density to vanish for $x<\alpha^2r_+$. For the example above, $\boldsymbol\psi_{3233}^*\!\cdot\boldsymbol\psi_{2122}$ has azimuthal number $-1$. Its potential acting on $\boldsymbol\psi_{2122}$ gives $m_X=1$, and the real parts of the two eigenfrequencies give $\omega_X$.

Finally, we restore the phase of the partner at the frequency in Eq.~\eqref{eq:conservation}. Let $S_{\hat r},S_{\hat\theta},S_{\hat\varphi}$ denote the Euclidean components of Eq.~\eqref{eq:source}, including $e^{im_X\varphi}$. We extend the spatial normalization~\eqref{eq:source-embed} to the horizon and choose $J^T=0$. Since $2\mu^2\alpha^2=2\alpha^4$, the source is
\begin{equation}
 \begin{aligned}
 J^\mu={}&-2\alpha^4\mathcal N_{abc}\,e^{-i\omega_X T}
 P_{\omega_X m_X}(y_*)\\
 &\times\left(0,S_{\hat r},\frac{S_{\hat\theta}}r,
 \frac{S_{\hat\varphi}}{r\sin\theta}\right).
 \end{aligned}
 \label{eq:app-b-four-source}
\end{equation}
This choice gives $J^t=-f'J^r=O(\alpha^2)J^r$ at $r\sim r_{\rm B}$, consistent with the matching in Appendix~\ref{app:kerr-source}. The wave equation uses $J_\nu=g_{\nu\lambda}J^\lambda$, so $J_T=g_{Tr}J^r+g_{T\varphi}J^\varphi$ is generally nonzero.

\subsection{Retarded solution of the Proca equation}
\label{app:kerr-retarded}

For the harmonic $E=e^{-i\omega_X T+im_X\varphi}$ with real $\omega_X$, write $\mathcal A_\nu=E\,\mathsf A_\nu(r,\theta)$ and $J^\nu=E\,\mathsf J^\nu(r,\theta)$. Derivatives then act on amplitudes as $D_\lambda=\partial_\lambda+i\pi_\lambda$, where $\pi_\lambda=(-\omega_X,0,0,m_X)_\lambda$. With $\sqrt{-g}=\Sigma\sin\theta$, the full forcing in Eq.~\eqref{eq:proca-sourced} retains the gradient of $d_J$, the amplitude of $\nabla_\lambda J^\lambda/\mu^2$:
\[
 d_J=\frac{D_\lambda(\sqrt{-g}\,\mathsf J^\lambda)}
 {\mu^2\sqrt{-g}},\qquad
 \mathsf f_\nu=-g_{\nu\lambda}\mathsf J^\lambda+D_\nu d_J .
\]

For a covector the connection also acts on the field index. Define the matrices $(C_\lambda)_\nu{}^\rho=\Gamma^\rho_{\lambda\nu}$ using the Christoffel symbols of Eq.~\eqref{eq:app-b-metric}. Then $\nabla_\lambda\mathcal A=E(D_\lambda-C_\lambda)\mathsf A$, with $\mathsf A$ the column of covector components. Taking the divergence on the derivative index gives
\begin{equation}
 \begin{aligned}
 &\frac{1}{\sqrt{-g}}(D_\lambda-C_\lambda)
 \left[\sqrt{-g}\,g^{\lambda\rho}(D_\rho-C_\rho)\mathsf A\right]\\
 &\qquad=\mu^2\mathsf A+\mathsf f .
 \end{aligned}
 \label{eq:app-b-covector}
\end{equation}
In the order $(T,r,\theta,\varphi)$ the scaled inverse metric $\gamma^{\lambda\rho}=\Sigma g^{\lambda\rho}$ is
\[
 \gamma^{\lambda\rho}=
 \begin{pmatrix}
 -\Sigma-2r&2r&0&0\\
 2r&\Delta&0&\chi\\
 0&0&1&0\\
 0&\chi&0&\csc^2\theta
 \end{pmatrix}.
\]
The derivative of the metric density gives $H^\rho=\partial_\lambda(\sin\theta\,\gamma^{\lambda\rho})/\sin\theta=(2,2r-2,\cot\theta,0)$. Writing $D_\lambda-C_\lambda=\partial_\lambda+M_\lambda$, with $M_\lambda=i\pi_\lambda I-C_\lambda$ and $I$ the identity matrix, we expand Eq.~\eqref{eq:app-b-covector} and multiply by $\Sigma$:
\begin{equation}
 \left[\Delta\partial_r^2+\partial_\theta^2
 +L^i\partial_i+V\right]\mathsf A=\Sigma\mathsf f ,
 \label{eq:app-b-pde}
\end{equation}
where $i$ runs over $r,\theta$ and
\[
 \begin{aligned}
 L^i&=H^i I+2\gamma^{i\lambda}M_\lambda,\\
 V&=\gamma^{\lambda\rho}(\partial_\lambda M_\rho+M_\lambda M_\rho)
 +H^\rho M_\rho-\mu^2\Sigma I .
 \end{aligned}
\]
Only the first- and zeroth-order terms mix the components. At the future horizon the coefficient $\Delta$ of the radial second derivative vanishes. A smooth solution there satisfies
\[
 L^r\partial_r\mathsf A=
 \Sigma\mathsf f-(\partial_\theta^2+L^\theta\partial_\theta+V)\mathsf A .
\]
At infinity we choose exponential decay for $\omega_X<\mu$ and the outgoing wave for $\omega_X>\mu$. With the time convention above the latter has radial phase $+\sqrt{\omega_X^2-\mu^2}\,r$ up to logarithmic terms.

On Ricci-flat Kerr the divergence commutes with the wave operator on a covector. Taking the divergence of Eq.~\eqref{eq:proca-sourced} gives
\[
 (\Box-\mu^2)\left(\nabla_\nu\mathcal A^\nu-
 \frac{\nabla_\nu J^\nu}{\mu^2}\right)=0 .
\]
Away from a pole of this homogeneous scalar problem, the retarded boundary conditions force the residual in parentheses to vanish, providing a check on Eq.~\eqref{eq:app-b-pde}.

\subsection{Particle, energy and angular momentum fluxes}
\label{app:kerr-flux}

For a monochromatic response the phases cancel in the current $j_N^\mu$ of Eq.~\eqref{eq:current}. Taking its divergence gives
\[
 \begin{aligned}
 \nabla_\mu j_N^\mu
 &=2\,\mathrm{Im}\!\left[
 \tfrac12\overline{\mathcal F}_{\mu\nu}\mathcal F^{\mu\nu}
 +\overline{\mathcal A}_\nu(\mu^2\mathcal A^\nu-J^\nu)\right]\\
 &=-2\,\mathrm{Im}(\overline{\mathcal A}_\nu J^\nu).
 \end{aligned}
\]
Antisymmetry gives the first term, and both field bilinears are real. Integrating the stationary identity from $r_+$ to $r_{\rm ext}$ and using the inward sign for $F_{N,H}$ in Eq.~\eqref{eq:balance} gives
\[
 \begin{aligned}
 F_{N,H}+F_N(r_{\rm ext})
 &=-2\!\int_{r_+}^{r_{\rm ext}}\!\dd r\!\int\!\dd\Omega\,\Sigma\\
 &\quad\times\mathrm{Im}(\overline{\mathcal A}_\nu J^\nu).
 \end{aligned}
\]
Outside the source the right-hand side is independent of $r_{\rm ext}$, so $F_N(r_{\rm ext})=F_{N,\infty}$ on each extraction sphere.

For either Killing coordinate $\zeta=T,\varphi$, the term proportional to $\delta^r{}_\zeta$ in the Proca stress tensor vanishes [Eq.~\eqref{eq:action}]. Substituting $A_X=\mathcal A+\overline{\mathcal A}$ and $F_X=\mathcal F+\overline{\mathcal F}$ and averaging over $2\pi/\omega_X$ removes the terms oscillating at $2\omega_X$, leaving
\begin{equation}
 \langle T^r{}_\zeta\rangle=2\,\mathrm{Re}\!\left(
 \mathcal F^{r\lambda}\overline{\mathcal F}_{\zeta\lambda}
 +\mu^2\mathcal A^r\overline{\mathcal A}_\zeta\right).
 \label{eq:app-b-stress}
\end{equation}
With $\pi_T=-\omega_X$ and $\pi_\varphi=m_X$, the first term in $\overline{\mathcal F}_{\zeta\lambda}=-i\pi_\zeta\overline{\mathcal A}_\lambda-\partial_\lambda\overline{\mathcal A}_\zeta$ contributes $\pi_\zeta j_N^r$. For the second we use the product rule and $\nabla_\lambda\mathcal F^{r\lambda}=J^r-\mu^2\mathcal A^r$ from Eq.~\eqref{eq:proca-driven}. The mass terms cancel, leaving
\begin{equation}
 \begin{aligned}
 \langle T^r{}_\zeta\rangle={}&\pi_\zeta j_N^r+2\,\mathrm{Re}(J^r\overline{\mathcal A}_\zeta)\\
 &-\frac{2}{\sqrt{-g}}\,\mathrm{Re}\,\partial_\lambda
 \left(\sqrt{-g}\,\mathcal F^{r\lambda}\overline{\mathcal A}_\zeta\right).
 \end{aligned}
 \label{eq:app-b-surface}
\end{equation}
The last line integrates to zero on a sphere of constant radius: the product is stationary, $\mathcal F^{rr}=0$ and the angular surface is closed.

The outward Killing currents for energy and angular momentum are $-T^\mu{}_T$ and $T^\mu{}_\varphi$, respectively. Reversing their signs at the inner boundary gives
\[
 \begin{aligned}
 F_{E,H}&=\omega_X F_{N,H}
 +2\,\mathrm{Re}\!\int_{r_+}\!\dd\Omega\,\Sigma J^r\overline{\mathcal A}_T,\\
 F_{J,H}&=m_X F_{N,H}
 -2\,\mathrm{Re}\!\int_{r_+}\!\dd\Omega\,\Sigma J^r\overline{\mathcal A}_\varphi .
 \end{aligned}
\]
The first line is Eq.~\eqref{eq:energy-flux}. At infinity the source vanishes, giving $F_{E,\infty}=\omega_X F_{N,\infty}$. At the horizon, $g^{r\mu}=(r_+^2+\chi^2)k^\mu/\Sigma$ with $k=\partial_T+\Omega_H\partial_\varphi$ the null generator. The Proca null energy condition $T_{\mu\nu}k^\mu k^\nu\ge0$ therefore implies
\[
 \begin{aligned}
 &F_{E,H}-\Omega_H F_{J,H}=\varpi_X F_{N,H}\\
 &\quad+2\,\mathrm{Re}\!\int_{r_+}\!\dd\Omega\,\Sigma J^r
   \bigl(\overline{\mathcal A}_T+\Omega_H\overline{\mathcal A}_\varphi\bigr)
   \ge0 .
 \end{aligned}
\]
If $J^r$ vanishes at the horizon, the inequality reduces to $\varpi_X F_{N,H}\ge0$, recovering the sign criterion of Sec.~\ref{sec:setup-rates} away from corotation. With a nonzero surface term, positivity constrains the sum of the two contributions. We then read the direction of particle transfer from the current itself.

An independent energy balance follows from the divergence of the stress tensor. With $J_X=J+\overline J$, the Bianchi identity for $F_X$, Eq.~\eqref{eq:proca-driven} and its divergence give
\[
 \nabla_\mu T^\mu{}_\nu=-J_X^\lambda F_{X\,\nu\lambda}
 +(\nabla_\lambda J_X^\lambda)A_{X\,\nu}.
\]
Averaging $-\nabla_\mu T^\mu{}_T$ over a period and integrating out to a sphere enclosing the source gives
\begin{equation}
 \begin{aligned}
 F_{E,H}+F_{E,\infty}&=2\,\mathrm{Re}\!\int_{r_+}^{r_{\rm ext}}\!\dd r\!\int\dd\Omega\,\Sigma\\
 &\quad\times\left[J^\lambda\overline{\mathcal F}_{T\lambda}
 -(\nabla_\lambda J^\lambda)\overline{\mathcal A}_T\right] .
 \end{aligned}
 \label{eq:app-b-work}
\end{equation}
The second term is required whenever the source has nonzero divergence.

We solve with the source in Eq.~\eqref{eq:app-b-four-source} divided by $\mathcal N_{abc}$ and denote the resulting number fluxes by $F_{N,H}^{\rm grid}$ and $F_{N,\infty}^{\rm grid}$. Since the current is quadratic in the linear response, restoring the source amplitude multiplies both fluxes by
\[
 |\mathcal N_{abc}|^2
 =\frac{q^2 N_aN_bN_c}{2\mu r_{\rm B}^3}
 =\frac{\alpha^5}{2}N_a\sigma_b\sigma_c .
\]
Dividing by the common occupation factor and the respective scales $\mu\alpha^7=\alpha^8$ and $\mu\alpha^2=\alpha^3$ in Eq.~\eqref{eq:rate-norm} yields
\begin{equation}
 \kappa^{\rm Kerr}=\frac{F_{N,H}^{\rm grid}}{2\alpha^3},\qquad
 c_\infty^{\rm Kerr}=\frac{\alpha^2}{2}F_{N,\infty}^{\rm grid} .
 \label{eq:kappa-kerr}
\end{equation}
For Fig.~\ref{fig:kerr} we divide by the leading point-absorber and Coulomb coefficients, respectively, evaluated at the same $\alpha$ and $\chi$ using the Bohr driving frequency.

\subsection{Numerical implementation and checks}
\label{app:kerr-checks}

For the absorption channels in Fig.~\ref{fig:kerr}(a) we retain 12 angular harmonics per bound mode and density multipoles through $L=10$. After removing the ingoing power in Eq.~\eqref{eq:app-b-boundaries}, we initialize the radial solution with an eighth-order series in $(r-r_+)/d$ and match near $r=n^2/\alpha^2$. We discretize Eq.~\eqref{eq:app-b-pde} at Gauss--Legendre nodes in $\cos\theta$. For $\mathsf A_T,\mathsf A_r$ ($s=0$) and $\mathsf A_\theta\pm i\mathsf A_\varphi/\sin\theta$ ($s=\pm1$), we interpolate after dividing out the axis factors
\[
 (1-\cos\theta)^{|m_X+s|/2}
 (1+\cos\theta)^{|m_X-s|/2}.
\]
For $\omega_X<\mu$ we use nine-point differences on a uniform grid in $\ln[1+(r-r_+)/0.4]$, with zero field at $x=90$. At $\alpha=0.05,0.10,0.175$ the rates on the $481\times16$ grid differ by at most $1.65\times10^{-6}$ in relative terms from those on the test grids ($281\times12$ at $x_{\max}=90$ and $521\times18$ at $144$). Across the absorption scan the constraint residual norm is at most $0.243\%$ of that of $d_J$, and the horizon stress flux agrees with Eq.~\eqref{eq:energy-flux} to within $1.54\times10^{-6}|\omega_X F_{N,H}|$.

For $\omega_X>\mu$, continuing $r$ to $r+i f_{\rm out}(r)$ beyond the source damps the outgoing wave as $f_{\rm out}$ increases and amplifies the incoming one. A distant zero boundary thus selects the outgoing solution. For $3233+n233\to2122+X_\infty$ we taper the source to zero at $x=\max(180,5n^2+25)$ and extract the flux on four real spheres before the contour bends. The largest relative discrepancies with the volume integrals are $6.18\times10^{-8}$ for particle number and $6.47\times10^{-8}$ for energy [Eq.~\eqref{eq:app-b-work}].

For an unforced mode the exterior charge $Q=\int_{r_+}^{\infty}\dd r\int\dd\Omega\,\Sigma j_N^T$ varies as $e^{\Gamma_a T}$. With no flux at infinity, $-F_{N,H}/Q=\Gamma_a$ to within a relative error of $9\times10^{-12}$ in four tests of growth and decay at $\alpha=0.10$. This ratio tests the current sign but is independent of the overall amplitude.

To test the absolute normalization in Eq.~\eqref{eq:kappa-kerr}, we prescribe the Coulomb response $U_\ell(x)=x^\ell e^{-x/(\ell+1)}$ with unit origin coefficient. This is an $n=\ell+1$ eigenfunction, so the source is $[\epsilon_X+1/(2n^2)]U_\ell$ [Eq.~\eqref{eq:source}]. At $\alpha=0.0125$ the Kerr-to-point flux ratios are $1.010$ for the pure $(\ell,j,m_X)=(0,1,1)$ wave at $\epsilon_X=-7/36$, $2\Omega_H=\mu$, and $1.017$ for $(1,0,0)$ at $\epsilon_X=-7/8$, $\chi=0.95$. The latter has unit projection weight in Eq.~\eqref{eq:point-absorber}, rather than $1/3$ as in Appendix~\ref{app:newtonian}. For escape with hydrogenic sources at $\alpha=0.00625$, $\chi=2\alpha$, the Kerr-to-Coulomb ratios are $0.99975$ and $0.99962$ for the $3233+3233$ and $3233+4233$ returns to $\ket{2122}$, respectively.

Normalizing the modes to unit charge instead of unit flat norm multiplies the rate by $(Q_aQ_bQ_c)^{-1}$, where $Q_i$ is the original charge at $T=0$. At the sampled saturation spins this lowers $K_{H,\mathrm p}$ and $K_{H,\mathrm s}$ by at most $4.77\%$ and $0.71\%$, respectively. At fixed spatial source, choosing $J^v=0$ ($J^T=-J^r$) instead of $J^T=0$ changes the factors by $0.04\%$--$0.63\%$ at $\alpha=0.10,0.175$.

\begin{figure}[!tb]
\centering
\includegraphics[width=\columnwidth]{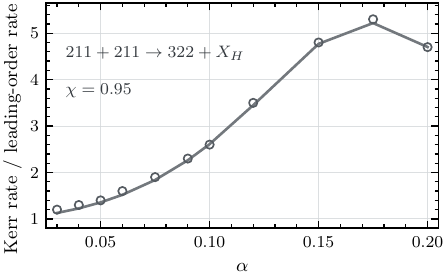}
\caption{Kerr enhancement of the scalar absorption rate for $211+211\to322+X_H$ at $\chi=0.95$. The gray line shows our calculation normalized to the point-absorber rate in Eq.~(S58) of Ref.~\cite{Boskovic:2026boh}. Open circles give the values in Table~S1 of the same reference.}
\label{fig:scalar-benchmark}
\end{figure}

For scalar $211+211\to322+X_H$ at $\chi=0.95$~\cite{Boskovic:2026boh}, we combine Kerr bound states obtained by continued fractions~\cite{Dolan:2007mj} with the retarded scalar Green function on Kerr~\cite{Cannizzaro:2026qgf,Boskovic:2026boh}. The enhancement relative to Eq.~(S58) of Ref.~\cite{Boskovic:2026boh} agrees with Table~S1 there to within $6\%$ at all eleven common couplings (Fig.~\ref{fig:scalar-benchmark}). At $\alpha=0.175$ Kerr propagation gives $6.49$ with hydrogenic profiles and the Bohr frequency, falling to $5.22$ with Kerr profiles and frequencies.

\subsection{Bound-state estimates of driven absorption}
\label{app:bound-width-test}

The leading partner in $2122+2122\to3233+X_H$ and $\ket{1011}$ share $(\ell,j,m)=(0,1,1)$ and hence $D_{01}$ [Eqs.~\eqref{eq:sr-rate} and~\eqref{eq:point-absorber}]. For scalars with a quartic interaction, the correction to driven absorption tracks that to $n00$ decay rates (Fig.~21 of Ref.~\cite{Baryakhtar:2020gao}). Following this analogy, Ref.~\cite{Baryakhtar:2026v1} estimates the relativistic correction to driven absorption from the decay rate of a bound state with the same angular quantum numbers. For the vector s-wave channel, this prescription gives
\[
 K_{H,\mathrm s}\simeq
 \frac{\Gamma_{1011}^{\rm Kerr}}{\Gamma_{1011}^{\rm LO}} .
\]
We use our spectrum for $\Gamma_{1011}^{\rm Kerr}=2\,\mathrm{Im}\,\tilde\omega_{1011}$ and Eq.~\eqref{eq:sr-rate} at $\omega_{1011}=\mu(1-\alpha^2/2)$ for $\Gamma_{1011}^{\rm LO}$. Both rates are negative at the comparison spin $\chi_{s2}(\alpha)$.

\begin{figure}[!tb]
\centering
\includegraphics[width=\columnwidth]{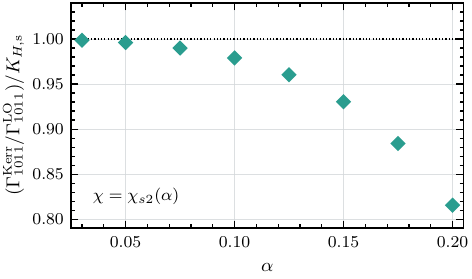}
\caption{Bound-state estimate of the Kerr enhancement of $2122+2122\to3233+X_H$. The teal diamonds show the ratio of Kerr to leading-order decay rates for $\ket{1011}$ divided by $K_{H,\mathrm s}$, the driven Kerr flux relative to the point-absorber flux at the Bohr driving frequency. Both factors are evaluated at the same coupling $\alpha$ and the saturation spin $\chi_{s2}(\alpha)$ of $\ket{2122}$. The dotted line marks equality.}
\label{fig:bound-width-test}
\end{figure}

Figure~\ref{fig:bound-width-test} compares this bound-state estimate with our hybrid Kerr calculation at the same coupling and spin. The estimate uses the decay of $\ket{1011}$ at $\omega_{1011}$, whereas the direct calculation uses the horizon flux of a wave driven by an extended source at $2\omega_{2122}-\omega_{3233}$. The two agree to within about $2.1\%$ at the sampled couplings through $\alpha=0.10$. At $\alpha=0.20$ the estimate gives $3.23$ compared with the driven result $K_{H,\mathrm s}=3.96$, an underestimate of $18.4\%$.

At $\alpha=0.175$ we isolate the effect of the source profile by holding the Kerr propagator, driving frequency and Newtonian denominator fixed. Replacing hydrogenic wave functions by Kerr quasibound ones raises $K_{H,\mathrm s}$ from $2.796$ to $2.966$, accounting for about half the difference from the bound-state estimate of $2.622$.

\section{Gravitational radiation and coupled evolution}
\label{app:evolution}

\subsection{Radiative and scattering rates}
\label{app:evolution-rates}

The rate of return from $\ket{3233}$ to $\ket{2122}$ depends on the intrinsic spin of the vector as well as its orbital motion. To obtain both contributions to the GW current quadrupole, start from the weak-field momentum density $T^{0i}=F^{0j}F^{ij}+\mu^2 A^0 A^i$ [Eq.~\eqref{eq:action}]. For the positive-frequency part of Eq.~\eqref{eq:nr-field}, $F^{0j}_{+}\simeq i\mu A^j_{+}$ and $A^0_{+}\simeq-i\partial_j A^j_{+}/\mu$. Defining $p_i$ as the average of $T^{0i}$ over the carrier period, we find that $-F^{0j}\partial_j A^i$ and $\mu^2 A^0 A^i$ combine into a spatial derivative, giving
\begin{equation}
 p_i=\mathrm{Im}(\Psi_j^*\partial_i\Psi_j)
 +\partial_j\mathrm{Im}(\Psi_i^*\Psi_j) .
 \label{eq:app-e-momentum}
\end{equation}
The second term is half the curl of the spin density $-i\boldsymbol\Psi^*\times\boldsymbol\Psi$.

For $b=3233$ and $a=2122$ write $\boldsymbol\psi_d=u_d\boldsymbol\chi^{+1}$ for $d=a,b$ [Eq.~\eqref{eq:stretched}]. The density beat at $\Delta\omega=\omega_b-\omega_a>0$ is proportional to $\rho=u_a^*u_b$. Factoring $r_{\rm B}^{-4}c_a^*c_b e^{-i\Delta\omega t}$ out of the corresponding term in $\mathbf p$ gives the dimensionless current
\[
 \boldsymbol\pi=\frac{u_a^*\tilde\nabla u_b-u_b\tilde\nabla u_a^*}{2i}
 +\frac12\tilde\nabla\times(\rho\,\hat{\mathbf z}) .
\]
The difference in the first term follows from expanding the imaginary part in Eq.~\eqref{eq:app-e-momentum}. The orbital and spin currents at this frequency add in amplitude.

The opposite orbital parities allow a mass octupole and a current quadrupole, but no mass quadrupole. With angular brackets denoting the symmetric trace-free projection, define
\[
 \begin{aligned}
 I_{ijk}&=\int\dd^3\tilde r\,\tilde r_{\langle i}\tilde r_j\tilde r_{k\rangle}\,\rho ,\\
 J_{ij}&=\int\dd^3\tilde r\,\tilde r_{\langle i}
 (\tilde{\mathbf r}\times\boldsymbol\pi)_{j\rangle} .
 \end{aligned}
\]
The beat has azimuthal number one, so only $J_{iz}=J_{zi}$ with $i=x,y$ contribute. Defining $D_i=\int\dd^3\tilde r\,\tilde r_i\rho$ and integrating the curl by parts gives $J^{\rm spin}_{iz}=3D_i/4$. The orbital term is the matrix element of $(L_z\tilde r_i+L_i\tilde z)/2$, with $\mathbf L=-i\tilde{\mathbf r}\times\tilde\nabla$. Acting to the left, $L_z$ gives one and $L_i$ cannot raise the $\ell=1$ orbital to azimuthal number two. Thus $J^{\rm orb}_{iz}=D_i/2$ and $J_{iz}=5D_i/4$.

The physical mass and current moments carry factors $\mu r_{\rm B}^3$ and $r_{\rm B}$, respectively, in addition to $c_a^*c_b$. The beat and its conjugate contribute equally to the time-averaged power. Dividing the multipole powers~\cite{Thorne:1980ru,Cannizzaro:2026qgf} by the graviton energy gives
\[
 \begin{aligned}
 \frac{P^{\rm tr}}{2G N_aN_b\Delta\omega}
 ={}&\frac{\mu^2r_{\rm B}^6}{189}(\Delta\omega)^7|I_{ijk}|^2\\
 &+\frac{16r_{\rm B}^2}{45}(\Delta\omega)^5|J_{ij}|^2 .
 \end{aligned}
\]
The squared norms sum over all Cartesian indices. With $r_{\rm B}=1/(\mu\alpha)$ and $\delta=\Delta\omega/(\mu\alpha^2)$, both terms give the same prefactor $G\mu^3\alpha^8 N_a=\mu\alpha^9\sigma_a$ in the stimulated rate per upper particle, $P^{\rm tr}/(N_b\Delta\omega)=c\,\mu\alpha^9\sigma_a$, where
\begin{equation}
 c=\frac{2}{189}\delta^7|I_{ijk}|^2
   +\frac{32}{45}\delta^5|J_{ij}|^2 .
 \label{eq:app-e-transition}
\end{equation}
At the Bohr spacing $\delta=5/72$, the octupole and quadrupole contribute $5.92\times10^{-8}$ and $3.24\times10^{-5}$, respectively. Omitting the spin current would multiply the quadrupole contribution by $(2/5)^2$, reducing the sum to $5.24\times10^{-6}$.

Within the nine levels of Sec.~\ref{sec:2122-network} we retain mass multipoles $L=2,3$ and the current quadrupole. For pairs involving $\ket{n566}$ we include allowed mass and current multipoles through $\ell_a+\ell_b$ and $\ell_a+\ell_b+1$, respectively. We rescale each multipole separately [Eq.~\eqref{eq:kerr-spacing}] and omit transitions degenerate at Bohr order. Thus $n566\to3233$ includes mass $L=3,5,7$ and current $L=4,6,8$.

Table~\ref{tab:coefficients} gives representative coefficients for the processes in Table~\ref{tab:channels}, listing only the leading octupole for $n566\to3233$. The Kerr factors compare number fluxes at the same $(\alpha,\chi)$, using the Bohr driving frequency in the Newtonian rate [Eq.~\eqref{eq:kerr-factors}]. The denominator of $K_{H,\mathrm p}$ or $K_{H,\mathrm s}$ contains only the leading wave of Eq.~\eqref{eq:kappa-leading}, whereas that of $K_{H,\mathrm{full}}$ sums all Newtonian partial waves excited by the source.

\begin{table*}[t]
\caption{Representative scattering and GW transition coefficients. The stimulated scattering rate per daughter is in units of $\mu\alpha^7\sigma_b\sigma_c$ for horizon transfer and $\mu\alpha^2\sigma_b\sigma_c$ for escape. The sample coordinates $(\alpha,\chi)$ are rounded for display. For a GW transition into $a$, the coefficient multiplies $\mu\alpha^9\sigma_a$ in the stimulated rate per upper particle at the Bohr spacing. The last column gives the power of the spacing for each multipole [Eq.~\eqref{eq:kerr-spacing}].}
\label{tab:coefficients}
\centering
\small
\setlength{\tabcolsep}{3pt}
\begin{tabular*}{\textwidth}{@{\extracolsep{\fill}}llcrcr@{}}
\toprule
 & & \multicolumn{2}{c}{Newtonian coefficient} & \multicolumn{2}{c}{Kerr correction} \\
\cmidrule(lr){3-4}\cmidrule(l){5-6}
Scattering channel & Sample & Symbol & Value & Factor & Value \\
\midrule
$1011+1011\to2122+X_H$ & $0.03$--$0.20$, $\chi_{s1}$ & $\kappa_{\mathrm p}^{\rm stat}$ & $1.0748\times10^{-2}$ & $K_{H,\mathrm p}$ & $1.061$--$3.606$ \\
$1011+1011\to n122+X_H$ & Static, $n\ge2$ & $\sum_n\kappa_{\mathrm p,n}^{\rm stat}$ & $\simeq0.01706$--$0.01708$ & \multicolumn{2}{c}{---} \\
$1011+1011\to2011+X_H$ & $0.01$, $\chi_{s1}$ (Bohr) & $\kappa_{\mathrm s}$ & $-5.46\times10^{-5}$ & \multicolumn{2}{c}{---} \\
 & $0.20$, $\chi_{s1}$ (Bohr) & $\kappa_{\mathrm s}$ & $-1.02\times10^{-2}$ & \multicolumn{2}{c}{---} \\
$2122+2122\to3233+X_H$ & $0.03$--$0.20$, $\chi_{s2}$ & $\kappa_{\mathrm s}(0.10)$ & $0.06599$ & $K_{H,\mathrm s}$ & $1.052$--$3.962$ \\
$3233+3233\to6566+X_H$ & $0.20$, $0.383$ (grid) & $\kappa_{\rm full}$ & $4.088\times10^{-5}$ & $K_{H,\mathrm{full}}$ & $4.019$ \\
$3233+3233\to7566+X_H$ & $0.183$, $0.240$ (track) & $\kappa_{\rm full}$ & $5.134\times10^{-5}$ & $K_{H,\mathrm{full}}$ & $2.885$ \\
$3233+3233\to n566+X_H$, $n=13$ & $0.20$, $0.261$ (grid) & $\kappa_{\rm full}$ & $2.334\times10^{-5}$ & $K_{H,\mathrm{full}}$ & $2.286$ \\
\midrule
$3233+3233\to2122+X_\infty$ & $0.05$--$0.20$, $\chi_{s2}$ & $c_\infty$ & $5.640\times10^{-3}$ & $K_\infty$ & $0.995\to0.929$ \\
$3233+4233\to2122+X_\infty$ & $0.05$--$0.20$, $\chi_{s2}$ & $c_\infty$ & $3.919\times10^{-3}$ & $K_\infty$ & $0.997\to0.958$ \\
$7566+n566\to3233+X_\infty$ & $n=7,12,24$ & $c_\infty(n=7)$ & $4.995\times10^{-6}$ & $K_\infty$ & $0.949$--$0.977$ \\
\midrule
GW transition & Leading multipoles & \multicolumn{2}{c}{Bohr coefficient} & \multicolumn{2}{c}{Spacing power} \\
\midrule
$3233\to2122$ & Current $L=2$, mass $L=3$ & $c$ & $3.242\times10^{-5}$ & \multicolumn{2}{c}{$5$, $7$} \\
$6566\to3233$ & Mass octupole & $c$ & $3.274\times10^{-7}$ & \multicolumn{2}{c}{$7$} \\
$7566\to3233$ & Mass octupole & $c$ & $3.578\times10^{-7}$ & \multicolumn{2}{c}{$7$} \\
$n566\to3233$, $n=13$ & Mass octupole & $c$ & $1.064\times10^{-7}$ & \multicolumn{2}{c}{$7$} \\
\bottomrule
\end{tabular*}
\end{table*}

In the last escape row, $K_\infty$ spans independent samples for $n=7,12,24$ at $(\alpha,\chi)\simeq(0.15,0.198)$ and $(0.20,0.261)$, whereas $c_\infty$ refers only to $n=7$, with leading wave $(\ell_X,j_X,m_X)=(8,9,9)$. The evolution uses the Newtonian rate for the $n=12$ pair. The arrows in the first two escape rows run from the lowest to the highest sampled coupling [Fig.~\ref{fig:kerr}(b)].

The static p-wave entries use $\rp=2$ and $\omega_X/\mu=1$. Multiplying the static coefficient by $(\rp/2)(\omega_X/\mu)$ gives the denominator of $K_{H,\mathrm p}$ at saturation. The interval for the family sum includes the estimated tail beyond $n=64$ (Appendix~\ref{app:budget}). The negative entries for $\ket{2011}$ indicate reverse transfer at both endpoints. For $2122+2122\to3233+X_H$ the Newtonian value is at $\alpha=0.10$, $\chi=\chi_{s2}$.

Of the 552 scattering channels in the 28-level reference model (Appendix~\ref{app:channels}), 515 have no additional Kerr propagation factor. We apply $K_{H,\mathrm{full}}$ to the summed Newtonian rate for 24 nonresonant horizon channels: $1011+1011\to2122+X_H$, $2122+2122\to n233+X_H$ for $3\le n\le6$, and $3233+3233\to n566+X_H$ for $6\le n\le24$.

The 33 channels with a Bohr pole in the nine-level basis give 87 projected pole terms (Appendix~\ref{app:poles}). Starting from the small-$\alpha$ spectrum, we interpolate corrections to the detuning, pole frequency and width for 15 terms from $\alpha=0.05,0.10$ at $\chi_{s2}$ and $(\chi_{s1}+\chi_{s2})/2$, holding the corrections fixed at the grid edges. Of these channels, only $2122+4233\to4344+X_H$ also receives a propagation correction. Here $\ket{2011}$ is a pole of the partner wave, whereas it is the bound daughter in the reverse channel of Table~\ref{tab:coefficients}. At both spins the driven Kerr coefficient divided by the regularized s-wave estimate is about $1.2$ at $\alpha=0.05$ and $1.9$ at $0.10$. The factor applied in the evolution includes all partial waves of this channel in the denominator.

For 12 escape channels $K_\infty$ multiplies the outgoing Coulomb coefficient. We use grids for $3233+n233\to2122+X_\infty$ with $3\le n\le6$. Eight further calibrations pair $\ket{n566}$ ($n=7,17,20,24$) with $\ket{3233}$ or $\ket{7566}$ along the evolution tracks. For $3233+n566\to2122+X_\infty$ at $n=17,20,24$ the driven solutions fail the energy balance test of Eq.~\eqref{eq:app-b-work}, so we retain these factors only as estimates.

We interpolate the scattering factors linearly in spin and then in coupling, holding the edge values outside the grid. For $n=6,7,8,17,20,24$ the horizon grids for $\ket{n566}$ also have calibrations along the $\alpha_0=0.15$ and $0.20$ tracks. We prefer a track value if $\chi$ lies within its sampled range extended by $0.002$ at either end and $|\alpha/\alpha_{\rm track}(\chi)-1|<0.015$, interpolating $\alpha_{\rm track}$ in spin. Otherwise we use the horizon grid or, for escape channels calibrated only on a track, the Newtonian rate.

At $\alpha_0=0.10$ the low-spin endpoints carry about $74\%$ of the interpolation weight by absolute event count for both feeding of $\ket{3233}$ and escape back to $\ket{2122}$; at the single background $(\alpha,\chi)=(0.09375,0.18568)$ the adopted rates differ from direct calculations by $+0.50\%$ and $-0.020\%$, respectively. For the calibrated one-body spectrum of Sec.~\ref{sec:setup-field} we instead use bivariate splines for the real-frequency corrections and the logarithms of the positive width multipliers, preserving the zero at corotation.

\subsection{Coupled evolution and time intervals}
\label{sec:2122-evolution}

For the coupled evolution set $y=M/M_0$ and $x_{\rm seed}=1/(GM_0^2)$. Equation~\eqref{eq:birth-units} gives $\sigma_a=\alpha x_a/y^2$, while $GM_0\mu=\alpha/y$. Each receiving factor $N_a+1$ becomes $GM_0^2(x_a+x_{\rm seed})$. In units of $GM_0^2$ events per time $GM_0$, the forward scattering rate is therefore
\[
 \frac{GM_0 R_{\mathcal C}}{GM_0^2}
 =\frac{x_bx_c(x_a+x_{\rm seed})}{y^5}
 \begin{cases}
 \alpha^{10}\kappa, & H,\\
 \alpha^5 c_\infty, & \infty .
 \end{cases}
\]
For $\kappa<0$ replace the occupation product by $x_a(x_b+x_{\rm seed})(x_c+x_{\rm seed})$, keeping the sign of $\kappa$ [Eqs.~\eqref{eq:rate-coefficients} and~\eqref{eq:scattering-events}]. For $b=c$ the receiving factor is squared. In the same units the transition terms in Table~\ref{tab:coefficients} give $c\,\alpha^{11}x_b(x_a+x_{\rm seed})/y^3$ at the Bohr spacing.

The BH mass also enters the binding energies. Denote the direct horizon terms in the mass equation~\eqref{eq:ledger} by $\dot M_H$. Substituting $\dot\omega_a=(\partial_M\omega_a)\dot M+(\partial_J\omega_a)\dot J$ into $\dot M=\dot M_H-\sum_a N_a\dot\omega_a$ gives
\begin{equation}
 \dot M=\frac{\dot M_H-\dot J\sum_a N_a\partial_J\omega_a}
 {1+\sum_a N_a\partial_M\omega_a} ,
 \label{eq:app-e-mass}
\end{equation}
where each derivative holds the other BH variable fixed. We monitor $M+\sum_a N_a\omega_a+E_\infty$ and $J+\sum_a m_aN_a+J_\infty$. Here $E_\infty$ and $J_\infty$ are the cumulative energy and angular momentum carried to infinity by GWs and escaping vector particles.

The formation of $\ket{2122}$ and the end of the second stage are defined by the occupation and spin histories. The time $t_{\rm lock}$ instead marks the onset of scattering balance in Sec.~\ref{sec:2122-equilibrium}. We set $x_{\rm macro}=0.01\,x_{2122,\rm sat}^{\rm free}$ using the successive spin extractions of Sec.~\ref{sec:2122-network}. The maximum of $x_{2122}$ over $10$ Gyr from birth must reach $x_{\rm macro}$, precede the last sample and occur no later than the first upward crossing of $x_{\rm macro}$ by any higher level, if one occurs. For a cloud satisfying these conditions, the formation age is the first rise to $99\%$ of this maximum.

We take $t_{2122}^{\rm end}$ to be the earlier of that higher-level crossing and the first post-formation drop of $\chi$ below $\chi_{s2}(\alpha(t))-10^{-3}$. At $\alpha_0=0.20$ with scattering [Fig.~\ref{fig:overview}(c)], the spin crosses at $6.40$ Myr, before $x_{3233}$ reaches $x_{\rm macro}$ at $10.42$ Myr. In panel (b) only the spin crosses, at $1.41$ Gyr, and in panel (a) neither crossing occurs by $10$ Gyr despite the breakdown of scattering balance (Sec.~\ref{sec:2122-network}).

For the separate stimulated-only survey in Table~\ref{tab:second-scan}, we require both evolutions to span one free lifetime from their respective formation ages within the second stage and by $10$ Gyr. For either annihilation coefficient, $\ket{2122}$ has not formed at $10^6\,\Msun$ for $\alpha_0=0.05,0.075$. It forms too late to complete the interval at $10^6\,\Msun$ for $\alpha_0=0.10$ and at $10\,\Msun$ for $\alpha_0=0.05$.

\subsection{Spontaneous production and annihilation rates}
\label{app:evolution-spontaneous}

A small population can grow again after a period of damping. In the free field, retain only superradiance of $\ket{3233}$ and its downward transition to $\ket{2122}$. For $\Gamma_{3233}>0$, subtracting $R_{\rm tr}$ in Eq.~\eqref{eq:gw-transition} from $\Gamma_{3233}(N_{3233}+1)$ in Eq.~\eqref{eq:sr-source} gives
\begin{equation}
 \dot N_{3233}\simeq
 [\Gamma_{3233}-\gamma_{\rm tr}(N_{2122}+1)]N_{3233}
 +\Gamma_{3233} .
 \label{eq:free-seeding}
\end{equation}
If the bracket is $-\lambda<0$ and the rates are locally constant, the solution approaches $\Gamma_{3233}/\lambda$ on a time scale $1/\lambda$. With only stimulated rates the source vanishes and the population can decay exponentially until the net growth rate changes sign.

At $\alpha_0=0.15$ with BLT we compare evolutions with and without spontaneous production, keeping Kerr transition spacings in both, unlike the Bohr survey in Table~\ref{tab:second-scan}. Omitting spontaneous production lowers the free-field minimum of $N_{3233}$ from $8.5\times10^{-5}$ to $5.7\times10^{-51}$. Regrowth from the smaller seed delays the end of the second stage from $6.21$ to $9.77$ Gyr. With scattering, $\ket{2122}$ pairs feed $\ket{3233}$ directly and the stage ends near $1.41$ Gyr with either prescription.

The products $N_b^2$ and $(N_b+1)^2$ in Eq.~\eqref{eq:scattering-events} approximate the number-state factors $N(N-1)$ and $(N+1)(N+2)$ for pair removal and addition by their leading powers at large occupation. In the shaded interval of Fig.~\ref{fig:transition-budget}, the mean $N_{2122}$ falls below unity between bursts, making individual burst amplitudes sensitive to the seeding prescription.

For same-level annihilation we scale $C^{\rm GW}_{n\ell jm}$ at fixed $\ell$ by $|a_{n\ell}/a_{\ell+1,\ell}|^4$ [Eq.~\eqref{eq:app-a-hydrogenic-origin}]. The lowest radial states at $\ell=3$ and $5$ use $2\times10^{-9}$ and $8\times10^{-17}$, respectively; the latter is an estimate.

Slower annihilation of $\ket{2122}$ sustains the downward transition in Eq.~\eqref{eq:free-seeding}. Motivated by Ref.~\cite{Baryakhtar:2026v1}, we replace the BLT coefficient in both the full and free models by the low-coupling branch of the SuperRad v0.3.0 saturation fit~\cite{Siemonsen:2022yyf}. We evaluate $C_{2122}^{\rm GW}$ at the instantaneous $\alpha$ and scale mixed annihilations involving $\ket{2122}$ with the square root of this coefficient (Sec.~\ref{sec:setup-radiation}). Below the first tabulated $m=2$ power at $\alpha\simeq0.3385$, this extrapolation tests sensitivity to the annihilation rate. At $\alpha_0=0.15$ the free-field $x_{3233}$ stays below $x_{\rm macro}$ for $10$ Gyr with the fit. Section~\ref{sec:obs-sensitivity} gives the consequences for the GW lines.

\subsection{Numerical integration and convergence}
\label{app:evolution-numerics}

Starting with one particle per level at BH birth, we integrate the logarithmic occupations in $\ln(1+t/t_*)$, where $t_*$ is the initial $\ket{1011}$ growth time. The paired reference models of Sec.~\ref{sec:setup-overview} use LSODA at relative tolerances $8\times10^{-11}$ and, where available, $8\times10^{-12}$. Absolute tolerances are $0.02$ times the relative tolerance for log occupations and $0.002$ times it for the other dimensionless variables. At $\alpha_0=0.10$ we extend the $\ket{4344}$ spectrum down to $\alpha=0.087$ to cover BH mass loss. The stimulated-only survey of Table~\ref{tab:second-scan} uses Bohr spacings and $K_{H,\mathrm s}$ on the summed $2122+2122\to n233+X_H$ rate. It uses variable-order backward differentiation except for the stellar-mass scattering runs at $\alpha_0=0.15,0.20$, which use LSODA.

At both tolerances the two nine-level histories at $\alpha_0=0.10$ [Fig.~\ref{fig:benchmark}(b)] conserve angular momentum to within $1.2\times10^{-9}$ of its initial value. In the two full 28-level BLT evolutions of Table~\ref{tab:remnant}, energy and angular momentum residuals stay below $1.5\times10^{-9}$ in birth units at both tolerances. For their $\ket{3233}$ annihilation and $3233\to2122$ energies, eight- and sixteen-point Gauss--Legendre quadratures on each accepted step agree within $3\times10^{-13}$ relatively. For the 28-level comparisons in Sec.~\ref{sec:obs-annihilation} we integrate the sampled $\ket{2122}$ powers over one free lifetime from each formation age. For all 373 transitions we integrate $P^{\rm tr}$ and $P^{\rm tr}/\Delta\omega$ in physical time by interpolating positive integrands logarithmically, switching to linear interpolation at a zero endpoint. On the four full and free BLT histories at $\alpha_0=0.15,0.20$, trapezoids or alternate samples change individual $10$ Gyr energies and counts by less than $0.084\%$.

A line enters both rankings if its energy exceeds $10^{-6}$ of the total transition energy or its peak power exceeds $10^{-6}$ of the highest sampled peak. With the same quadrature at both tolerances, the rankings are unchanged on all four histories. In order of peak power and $10$ Gyr energy, the leaders are $3233\to2122$ and $7566\to3233$ with scattering, and $2122\to1011$ and $3233\to2122$ without it. The closest energy ratio, $E_{7566\to3233}/E_{3233\to2122}\simeq1.18$ at $\alpha_0=0.15$ with scattering, changes by only $6.1\times10^{-6}$ in relative terms. Sampled peak ages remain poorly resolved for 74 weak lines and one weak group at $0.15$, differing by more than both $1\%$ and $10^{-6}$ yr. In the $\alpha_0=0.20$ BLT evolution with spontaneous production, $n=13$ gives the largest late peak near $3.70$ Gyr for $n_{\max}=16,24,30$ at both tolerances. Changing relative feeding rates at fixed $n_{\max}=24$ can instead change the dominant overtone (Appendix~\ref{app:catalysis-rates}).

At $\alpha_0=0.10$, reducing the scattering model to $\ket{1011}$, $\ket{2122}$ and $\ket{3233}$ while retaining the nine-level free denominator changes the strain ratio of Eq.~\eqref{eq:strain-ratio} by at most about $2.9\times10^{-8}$ on the common grid at tolerance $8\times10^{-11}$. This comparison is illustrative: the angular momentum residual rises from $4.4\times10^{-9}$ to $3.9\times10^{-8}$ on refinement, exceeding $10^{-8}$ before $\ket{2122}$ forms. The nine-level decomposition in Table~\ref{tab:remnant} remains provisional. Neither tighter nine-level BLT integration at $\alpha_0=0.20$ ($8\times10^{-12}$ and $2\times10^{-11}$) reached $10$ Gyr. The $0.15$ nine-level BLT control and the comparisons using the coefficient of \GuoEtAl\ in the table have only one tolerance. The full $\alpha_0=0.15$ evolution with the SuperRad fit likewise lacks a converged $10$ Gyr result.

\section{Selection of levels and scattering channels}
\label{app:channels}

Angular selection rules restrict the possible scattering channels. To decide which levels to evolve, we also test whether omitted levels can grow or appreciably deplete a parent cloud on prescribed histories.

\subsection{Angular selection and the evolved bases}

For $\ket{1011}$ pairs, $\ell_X=\ell_a$ and $m_X=2-m_a$ [Eq.~\eqref{eq:selection}]. Only the $m_s=+1$ component of $a=\ket{n\ell jm}$ contributes, requiring $|m-1|\le\ell$ [Eqs.~\eqref{eq:vsh} and~\eqref{eq:app-a-gaunt}]. This removes $100$ of the $3\sum_{n=1}^8 n^2-1=611$ candidates besides $\ket{1011}$: two at $\ell=0$ and three at each $\ell\ge1$ per shell.

Since $\omega_X<\omega_{1011}$ for the remaining channels, the point absorber permits forward transfer at saturation only for $m\ge2$ [Eq.~\eqref{eq:direction}]. Each shell contributes one such state at $\ell=1$ and $\ell-2,\ell-1,\ell$ for $j=\ell-1,\ell,\ell+1$ at $\ell\ge2$. Summing over shells gives $7+\sum_{\ell=2}^7(8-\ell)(3\ell-3)=175$ forward and $336$ reverse channels. Appendix~\ref{app:budget} extends the sum beyond $n=8$. Kerr mixing can lift angular zeros, but parity still forbids an s-wave partner for $\ket{n122}$ (Sec.~\ref{sec:protection-selection}).

For stretched donors $b,c$, the density beat carries $p=m_b-m_a$. The two angular integrals in Eqs.~\eqref{eq:app-a-gaunt} and~\eqref{eq:app-a-projection} require
\[
 \begin{aligned}
 |\ell_a-\ell_b|&\le L\le\ell_a+\ell_b, & |p|&\le L,\\
 |L-\ell_c|&\le\ell_X\le L+\ell_c, & |m_X-1|&\le\ell_X,
 \end{aligned}
\]
with even $\ell_a+\ell_b+L$ and $L+\ell_c+\ell_X$. We add the two amplitudes before squaring for $b\ne c$ and count only one for $b=c$ [Eq.~\eqref{eq:source}]. The lowest barriers, $(\ell_X,j_X,m_X)=(0,1,1)$ and $(1,0,0)$, have $m_X-1=-\ell_X$. Hence $m_a-1=\ell_b+\ell_c+\ell_X$ [Eq.~\eqref{eq:conservation}], saturating the triangle bound on $\ell_a$. The daughters are thus stretched: $\ket{n233}$ and $\ket{n344}$ for a $\ket{2122}$ pair, $\ket{n455}$ and $\ket{n566}$ for a $\ket{3233}$ pair.

The nine levels of Sec.~\ref{sec:2122-network} are $\ket{1011}$, $\ket{2122}$, $\ket{n233}$ ($3\le n\le6$) and $\ket{n344}$ ($4\le n\le6$). Combining $45$ unordered donor pairs with nine daughters and excluding the $81$ cases with $a=b$ or $a=c$ that leave occupations unchanged gives $324$ channels. At Bohr order $\epsilon_X=1/(2n_a^2)-1/(2n_b^2)-1/(2n_c^2)$. The $88$ positive-energy channels allow escape. Of the negative-energy channels, $203$ have a regular Coulomb response and $33$ excite a bound-state pole as in $2122+4233\to4344+X_H$ (Appendix~\ref{app:poles}).

For each additional $\ket{n566}$ level ($6\le n\le24$) we include feeding by $\ket{3233}$ pairs and $3233+n566\to2122+X_\infty$. The $190$ unordered pairs in $n566+n'566\to3233+X_\infty$, including $n=n'$, bring the total to $324+2\times19+190=552$ channels in the 28-level model.

\subsection{Growth of omitted \texorpdfstring{$\ket{n233}$}{n233} overtones}
\label{app:channels-overtones}

We test the growth of $a=\ket{n233}$ with $n>6$ on the 20 scattering histories of the nine-level survey from which Table~\ref{tab:second-scan} is drawn. The survey uses stimulated rates, Bohr transition spacings, $\chi_0=0.9$, $M_0=10$ or $10^6\,\Msun$, $\alpha_0=0.05,0.075,0.10,0.15,0.20$ and either the BLT or the \GuoEtAl\ coefficient. To obtain $g_n=\dot N_a/N_a$ for a dilute overtone, we evaluate the left side of Eq.~\eqref{eq:overtone-growth} along each history and add $\Gamma_a$, GW transitions, mixed annihilation and the remaining linear horizon terms.

Here the leading-wave factor $K_H$ multiplies the summed Newtonian feeding rate, in place of $K_{H,\mathrm{full}}$ in the reference evolution. We interpolate in $1/n^2$ between samples at $n=7,9,12$ (also $8$ for escape) and extrapolate from $9,12$ for $n>12$. Outside the spin and coupling grids we hold the factors at their edge values but retain the instantaneous coupling in the rates.

To favor growth we retain only positive pole contributions, taking the larger adjacent estimate, and omit escape losses except $3233+n233\to2122+X_\infty$. We normalize $K_\infty/K_H$ to its value at $n=3$ and divide the range of this normalized ratio along the history by its maximum. To weaken the mixed return, we reduce its rate by this fraction plus the mesh and radial continuation errors and an estimated source correction $12\alpha_0^2|1/9-1/n^2|$ from the difference in squared orbital speeds.

To allow for seeding after early damping, we maximize $\int_{t_i}^{t_f}g_n\,\dd t$ over all subintervals from birth to the earlier of the second-stage boundary and $10$ Gyr, denoted by $t_{\rm cut}$. Four histories form no second cloud by then. For $7\le n\le24$ the largest gain is $7.3$ $e$-folds, for $\ket{7233}$ at $10^6\,\Msun$, $\alpha_0=0.10$ with BLT. Growth from one quantum to $x_{\rm macro}$ on that history requires $\ln(GM_0^2x_{\rm macro})\simeq195$ (Appendix~\ref{app:evolution}).

For the tail, define $\mathcal G_n^+$ as the integral of the positive horizon and one-body contributions to $g_n$ from birth to $t_{\rm cut}$, plus the absolute change under time refinement. For a localized overlap and smooth response we assume the $n^{-3}$ scaling of the squared hydrogenic amplitude [Eq.~\eqref{eq:app-a-hydrogenic-origin}]. Allowing a factor of two on the last three samples through $N\ge24$, we estimate the largest individual gain beyond $N$ by
\begin{equation}
 \frac{2}{(N+1)^3}\max_{N-2\le n\le N} n^3 \mathcal{G}_n^+ .
 \label{eq:app-c-tail}
\end{equation}
We compare $25\le n\le N$ directly, increasing $N$ until this estimate and the last three positive gains fall below the required growth. The closest case is $171.74$ versus $172.05$ $e$-folds at $N=24$, $10\,\Msun$, $\alpha_0=0.075$ with the coefficient of \GuoEtAl\ Restoring losses at this mass and coupling gives at most $0.12$ $e$-folds for $n=26,28,32,40$ with either coefficient. These tests concern growth of individual overtones, not their cumulative drain on the parent.

\subsection{Stimulated growth and continuous feeding of \texorpdfstring{$\ket{n455}$}{n455}}
\label{app:channels-n455}

For $a=\ket{n455}$ and $b=\ket{3233}$, feeding per daughter scales as $\sigma_b^2$ and quadrupole return as $\sigma_b$. We test growth at the parent peak ($22.9$ Myr) in a stimulated-only 28-level BLT evolution with $M_0=10\,\Msun$, $\chi_0=0.9$ and $\alpha_0=0.20$. The Newtonian sum over excited partial waves with $m_X=1$ and the source parity gives $\kappa_{\rm full}^{\rm NR}>0$. To favor growth we raise feeding by $0.5\%$ and omit one-body absorption. Feeding must then overcome the net damping $-(T_n+[\Gamma_a]_+)$, where $T_n$ is the net stimulated GW transition rate per daughter and $[y]_+=\max(y,0)$. For positive damping this requires $K_{H,\mathrm{full}}>K_{H,\mathrm{crit}}$, with
\begin{equation}
 K_{H,\mathrm{crit}}=\frac{-(T_n+[\Gamma_a]_+)}
 {1.005\,\kappa_{\rm full}^{\rm NR}\mu\alpha^7\sigma_b^2} .
 \label{eq:app-c-kth}
\end{equation}

In $T_n$ we weight the transition coefficients of Eq.~\eqref{eq:kerr-spacing} by $N_i$ for each level reaching $x_i\ge10^{-40}$. We multiply gains from $n'=n_i>n$ by $1+\delta_{\rm tr}$ and loss magnitudes to $n'<n$ by $[1-\delta_{\rm tr}]_+$.

To estimate finite-wavelength effects in the leading mass multipole $L$, we compare the spherical Bessel kernel $j_L(z)$ with its long-wavelength limit $z^L/(2L+1)!!$, where the double factorial $(2L+1)!!=1\cdot3\cdots(2L+1)$. At the Bohr spacing, the GW wavenumber times the radius is $z=\alpha_0 r|n^{-2}-n'^{-2}|/2$ for $r$ in Bohr units. The ratio of rates from the two density integrals is
\[
 \mathcal R_L=\left|\left\langle\frac{(2L+1)!!\,j_L(z)}{z^L}\right\rangle_W\right|^2,
 \qquad W=r^{L+2}R_{n4}R_{n'\ell_i}.
\]
Here $\langle f\rangle_W=\int Wf\,\dd r/\int W\,\dd r$ averages the amplitude correction before squaring. Since $\mathcal R_L\to1$ in the long-wavelength limit, we use its departure from unity in the fractional allowance
\[
 \begin{aligned}
 \delta_{\rm tr}={}&|\mathcal R_L-1|+2\times10^{-3}+10^{-7}\\
 &+10\alpha_0^2\left(2\langle 1/r\rangle_{|W|}
 +\frac{1}{2n^2}+\frac{1}{2n'^2}\right).
 \end{aligned}
\]
We allow $0.2\%$ for the effect of spacing uncertainties on the rate and $10^{-7}$ for numerical error. The last term estimates weak-field corrections from the overlap potential and both binding energies, with a factor of ten for this sensitivity test. For $5455\to3233$, $\mathcal R_2\simeq0.9967$; the combined allowance reduces the loss by $7.8\%$.

We test 21 members ($5\le n\le24$ and $n=48$). We interpolate $K_{H,\mathrm{full}}$ in spin and coupling for $n=5$--$8$, in age from $14$, $22.9$ and $31$ Myr for $n=10,12,16,24,48$, and linearly in $1/n^2$ for the rest. For $\ket{5455}$ we find $K_{H,\mathrm{full}}=2.28$ versus $K_{H,\mathrm{crit}}=9.75$. Even the largest ratio is only $0.373$ at $n=48$, so no tested member grows at this peak.

The $+1$ in $N_a+1$ can still supply damped daughters. To measure the resulting parent loss on the two histories of Fig.~\ref{fig:overview}(b,c) with spontaneous production, we evolve each of the same 21 daughters independently from $N_a(0)=1$, retaining one-body exchange, $b+b\leftrightarrow a+X_H$ and GW return:
\begin{equation}
 \dot N_a=\dot N_a^{\rm SR}+R_{H,a}-R^{\rm tr}_{a\to3233} .
 \label{eq:app-c-driven}
\end{equation}
For the event coefficient $\gamma_{H,a}$ of Eq.~\eqref{eq:rate-coefficients}, define
\[
 \begin{aligned}
 f_a&=[\gamma_{H,a}]_+ N_b^2,\qquad
 r_a=[-\gamma_{H,a}]_+(N_b+1)^2,\\
 d_a&=(N_b+1)\sum_L\gamma_L^{\rm tr} .
 \end{aligned}
\]
Then $R_{H,a}=f_a(N_a+1)-r_aN_a$ and $R^{\rm tr}_{a\to b}=d_aN_a$ [Eqs.~\eqref{eq:scattering-events} and~\eqref{eq:kerr-spacing}]. Including Eq.~\eqref{eq:sr-source} gives
\[
 \dot N_a=S+gN_a,\quad S=f_a+[\Gamma_a]_+,\quad
 g=f_a-r_a-d_a+\Gamma_a .
\]
For constant $g<0$ and $S>0$, $N_a$ approaches $S/|g|$. On each half-step in logarithmic time we hold the rates at their midpoint values and integrate both the equation and $N_a$ exactly in physical time.

We use central rates with Bohr driving frequencies and instantaneous GW spacings. For $n=5,8,12,24,48$ we interpolate $K_{H,\mathrm{full}}$ linearly between four spins spanning the active phase on each history, including the parent peak, and hold the endpoint values beyond. For the remaining members we interpolate linearly in $1/n^2$. Each forward event costs two parents. Before crediting returns, the loss relative to the surviving population at $t_f=10\,\mathrm{Gyr}$ is
\[
 \frac{2\sum_a\int_0^{t_f} f_a(N_a+1)\,\dd t}{N_{3233}(t_f)} .
\]
This fraction is $3.12\times10^{-69}$ at $\alpha_0=0.15$ and $4.08\times10^{-68}$ at $0.20$ for direct feeding on the prescribed histories, without feedback on the parent.

\subsection{Resonant growth of omitted levels}
\label{app:omitted-resonances}

As the BH mass and spin evolve, the drive can sweep through a bound-state frequency of the partner wave. How much can an omitted level grow during such a crossing? On prescribed histories we estimate the isolated pole contribution of Appendix~\ref{app:poles} separately from the smooth response. In the birth units of Appendix~\ref{app:evolution}, substituting $\sigma_i=\alpha(M_0/M)^2x_i$ and $\mu=\alpha/(GM)$ into Eq.~\eqref{eq:rate-norm} gives the stimulated rate
\begin{equation}
 \left.\frac{\dd\ln N_a}{\dd t}\right|_{p}
 =\frac{\alpha^{10}}{GM_0}\left(\frac{M_0}{M}\right)^5
 \kappa^{\rm pole} x_b x_c .
 \label{eq:app-d-rate}
\end{equation}
Multiplying by $N_a$ gives the signed event rate. Each forward event removes one particle from each donor, or two from the same level for $b=c$. For distinct donors the rate of change of $\ln N_b$ therefore follows by replacing $\kappa^{\rm pole}x_bx_c$ by $-\kappa^{\rm pole}x_ax_c$. A small $N_b$ suppresses forward growth of $a$ but not its own logarithmic gain in reverse scattering.

Eliminating the intermediate amplitude requires a slowly varying drive and a complex gap large compared with the coherent coupling. For occupied levels $i,k$ this coupling in Bohr units is of order $q\sqrt{N_iN_k}|\mathcal M_p|=\sqrt{\sigma_i\sigma_k}|\mathcal M_p|$ [Eq.~\eqref{eq:source}]. At $\delta_p=0$ the gap is the half-width $h=|\gamma_p|/2$. For adiabatic following, the sweep time $h/|\dot\delta_p|$ must greatly exceed the mode response time $1/(\mu\alpha^2 h)$.

A narrow peak can fall between samples. Write the positive logarithmic gain rate in the chosen direction as $W/[\delta_p^2+(\gamma_p/2)^2]$, with $W\ge0$ from Eq.~\eqref{eq:app-d-rate}. On a monotone crossing interval $\dd t=|\dd\delta_p|/|\dot\delta_p|$. Using positive lower bounds on the width and sweep speed and extending the Lorentzian integral to the real line gives
\begin{equation}
 \int_{\rm crossing}\frac{W\,\dd t}{\delta_p^2+(\gamma_p/2)^2}
 \le \frac{2\pi\max W}{\min|\gamma_p|\,\min|\dot\delta_p|} .
 \label{eq:app-d-sweep}
\end{equation}
The factor $2\pi$ follows from $\pi/h=2\pi/|\gamma_p|$. We add the gain outside the crossing interval separately.

We test selected channels on two stimulated-only 28-level BLT histories at $\alpha_0=0.15,0.20$, each evolved for $10$ Gyr from $M_0=10\,\Msun$, $\chi_0=0.9$ and one particle per level. The candidates include channels left unresolved in the initial search for growth of omitted levels and three channels through $\ket{3231}$ discussed below. With both donors retained we test forward growth of the omitted daughter. For an omitted donor $b$ we first allow reverse growth wherever $\omega_b+\omega_c-\omega_a$ can fall below $m_X\Omega_H$ within the frequency uncertainty. This window uses the drive rather than the pole frequency used for retained resonances. We then hold $b$ at its estimated peak occupation including reverse gain to test forward transfer into the retained daughter.

Off resonance we reduce $|\delta_p|$ from the small-$\alpha$ spectrum~\cite{Baumann:2019eav} by three times the largest sampled absolute Kerr correction and by the numerical error. We drop the squared width only if the remaining gap exceeds three times the empirical mixing estimate $2\alpha\sqrt{x_i x_k}|\mathcal M_p|$, and increase the overlap magnitude by three times the difference between two radial meshes. For widths of fixed sign we also test zero detuning, taking as an empirical width floor one tenth of the minimum analytic magnitude times the smallest sampled absolute Kerr-to-analytic width ratio. In the direction-dependent window we cap this ratio at unity and use unity when no ratio is available far from corotation.

The largest estimated forward gain summed by omitted daughter is $0.018$ $e$-folds. The largest reverse sum over evaluated terms is $0.041$ $e$-folds for $\ket{7555}$, with one term through $\ket{2111}$ missing. Both maxima occur at $\alpha_0=0.20$. In all, we omit three reverse terms through $\ket{2111}$ at $0.20$ and two at $0.15$: both driving populations remain at seed level in the possible amplification window, but the test leaves the resonant coefficients unbounded. This finite test also excludes distant poles with $n_p\ge56$ and a return involving an $n=31$ donor near the continuum threshold, where we lack a uniform bound on the dense Rydberg spectrum. These channels do not enter the reference evolutions.

In $3233+n566\to n788+X_H$ the $n$-dependent Bohr energies cancel, allowing excitation of $\ket{3231}$. For $n=8,9,12$ we use samples with $x_{3233}>10^{-6}$ in the calibrated range, interpolating across gaps between selected points. Only $n=9$ at $\alpha_0=0.15$ shows a crossing in this window. At $3.23$ Gyr the donor occupation is only $x_{9566}\simeq1.6\times10^{-63}$, suppressing the numerator in Eq.~\eqref{eq:app-d-sweep} for growth of $\ket{9788}$. Here $\alpha\simeq0.1383$, $h\simeq1.55\times10^{-17}$ and $|\dot\delta_p|\simeq4.32\times10^{-16}\,\mathrm{yr}^{-1}$. The drive sweeps through one half-width in $0.036$ yr, far shorter than the $35$ Myr mode response time. Equation~\eqref{eq:app-d-sweep} thus bounds the rate integral in the stationary model but gives no upper bound on coherent transfer through this crossing.

\section{Evaluating the ground-state protection criterion}
\label{app:budget}

\subsection{Newtonian gain and the radial sum}
\label{app:gain-weights}

For each coupling in Fig.~\ref{fig:protection} we compare the required gain $\mathcal G_{\rm req}$ of Sec.~\ref{sec:protection-criterion} with the gain available as the saturated $\ket{1011}$ cloud decays by GW annihilation. The solid curve uses the summed Newtonian gain into $\ket{n122}$. For the dashed curve we keep the seed and parent history fixed and rescale the gain by the increase in the forward rate at the same $\alpha$ [Eq.~\eqref{eq:Ne}]:
\begin{equation}
 \mathcal G^{\rm Kerr}=\mathcal G^{\rm NR}
 \frac{\kappa_{\rm tot}^{\rm Kerr}}{\kappa_{n122}^{\rm NR}} .
 \label{eq:app-g-ratios}
\end{equation}

At fixed $M$, the Bohr frequency $\omega_{1011}/\mu=1-\alpha^2/2$ sets the saturation spin through $\Omega_H=\omega_{1011}$,
\begin{equation}
 \chi_{s1}^{\rm B}=\frac{4GM\omega_{1011}}{1+4(GM\omega_{1011})^2} .
 \label{eq:app-g-spin}
\end{equation}
For $\Delta\chi=\chi_i-\chi_{s1}^{\rm B}>0$, we take $N_{b,\rm sat}\simeq GM^2\Delta\chi$ and a common daughter seed $N_{\rm seed}=\max(1,N_{b,\rm sat}^{q_\Gamma})$, where $q_\Gamma=\Gamma_{2122}(\chi_i)/\Gamma_{1011}(\chi_i)$. After saturation we hold the BH spin fixed and allow only scattering to feed the daughters. As in Sec.~\ref{sec:protection-budget}, we use $C_{1011}^{\rm GW}=32/5$ to allow more time for scattering than in the coupled evolutions. This choice also gives a longer lifetime than the coefficient $16.66$ fitted at $\chi=0.99$ for $0.065<\alpha<0.105$ in Ref.~\cite{Siemonsen:2019ebd}.

For each $\ket{n122}$ daughter, the static coefficient entering Table~\ref{tab:coefficients} is $\kappa_n(2)=12|R'_{X,1}(0)|^2$, obtained by setting $\rp=2$ and $\omega_X/\mu=1$ in the absorption factor of Eq.~\eqref{eq:kappa-leading}. The slope still depends on $n$ through the source and $\epsilon_X=-1+1/(2n^2)$. Replacing $R_{21}$ by $R_{n1}$ in Eq.~\eqref{eq:app-a-p-source} and evaluating Eq.~\eqref{eq:app-a-origin} gives $\sum_{n=2}^{64}\kappa_n(2)=0.01706074$.

To bound the remainder, we use the Laguerre inequality $|e^{-z/2}L_k^{(\beta)}(z)|\le L_k^{(\beta)}(0)$ for $\beta,z\ge0$. Equations~\eqref{eq:app-a-orbital} and~\eqref{eq:app-a-hydrogenic-origin} then give, in Bohr units,
\begin{equation}
 |R_{n\ell}(r)|\le B_\ell r^\ell n^{-3/2},\qquad
 B_\ell=\frac{2^{\ell+1}}{(2\ell+1)!} .
 \label{eq:app-g-envelope}
\end{equation}
We insert this envelope with $B_1=2/3$ in the interior dipole integral~\eqref{eq:app-a-k1-eff} and take absolute values of both donor functions. Below the lowest p-wave energy $-1/8$, the radial kernel of $(h_0-\epsilon_X)^{-1}$ is positive and increases with $\epsilon_X$. The first omitted energy, $-1+1/(2\cdot65^2)$, thus gives the largest response to the envelope. Writing the slope bound as $A n^{-3/2}$ gives
\begin{equation}
 \sum_{n>64}\kappa_n(2)\le12 A^2\sum_{n>64} n^{-3}
 \le\frac{6A^2}{64^2} .
 \label{eq:app-g-tail}
\end{equation}
Three meshes give $A\simeq0.122$. Using $0.123$ gives a tail below $2.22\times10^{-5}$ subject to quadrature accuracy.

To restore the horizon radius and frequency factor in Eq.~\eqref{eq:kappa-leading}, define the weighted sum
\begin{equation}
 S[f]=\frac{\rp(\chi_{s1}^{\rm B})}{2}
 \left[\sum_{n=2}^{64} f_n\kappa_n(2)+f_{65}\frac{6(0.123)^2}{64^2}\right] .
 \label{eq:app-g-weights}
\end{equation}
The solid curve sets $\omega_X/\mu=1$ in the absorption factor but retains the parent frequency in the GW lifetime, giving $\mathcal G^{\rm NR}=S[1](\omega_{1011}/\mu)\Delta\chi/(C_{1011}^{\rm GW}\alpha)$. For the relative correction in Eq.~\eqref{eq:app-g-ratios}, the Bohr driving frequency gives $f_n=\omega_X/\mu=1+\alpha^2[-1+1/(2n^2)]$, with $f_{65}$ the largest omitted weight. We use $\kappa_{n122}^{\rm NR}=S[f]$ both in the denominator and in the contribution $K_{H,\mathrm p}S[f]$ to the numerator. At $\alpha=0.20$, $S[1]/S[f]\simeq1.038$, so inserting $\kappa_{\rm tot}^{\rm Kerr}$ directly into Eq.~\eqref{eq:Ne} would underestimate the dashed-curve gain.

\subsection{Kerr corrections and higher orbital families}

Table~\ref{tab:protection} separates the $\ket{n122}$ contribution from those of higher orbital families. For $1011+1011\to2122+X_H$ we extend the driven Kerr solutions of Fig.~\ref{fig:kerr}(a) to $\alpha=0.01$ and $0.02$ for Fig.~\ref{fig:protection}. The denominator of $K_{H,\mathrm p}$ is the leading Newtonian p wave at the same $\chi_{s1}$ and the Bohr driving frequency [Eq.~\eqref{eq:kerr-factors}]. Applying this $n=2$ factor to the whole family is an approximation. Among the members tested directly, $n=3$--$6$ at $\alpha=0.01,0.10,0.20$, the largest increase over the $n=2$ factor is $3.4\%$.

\begin{table*}[t]
\centering
\caption{Contributions to the forward scattering coefficient for a pair of ground-state particles at three representative couplings in Fig.~\ref{fig:protection}. The stimulated rate per daughter is in units of $\mu\alpha^7\sigma_{1011}^2$. The total adds the resolved $\ell_a=2,3$ rates, their estimated radial tails and the higher-orbital estimate to $K_{H,\mathrm p}S[f]$ before rounding. The Newtonian gain itself uses $S[1]$ [Eq.~\eqref{eq:app-g-weights}].}
\label{tab:protection}
\small
\begin{tabular*}{\textwidth}{@{\extracolsep{\fill}}lrrrrrr@{}}
\toprule
 & \multicolumn{2}{c}{$\ket{n122}$ family} & \multicolumn{2}{c}{$\ell_a=2,3$} & $\ell_a\ge4$ & Total \\
\cmidrule(lr){2-3}\cmidrule(lr){4-5}\cmidrule(lr){6-6}\cmidrule(l){7-7}
$\alpha$ & $S[f]$ & $K_{H,\mathrm p}$ & $\kappa_{2,3}^{\rm res}$ & $\kappa_{2,3}^{\rm tail}$ & $\kappa_{\ge4}^{\rm est}$ & $\kappa_{\rm tot}^{\rm Kerr}$ \\
\midrule
$0.01$ & $0.01707$ & $1.0081$ & $9.45\times10^{-13}$ & $2.06\times10^{-10}$ & $1.72\times10^{-9}$ & $0.01721$ \\
$0.10$ & $0.01628$ & $1.6165$ & $2.91\times10^{-8}$ & $5.67\times10^{-6}$ & $3.08\times10^{-5}$ & $0.02636$ \\
$0.20$ & $0.01427$ & $3.6057$ & $2.81\times10^{-6}$ & $5.21\times10^{-4}$ & $1.48\times10^{-3}$ & $0.05346$ \\
\bottomrule
\end{tabular*}
\end{table*}

For $\ell_a=2$ and $3$, parity permits s- and p-wave admixtures, respectively (Sec.~\ref{sec:protection-selection}). To obtain $\kappa_{2,3}^{\rm res}$ we sum the driven Kerr horizon fluxes at $\chi_{s1}$ (Appendix~\ref{app:kerr-flux}) for $\ell_a=2$, $3\le n\le6$ and $(j_a,m_a)=(2,2),(3,2),(3,3)$, and for $\ell_a=3$, $n=4$ and $2\le m_a\le j_a\le4$. This sum accounts for at most $5.5\times10^{-5}$ of $K_{H,\mathrm p}S[f]+\kappa_{2,3}^{\rm res}$ on the sampled grid.

For $n>N$ in each family ($N=6$ or $4$, respectively), we first bound the Newtonian response. With $\ell=\ell_a$, the kernel in Eq.~\eqref{eq:app-a-kernel} satisfies $r_<^\ell/r_>^{\ell+1}\le r^\ell/y^{\ell+1}$. Using $R_{10}=2e^{-r}$ and Eq.~\eqref{eq:app-g-envelope} bounds the source by $4|C_{a,+1}|B_\ell n^{-3/2}r^\ell e^{-r}/(2\ell+1)$, where $C_{a,+1}$ is the Clebsch--Gordan coefficient for spin projection $+1$ defined in Appendix~\ref{app:newtonian}. Replacing $e^{-r}$ by $e^{-r/(\ell+1)}$ enlarges this envelope to a multiple of the lowest radial eigenfunction at fixed $\ell$. The positive resolvent divides this eigenfunction by the energy gap. Using the smallest omitted gap gives the origin coefficient before projection onto $j_X$:
\begin{equation}
 \begin{aligned}
 |a_\ell|&\le |C_{a,+1}| A_{\ell N} n^{-3/2},\\
 A_{\ell N}&=\frac{4B_\ell}{(2\ell+1)\Delta_{\ell N}},\\
 \Delta_{\ell N}&=1-\frac{1}{2(N+1)^2}-\frac{1}{2(\ell+1)^2} .
 \end{aligned}
 \label{eq:app-g-gap}
\end{equation}
We sum Eq.~\eqref{eq:point-absorber} over $j_X$ with the spin-one projection weights, using $|d_{j_X m_X}|\le(m_a-2)\chi_{s1}+2\rp\alpha$ and $\sum_{n>N}n^{-3}\le1/(2N^2)$. At each $\alpha$ we multiply each family's Newtonian tail by five times the largest ratio of Kerr to \emph{summed} Newtonian rates among its resolved members. The sum of these estimates gives $\kappa_{2,3}^{\rm tail}$.

For $\ell\ge4$, setting $N=\ell$ includes the entire radial family. There are $\ell$ forward values $2\le m_a\le\ell+1$, with $\sum_{j_a}|C_{a,+1}|^2=1$ at each. At Bohr saturation $|d_{j_X m_X}|\le\ell\chi_{s1}^{\rm B}\le4\ell\alpha$, so each factor in $g_{j_X m_X}$ is at most $\max(k^2,\ell^2)$ [Eq.~\eqref{eq:sr-rate}]. By Eq.~\eqref{eq:app-a-dlj}, the largest such bound on $D_{\ell j_X}g_{j_X m_X}$ occurs for $j_X=\ell-1$. The summed Newtonian envelope is therefore
\begin{equation}
 U_\ell=\frac{8\ell^{2\ell}D_{\ell,\ell-1} A_{\ell\ell}^2}{2\ell^2}
 \alpha^{4\ell-4} .
 \label{eq:app-g-orbital}
\end{equation}
For these families we instead take $K_{\max}(\alpha)$ to be the largest ratio of the Kerr rate to the \emph{leading} Newtonian partial wave among the resolved $\ell_a=2,3$ daughters, including $\ket{4322}$. We multiply $U_\ell$ by $5K_{\max}$ and allow a further factor $\alpha^{-4}$ per step of two in $\ell$ from $2$ for even $\ell$ or $3$ for odd $\ell$. Each step assumes a mixing amplitude of order $\alpha^2$ that bypasses eight powers of $\alpha$ in the rate. Summing through $\ell=12$ with a geometric remainder of ratio $0.005$ gives $\kappa_{\ge4}^{\rm est}$. Both estimates for uncomputed levels rely on empirical Kerr multipliers rather than uniform bounds.

At $\alpha=0.20$, where the rate correction is largest ($3.75$), the estimated radial tails supply about $1\%$ of $\kappa_{\rm tot}^{\rm Kerr}$ and higher orbital families at most $2.8\%$ under these assumptions. Comparing gains at each of the nine couplings in Fig.~\ref{fig:protection} for $M=10\,\Msun$ and $\chi_i=0.998$, we find the smallest $\mathcal G_{\rm req}/\mathcal G^{\rm Kerr}$ at $\alpha=0.01$. The correction there is below $1\%$, reducing the Newtonian ratio of $701.79$ to about $696$. As discussed in Sec.~\ref{sec:robustness}, partial cancellation between the direct and recoil terms can magnify relativistic corrections to the interaction kernel, which we omit here.

\section{Cumulative depletion by higher levels}
\label{app:catalysis}

\subsection{From daughter occupations to cumulative loss}

The peak occupation of $\ket{7566}$ measures how many daughters are present at once, whereas the cumulative depletion of $\ket{3233}$ depends on how often scattering replenishes them [Eq.~\eqref{eq:drain}]. For a populated daughter $a=n566$, the three processes in Eq.~\eqref{eq:tower} give a net loss rate of parent particles per daughter
\begin{equation}
 \ell_{n566}^{\rm loss}
 =-\frac{\left.\dot N_{3233}\right|_n}{N_{n566}}
 =\frac{2R_{H,n}-R_{\infty,n}-R_{{\rm tr},n}}{N_{n566}} .
 \label{eq:app-f-rate}
\end{equation}
In units of $GM_0^2$ [Eq.~\eqref{eq:birth-units}], the loss over an interval $I$ is $\int_I x_a\ell_a^{\rm loss}\,\dd t$, bounded in magnitude by $x_{a,\rm peak}\int_I|\ell_a^{\rm loss}|\,\dd t$. At $x_a=0$ we use the event rates directly, since spontaneous feeding can persist [Eq.~\eqref{eq:member-rates}]. For an omitted level this estimate covers only direct losses on the prescribed history.

Suppose one episode of duration $\tau_a$ dominates. Write $x_{a,\rm peak}=x_{\rm seed}\exp(\mathcal G_a)$, with $x_{\rm seed}=1/(GM_0^2)$ for one quantum. Approximating the loss by $x_{a,\rm peak}\ell_a^{\rm loss}\tau_a$ with a characteristic positive rate near the peak, we find that removing a fraction $\eta$ of the parent population requires a logarithmic gain of order
\begin{equation}
 \mathcal G_{\rm cat}\simeq\ln\!\left(
 \frac{\eta\,x_{3233}}{x_{\rm seed}\,\ell_a^{\rm loss}\tau_a}\right) .
 \label{eq:app-f-Ncat}
\end{equation}
Unlike the instantaneous growth condition in Eq.~\eqref{eq:marginal}, this estimate depends on the duration of the episode.

We use $M_0=10\,\Msun$ ($x_{\rm seed}\simeq1.20\times10^{-78}$), $\chi_0=0.9$ and the BLT annihilation coefficient throughout this appendix. At $23$ Myr in the stimulated-only evolution with $\alpha_0=0.20$, the feeding, escape and GW return rates per $\ket{7566}$ particle are $5.48\times10^4$, $2.37\times10^4$ and $7.35\times10^3\,\mathrm{Gyr}^{-1}$, respectively. Equation~\eqref{eq:app-f-rate} then gives $\ell_{7566}^{\rm loss}\simeq7.86\times10^4\,\mathrm{Gyr}^{-1}$. For $x_{3233}\simeq2.96\times10^{-3}$, $\tau_a\sim0.03$ Gyr and $\eta=10^{-3}$, Eq.~\eqref{eq:app-f-Ncat} gives about $159$ $e$-folds.

For the 28-level evolutions with spontaneous production in Fig.~\ref{fig:overview}(b,c), we integrate the event rates without assuming stationarity. For any group of $\ket{n566}$ levels ($6\le n\le24$), let $\mathcal N_H$ and $\mathcal N_{\rm tr}$ count net feeding and GW returns over the same interval, in units of $GM_0^2$. For the escape count $\mathcal N_\infty$ we sum over unordered pairs $n566+n'566\to3233+X_\infty$, including $n=n'$. If $k$ donors belong to the group, we assign it $k$ daughter losses and $k/2$ of the parent return. Thus a pair spanning two groups contributes half an event to each.

Let $\Delta x$ be the change in the group's summed occupation and $L$ the net parent loss assigned to the group. Other processes involving the group contribute signed changes $\delta x$ to its occupation and $\delta x_{3233}$ to the parent's. We apportion the latter by the number of participating particles from each group. Integrating Eq.~\eqref{eq:occupations} and eliminating $\mathcal N_H$ gives
\begin{equation}
 \begin{aligned}
 \Delta x&=\mathcal N_H-2\mathcal N_\infty-\mathcal N_{\rm tr}+\delta x,\\
 L&=2\mathcal N_H-\mathcal N_\infty-\mathcal N_{\rm tr}-\delta x_{3233}\\
  &=\mathcal N_{\rm tr}+3\mathcal N_\infty
    +2(\Delta x-\delta x)-\delta x_{3233} .
 \end{aligned}
 \label{eq:app-f-full-drain}
\end{equation}
The three primary processes consume two parents for each daughter left in the cloud. With no net accumulation or other exchanges, Eq.~\eqref{eq:app-f-full-drain} reduces to the integrated form of Eq.~\eqref{eq:drain}. Even for the entire family, $L$ differs from the decrease in $x_{3233}$ because superradiance and unrelated channels also change the parent population.

For the histories in Fig.~\ref{fig:overview}(b,c) we integrate positive and negative contributions separately, using quadratic interpolation when adjacent time steps differ by at most a factor of two and trapezoids otherwise. By $10$ Gyr at $\alpha_0=0.20$, feeding supplies $\mathcal N_H=5.31\times10^{-3}$ to $\ket{7566}$. The reaction $7566+7566\to3233+X_\infty$ restores $2.10\times10^{-3}$ to $x_{3233}$ and GW transitions restore $1.12\times10^{-3}$. Including mixed returns and other exchanges in the unrounded counts gives $L=7.41\times10^{-3}$ (Sec.~\ref{sec:3233}).

Each GW transition returns one daughter to the parent level, whereas escape scattering consumes two daughters per return. Among these two channels, the GW share of parent returns is $\mathcal N_{\rm tr}/(\mathcal N_{\rm tr}+\mathcal N_\infty)$, but its share of daughter losses is $\mathcal N_{\rm tr}/(\mathcal N_{\rm tr}+2\mathcal N_\infty)$. Radiated energy weights each transition by its instantaneous energy gap [Eq.~\eqref{eq:transition-energy}].

At $\alpha_0=0.15$ the $n\ge10$ group is still growing at $10$ Gyr and retains $11.4\%$ of its input $\mathcal N_H=9.27\times10^{-9}$. Almost all its escape events pair a high overtone with $\ket{7566}$. With $\mathcal N_{\rm tr}=3.50\times10^{-9}$ and $\mathcal N_\infty=2.36\times10^{-9}$, GWs account for $60\%$ of returns but $43\%$ of daughter losses. At $\alpha_0=0.20$ the GW share of daughter losses reaches $98\%$, yet the group contributes only $0.43\%$ of the net parent loss $L$ summed over the family.

\subsection{Sensitivity to relative feeding rates}
\label{app:catalysis-rates}

To distinguish a uniform rescaling of the rates from a change in the competition among overtones, first hold the BH mass and spin fixed. Retain only stimulated scattering and GW transitions in Eq.~\eqref{eq:occupations}, which are cubic and quadratic in the occupations, respectively [Eqs.~\eqref{eq:scattering-events} and~\eqref{eq:kerr-spacing}]. Multiply their coefficients by uniform factors $\lambda_{\rm sc}>0$ and $\lambda_{\rm tr}>0$. Under $x'_a(t')=A x_a(t)$ and $t'=Bt$, matching each power to the rescaled derivative requires
\[
 A/B=\lambda_{\rm sc} A^3=\lambda_{\rm tr} A^2 .
\]
Thus the map between solutions, including their initial data, is
\begin{equation}
 x'_a=\frac{\lambda_{\rm tr}}{\lambda_{\rm sc}}x_a,
 \qquad t'=\frac{\lambda_{\rm sc}}{\lambda_{\rm tr}^2}t .
 \label{eq:app-f-scaling}
\end{equation}
All growth thresholds $x_{{\rm crit},n}$ scale by $A$ [Eq.~\eqref{eq:marginal}]. The integrand in Eq.~\eqref{eq:tower-gain} scales by $\lambda_{\rm sc}A^2=1/B$, so each overtone gains the same number of $e$-folds as before over the rescaled interval. Fixed seeds, spontaneous production, BH evolution, superradiance and annihilation break this similarity. As a check, reducing all scattering rates by $10\%$ in the stimulated-only control at $\alpha_0=0.20$ shifts the $n=13$ peak from $3.73$ to $3.35$ Gyr with fixed seeds, close to the rescaled age of $3.36$ Gyr.

Changing only the feeding of higher overtones shifts their thresholds relative to that of $\ket{7566}$. We recompute the $\alpha_0=0.20$ evolution of Fig.~\ref{fig:tower} with spontaneous production and $n_{\max}=24$, varying $\gamma_{H,n}$ by $\pm5\%$ for $10\le n\le24$. We count a late burst if one of these levels reaches its largest sampled occupation at $1\,\mathrm{Gyr}\le t<10\,\mathrm{Gyr}$ with $\ln(x_{n566}/x_{\rm seed})\ge158$. This classification is distinct from the growth condition~\eqref{eq:marginal} and the loss estimate~\eqref{eq:app-f-Ncat}.

With $5\%$ weaker feeding no high overtone meets this criterion. With $5\%$ stronger feeding $n=12$ replaces $n=13$ as the leading late overtone and peaks at $1.66$ Gyr. Relative to the unperturbed evolution, $x_{3233}$ at $10$ Gyr changes by $+8.8\%$ and $-6.0\%$, respectively. Integrating the rates by the trapezoidal rule in all three runs gives changes of only $-0.43\%$ and $+0.35\%$ in the cumulative loss through the family. This loss is dominated by $\ket{7566}$, whose feeding coefficient is unchanged.

\bibliographystyle{utphys}
\bibliography{refs}

\end{document}